\documentclass{aa}  

\usepackage{graphicx}
\usepackage{txfonts}
\usepackage{subcaption}         % necessary for continued figures, example in section 3
\usepackage{lscape}             % to rotate a single page table, example in appendix.
\usepackage{placeins}           % useful with \FloatBarrier, to keep 
\usepackage{breakcites}         %to ensure citations can break over multiple lines
\usepackage{letltxmacro}        % This and the next one to make a command to wrap each \citep in an \mbox to prevent the error that occurs when a link spans two pages
\usepackage{xparse}

\usepackage{natbib}
\bibpunct{(}{)}{;}{a}{}{,}
\newcommand{\kms}{\ifmmode {\rm km\,s}^{-1} \else km\,s$^{-1}$\fi}
\newcommand{\Msun}{\ifmmode {\rm M}_{\odot} \else $M_{\odot}$\fi}
\newcommand{\oiii}{\ifmmode \left[{\rm O}\,\textsc{iii}\right] \else [O\,{\sc iii}]\fi}
\newcommand{\OIII}{\ifmmode \left[{\rm O}\,\textsc{iii}\right]\,\lambda5007 \else [O\,{\sc iii}]\,$\lambda5007$\fi}
\newcommand{\sii}{\ifmmode \left[{\rm S}\,\textsc{ii}\right] \else [S\,\textsc{ii}]\fi}
\newcommand{\nii}{\ifmmode \left[{\rm N}\,\textsc{ii}\right]  \else [N\,\textsc{ii}]\fi}
\newcommand{\NII}{\ifmmode \left[{\rm N}\,\textsc{ii}\right]\,\lambda6583 \else [N\,{\sc ii}]\,$\lambda6583$\fi}
\newcommand{\mpyr}{\ifmmode \Msun\,{\rm yr}^{-1} \else $\Msun\,{\rm yr}^{-1}$\fi}

\usepackage[]{hyperref}
\begin{document}

   \title{Kinematic signatures for fossil AGN outflows in the
SDSS MaNGA sample}

   %\subtitle{Subtitle}

   \author{T. Brosi\inst{1}\corrauth{theodor.brosi@stud.uni-heidelberg.de}        % use \corrauth for the corresponding author
        \and D. Wylezalek\inst{1}\email{dominika.wylezalek@uni-heidelberg.de}
        \and M. Albán\inst{2}\email{malban@mpifr-bonn.mpg.de}
        \and R. Riffel\inst{3}\email{riffel@ufrgs.br}
        \and S. Jaison\inst{3}\email{sandra.jaison@ufrgs.br}
        \and K. Zubovas\inst{4}\email{kastytis.zubovas@ftmc.lt}       
        \and L. Gatto\inst{1,3}\email{Lara.gatto@ufrgs.br}
        \and Q. O. Casey\inst{5}\email{quinn.o.casey.gr@dartmouth.edu}
        }

   \institute{Zentrum für Astronomie der Universität Heidelberg, Astronomisches Rechen-Institut, Mönchhofstr, 12-14, 69120 Heidelberg, Germany
   \and Max-Planck-Institut für Radioastronomie, Auf dem Hügel 69, 53121 Bonn, Germany
   \and Departamento de Astronomia, Instituto de Física, Universidade Federal do Rio Grande do Sul, CP 15051, 91501-970 Porto Alegre, RS, Brazil
   \and Center for Physical Sciences and Technology, Saul\.{e}tekio al. 3, Vilnius LT-10257, Lithuania
   \and Department of Physics and Astronomy, Dartmouth College, Hanover, NH 03755, USA
   }

   \date{Received September 30, 20XX}

% \abstract{}{}{}{}{}
% 5 {} token are mandatory
 
 \abstract
  % context
   {Feedback from active galactic nuclei (AGN) plays an important role in the evolution of their host galaxies, yet the lifecycle of individual AGN episodes remains poorly understood. Observations and simulations suggest that AGN-driven outflows can persist long after the central engine has faded. Such fossil outflows can be studied systematically with spatially resolved integral field spectroscopy.}
  % aims
   {We present a method to identify candidate fossil outflow regions (CFORs) in the Sloan Digital Sky Survey-IV (SDSS-IV) Mapping Nearby Galaxies at Apache Point Observatory (MaNGA) survey, which comprises $\sim$10\,000 low-redshift galaxies.}
  % methods
   {Our selection is based on elevated ionized gas kinematics, traced by broad \OIII\, emission lines. We apply a multi-component emission-line fitting model to capture the broad outflow component. By comparing the gas kinematics with the stellar velocity dispersion, we distinguish outflow-driven motions from gas motions dominated by the gravitational potential.}
  % results
   {We identify 269 non-AGN galaxies hosting fossil outflow candidates, 112 of which show a CFOR spatially detached from the galaxy center. This indicates that such sources are not rare in the low-redshift galaxy population. We discuss several promising candidates that appear to be at different stages after AGN shutdown. For some candidates, the mass outflow rates and kinetic energy rates are comparable to those of outflows in currently active galaxies. Simple age estimates suggest that the outflows remain detectable for up to $\sim$8\,Myr after the AGN has switched off consistent with simulations.}
  % conclusions
   {}
   

   \maketitle
   \nolinenumbers

\section{Introduction}
\label{sec:intro}

Accretion onto the central supermassive black hole (SMBH) makes active galactic nuclei (AGN) among the most energetic sources in the Universe, and the energy they release over their lifetimes is thought to be a key ingredient in galaxy evolution. This energy injection is commonly invoked to explain the tight correlations observed between SMBH mass and the properties of the host galaxy bulge, such as its velocity dispersion \citep{Ferranese_2000} and luminosity \citep{Magorrian_1998, Marconi_2003}.

These scaling relations are thought to be established by powerful, galaxy-wide winds and outflows launched by the AGN \citep[see][for a review]{King_2015}. By expelling gas from the host galaxy and heating its gas reservoirs, such outflows can suppress star formation (SF), a process known as negative AGN feedback, which may also set an upper limit on galaxy mass \citep{Ferranese_2000, Fabian_2012}. Conversely, AGN-driven outflows can trigger positive feedback. By compressing cold gas, they can induce gravitational collapse and enhance SF \citep[e.g.,][]{Rees_1989, Silk_2013, Zubovas_2014_positive}. Over the past decade, spatially resolved spectroscopy with integral field units (IFUs) has made it increasingly possible to observe these outflows, which can reach velocities above $1000\;\kms$ and mass outflow rates of up to $\sim 1000\;\mpyr$ \citep[e.g.,][]{Rupke_2011, Liu2013, Harrison_2014, Wylezalek_2020, Rogemar_2023}. Such outflows consist of a molecular and atomic phase as well as an ionized phase. The ionized part of the outflow is typically identified by mapping optical emission lines such as \OIII\, and searching for kinematic components inconsistent with disk rotation or dynamical equilibrium in the host galaxy.

Although the importance of AGN feedback for galaxy evolution is well established, the lifecycle of an individual AGN episode remains an open question. Early studies linked extended emission-line regions (EELRs) of AGN-ionized gas, spanning several kiloparsecs, to the presence of radio jets \citep{STOCKTON_2006}. The discovery of Hanny's Voorwerp, an ionized gas cloud south of the galaxy IC~2497 whose strong \oiii\,$\lambda\lambda4959,5007$ emission makes it unusually bright in the SDSS $g$ band, subsequently connected EELRs to fading AGN \citep{Lintott_2009, Jozsa_2009, Schawinski_2010, Keel_2012Hanny}. Since the present-day nucleus of IC~2497, at the level of a modest Seyfert or low-ionization nuclear emission-line region (LINER), cannot supply the ionizing flux required by the cloud, the AGN is thought to have faded from a quasar phase within the past $\sim10^{5}\;{\rm yr}$. The cloud still reflects this earlier phase because of the light-travel time to the gas and the finite recombination timescale of the emitting material, making it an ionization echo of past activity \citep{Keel_2017}. Follow-up searches in Galaxy Zoo revealed further such "Voorwerpjes": AGN-ionized clouds at 10--40\;kpc from the galaxy center, several of which lack a sufficiently luminous nucleus. They occur preferentially in disturbed systems and often trace tidal tails \citep{Keel_2012_more}. At higher redshift ($z = 0.2$--$0.6$), ultraluminous \oiii-emitting clouds, the so-called "green beans", are found in galaxies whose mid-infrared Wide-field Infrared Survey Explorer (\textit{WISE}) luminosities are 5--50 times lower than required to power the observed emission, again pointing to a recently faded quasar \citep{Schirmer_2013}. Evidence suggests that AGN "flicker" on and off on timescales of $\sim10^{5}\;{\rm yr}$ \citep{Schawinski_2015}, much shorter than the total SMBH growth time of $\sim10^{7}$--$10^{8}\;{\rm yr}$ \citep{Marconi_2004}. Together, this suggests that a substantial fraction of observed AGN-driven outflows, with dynamical timescales of $\sim 10^6\;{\rm yr}$ \citep{Zubovas_2018} may be fossil relics of earlier activity phases rather than being powered by the current nucleus.

While EELRs only act as a static light-echo for relic AGN radiation, gaseous outflows retain the kinematic imprint of the past AGN-driven phase for a considerable longer time before its pressure drops down to typical interstellar medium values and the velocity gradually decreases \citep{Zubovas2023}. In fact semianalytical estimates show that because of the higher dynamical scale of an outflow of order $\sim 10^{6}\;{\rm yr}$ \citep{Zubovas_2018} compared to the AGN event, up to 60\% of all observed outflows may be fossil outflows \citep{Zubovas_2022}. The expected properties of those relic outflows are explored in hydrodynamical simulations in idealized galaxy bulges \citep{Zubovas2023}. They are expected to show a spatial detachment from the nucleus, an asymmetry in their biconical outflow shape because one cone is expected to stall and collapse earlier than the other and a multiphase structure. The simulations also showed their predominant occurrence in former stronger AGN with a higher eddington ratio and a low gas density compared to the total density including stars, gas and dark matter. Fossil outflows might also be present in our own galaxy, the Milky Way, in the form of the Fermi bubbles, which are giant lobes extending above and below the galactic plane \citep{Su_2010}. They were detected in the $\gamma$-ray regime but are also visible in X-ray and microwave emissions and are speculated to originate from past activity of our central black hole Sgr A$^*$ \citep{Zubovas_2012}.

Both observations of fading AGN and predictions from simulations suggest that a substantial population of fossil outflows may be hiding in inactive galaxies. In this paper, we perform a systematic search for fossil ionized outflows in the Sloan Digital Sky Survey (SDSS) Mapping Nearby Galaxies at Apache Point Observatory (MaNGA) survey, which provides spatially resolved optical spectroscopy of $\sim$10\,000 low-redshift galaxies. We identify a sample of fossil outflow candidates, investigate their outflow properties, and examine a selection of the most promising candidates in detail.

The paper is organized as follows. In Sect.~\ref{sec:Data}, we describe the data sets and the multiwavelength AGN catalog used to exclude galaxies with current nuclear activity. Sect.~\ref{sec:Selection} presents our selection of fossil outflow candidates. In Sect.~\ref{sec:Promising}, we present two particularly promising candidates, and in Sect.~\ref{sec:Discussion} we discuss the properties of the full candidate sample. Our conclusions are summarized in Sect.~\ref{sec:Conclusion}.

To test for correlations between two properties, we use the Kendall $\tau$ rank correlation test and report the $p$-value, i.e., the probability of obtaining a correlation at least as strong as the observed one under the null hypothesis that the two properties are not monotonically correlated. We consider a correlation to be statistically significant if $p < 0.01$. To statistically compare distributions, we use the two-sample Kolmogorov–Smirnov (KS) test and report $p$, the probability of the null hypothesis that the two samples are drawn from the same distribution. Low $p$ values ($p < 0.01$) mean that the two samples are statistically different. Throughout this paper, we adopt a flat $\Lambda$CDM cosmology with $\Omega_{\Lambda} = 0.7$, $\Omega_{\rm m} = 0.3$, and $H_0 = 70\;{\rm km\,s^{-1}\,Mpc^{-1}}$.

\section{Data}
\label{sec:Data}

\subsection{The MaNGA survey}

The MaNGA survey \citep{Bundy2015} is an IFU survey, providing a two-dimensional mapping of optical spectra for $\sim 10,000$ galaxies at low redshift ($0.01 <z<0.15$) with stellar masses $>10^{9}\Msun$. This is achieved with a hexagonal shaped array of fibers, each with a diameter of $\sim 2\arcsec$ resulting in a field of view ranging in diameter from $12\arcsec$ to $32\arcsec$ depending on the apparent size of the galaxy. Two thirds of the MaNGA galaxies are targeted to be covered out to $1.5\;R_e$ and the other third out to $2.5\;R_e$ \citep{Law_2016}. The spatially resolved spectra cover the range of $3622-10,354$\;\AA \; at a resolution of $R\sim 2,000$. 

The reduction and construction of three-dimensional data cubes with a spatial pixel scale of $0.5\arcsec \;{\rm pixel}^{-1}$ combining multiple dithered observations is performed by MaNGA's Data Reduction Pipeline \citep[DRP,][]{Law_2016}. The median reconstructed spatial resolution is $2.54\arcsec$ full width half maximum (FWHM) and the median spectral resolution is $\sigma=72\kms$.

The MaNGA Data Analysis Pipeline \citep[DAP,][]{Westfall_2019, Belfiore_2019} analyzes the data products by the DRP providing properties such as stellar kinematics and emission line properties. The DAP performs the fit in two iterations, first applying the Penalized Pixel-Fitting method \citep[pPXF, ][]{CappellariEmsellem2004, Cappellari_2017} to fit the stellar continuum and recover the stellar kinematics and in a second iteration fitting the emission lines and the stellar continuum simultaneously, while keeping the stellar kinematics fixed. This paper makes use especially of the stellar dispersion maps, noting that the Gaussian profile line dispersion $\sigma_{\rm line}$ needs to be corrected for the effective difference in the instrumental dispersion of the template and the MaNGA data $\sigma_{\rm inst}$ through $\sigma_{\rm line,corr} = \sqrt{\sigma_{\rm line}^2-\sigma_{\rm inst}^2}$. To ensure the quality of the determined quantities, the DAP constructs spatially binned data cubes with each bin reaching a minimum g-band signal-to-noise ratio $S/N>10$ using Voronoi binning \citep{Cappellari_2003}. Because the emission line fits are performed using only a single-Gaussian fit which does not effectively capture any outflow components, they will not be used in this paper.

The {\sc megacubes}\footnote{manga.if.ufrgs.br} by \citet{Riffel2023} provide spaxel-by-spaxel stellar population fits for all MaNGA galaxies as well as emission line profile fits for all spaxels. This allows the reconstruction of the SFR history over different chosen time intervals.

\subsection{Sample Selection}
\label{sec:sample}

We want to identify fossil AGN outflows in currently inactive (i.e., non-AGN) galaxies. Therefore, we first have to exclude the currently active galaxies from the sample. AGN can be identified in several wavelength regimes and each selection method poses different caveats. Thus, a multiwavelength AGN sample is constructed. In total, 967 AGN are identified in the MaNGA sample using an optical emission-line-based catalog from \citet{Alban2023}, a broad-line-based catalog from \citet{Fu_et_al_2023}, a mid-infrared-selected catalog and an X-ray-selected catalog from \citet{Comerford_2024} and a catalog of radio-selected AGN from \citet{Alban2024AGNwinds}.

For more information about the AGN catalogs we refer to the respective papers and to \citet{Alban2024AGNwinds} for a more detailed comparison and discussion of the entire MaNGA AGN sample. They report a sample of 970 AGN using the same catalogs. The discrepancy of the three galaxies is due to the different selection of multiple Plate IFU numbers for one galaxy within the MaNGA sample. 

Removing AGN, duplicate observations, and galaxies with a CRITICAL flag by the DRP leaves us with an initial non-AGN sample of 9,041 galaxies.

\section{Fossil outflow identification}
\label{sec:Selection}

The main aim of this paper, is to identify galaxies with outflow signatures that are (1) present in a galaxy that has not been classified as an AGN by any means, (2) spatially detached from the nucleus, and that (3) are unlikely caused by other processes such as star formation processes or galaxy mergers.

We have addressed (1) by removing all known AGN from the MaNGA sample (see Sect. 2.2.) while in this Sect. we discuss the adopted methodology for addressing (2) and (3).

In AGN, the forbidden \oiii\, line originates mostly in the low-density gas in the narrow-line region and can trace the AGN-ionized gas out to several kiloparsecs \citep{Liu2013, Gatto_2024}. It is a strong and easily observed line and suffers relatively little from dust obscuration compared to optical emission in the central region \citep{Heckman_Best2014}. It is therefore widely used as a gas outflow tracer in low- and intermediate-redshift AGN \citep{Liu2013, Zakamska2014, Wylezalek_2020, de_Oliveira_2021}. In particular, \citet{Wylezalek_2020} showed that two to three times as many MaNGA-selected AGN candidates exhibit enhanced \oiii\, kinematics compared to non-AGN. In this paper, we focus our efforts on finding spatially detached ionized outflows traced by the \oiii\, emission line. 

\subsection{Identifying ionized gas signatures}
\label{sec:selection_criteria}

\begin{figure}[t]
   \centering
   \includegraphics[width=\hsize]{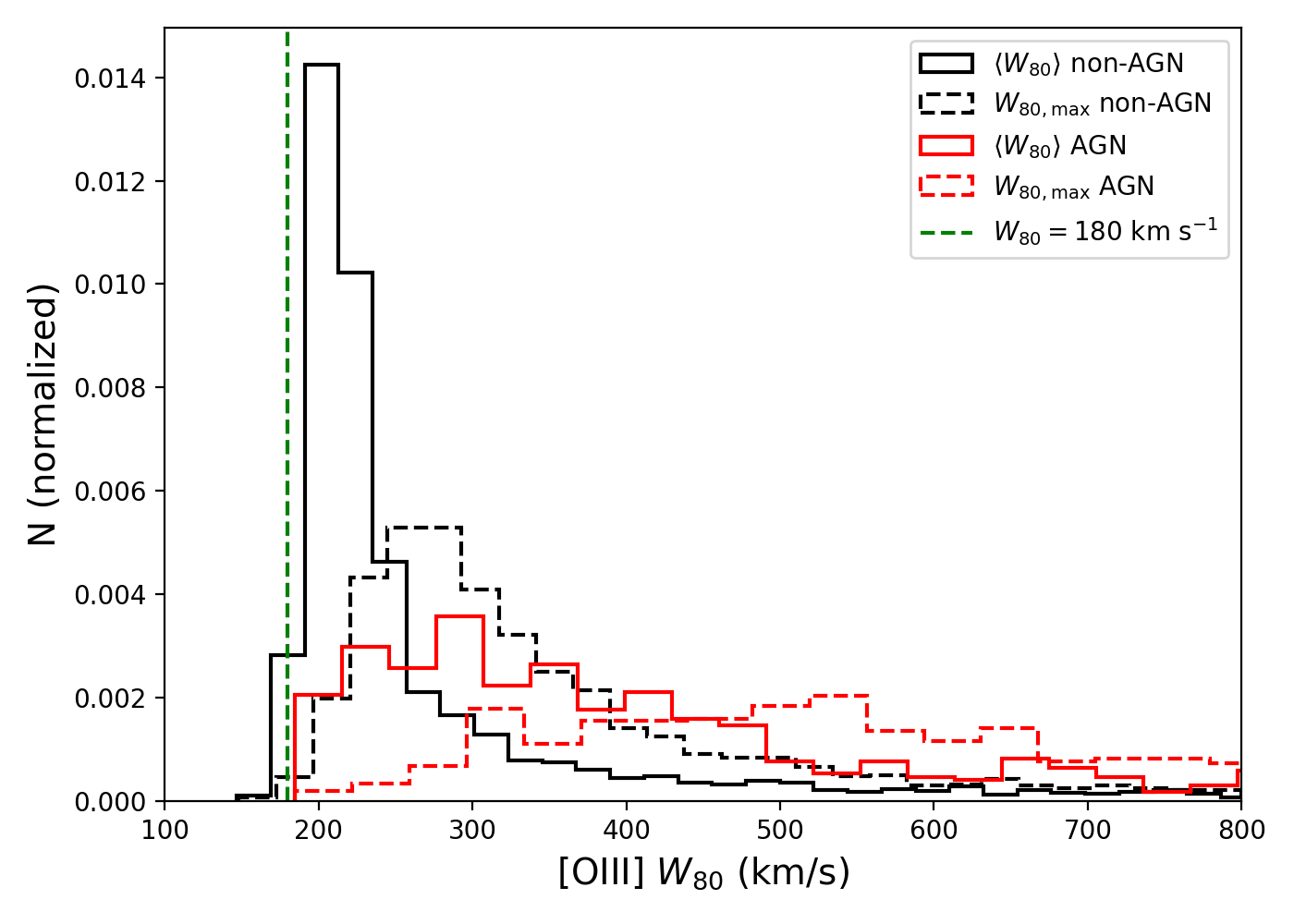}
      \caption{Normalized distributions of mean and maximal \oiii\, line width $W_{80}$ which pass the fractional elevation ($R=1.5$) per galaxy. In black we show the distributions corresponding to the non-AGN sample and in red the distributions corresponding to the AGN sample. Solid lines depict the mean \oiii\, line $\langle W_{80}\rangle$ per galaxy distributions across all galaxies in the respective samples including only the spaxels that pass the $S/N$ and the fractional cuts. The dotted distributions show the normalized distribution of maximal \oiii\, line $W_{80, \rm max}$ per galaxy across all galaxies in the respective samples that pass the cuts. The distribution of mean $\langle W_{80}\rangle$ per galaxy only considering fractionally elevated spaxels peaks at low $W_{80}$ values close to the spectral resolution ($\sim180\kms$). Many galaxies show maximal fractionally elevated $W_{80,{\rm max}}$ values not even surpassing $300\kms$.
      }
         \label{fig:dist_mean_max_W80}
\end{figure}

Disturbed gas kinematics often manifest as broad, low-amplitude emission line components, making careful modeling of the \oiii\, line profile essential. The DAP catalog fits emission lines with only a single Gaussian component, which is insufficient for our purposes. We therefore adopt the best-fit models from \citet{Alban2024AGNwinds}, who fit the \oiii\, spectrum of each spaxel with up to two Gaussian components using a least-squares algorithm applied simultaneously to both lines of the \oiii\, doublet. Further details of the fitting procedure are provided in Sect. 3 of \citet{Alban2024AGNwinds}.

From the best-fit models we compute the $W_{80}$ line width, defined as the velocity interval enclosing 80\% of the total flux. This metric captures emission from broad components associated with kinematically disturbed gas without being overly sensitive to low-S/N emission, and allows straightforward comparison across profiles fit with different numbers of components. 

The signal quality has a significant impact on the measurements of the emission line width. We only use spaxels with \oiii\, line amplitude over noise $S/N>7$\footnote{Given their tight correlation \citep{Belfiore_2019}, we refer to $A/N$ as the $S/N$.}. The $S/N$ threshold of 7 is chosen to maximize the number of sources while avoiding contamination from low $S/N$ spectra. 

The width of \oiii\, profiles can trace AGN feedback, but the observed width reflects both gravitational kinematics and non-gravitational kinematics driven by AGN or star formation feedback. Disentangling these contributions is essential for assessing how much the \oiii\, gas is truly disturbed. 

To overcome these limitations, we normalize the \oiii\, $W_{80,{\rm \oiii}}$ by the stellar $W_{80,\star}$. This correction is motivated by the well-established correlation between \oiii\, and stellar velocity dispersions in AGN host galaxies \citep[e.g., ][]{Nelson_1996, Boroson_2003, Sexton_2021}, and has previously been used to isolate AGN-driven feedback \citep[e.g., ][]{Woo_2016, Ayubinia_2023}. Since stellar kinematics are subject to the same gravitational potential and beam-smearing effects, any excess in the ratio $R = W_{80,{\rm \oiii}} / W_{80,\star}$ reflects non-gravitational motions attributable to AGN or star formation-driven feedback. We make use of the stellar dispersion $W_{80,\star}$ that is calculated from the DAP binned stellar kinematic fits with $W_{80,\star} = 2.563\sigma_\star$. We first apply the $\sigma_\star$ quality mask provided by the DAP on both the \oiii\, and stellar $W_{80}$ maps and then select all spaxels with $R > 1.5$ \citep{Kukreti_2025}.

In a sample of $\sim 160,000$ star-forming galaxies with properties $z<0.7$, $8<{\rm log}(M_\star/M_\odot)<11.5$ and $-3 < {\rm log} ({\rm SFR}/M_\odot{\rm yr}^{-1}) < 2$, \citet{Cicone_2016} showed that the gas velocity dispersion hardly exceeds a corresponding $W_{80}\sim 380\, \kms$. Also \citet{Bizyaev_2022} found a mean maximum gas velocity of $212\, \kms$ for central star formation driven biconical gas outflows in MaNGA measured via the maximum profile width. We therefore also implement an absolute cut of $W_{80} > 300 \, \kms$, keeping in mind that this cut leaves room for some contamination of highly ionizing stellar feedback in the resulting sample. This is discussed in Sect. \ref{SF_feedback}. With this additional cut we remove the large amount of low $W_{80}$ regions that pass the fractional cut (Fig. \ref{fig:dist_mean_max_W80}) coming mainly from galaxies that are dominated by star formation (e.g., Fig. \ref{fig:9496-6101_SF}) \citep{Heckman_2015}.

The criteria described in this Sect. responsible for selecting the kinematically disturbed region (KDR) further reduce our galaxy sample to 2,835 galaxies from the initial non-AGN sample of 9,041 galaxies (see Sect. \ref{sec:sample}).

\subsection{Clustering of spaxels with outflow signatures}

Having identified the KDR in the \oiii\, emission line, we further require that these kinematically disturbed spaxels form spatially coherent structures rather than being scattered randomly across the galaxy. We therefore apply a clustering algorithm as described below. 

The Density-Based Spatial Clustering of Applications with Noise \citep[DBSCAN, ][]{Ester_1996} clusters objects or points at high density, separated through regions with lower object density. Unlike other partitioning cluster methods like the k-means-algorithm or hierarchical clustering methods, no fixed number of clusters has to be defined in the beginning and it can deal with noise (see below). The core concept of the algorithm is to define a distance $\varepsilon$, which is the maximum distance between two points to be considered neighbors. If a point has a minimal number of points ($MinPts$) lying inside this radius it is considered a Core point. The cluster stops at border points that are still included, but do not have $MinPts$ points as neighbors. Noise points are neither Core points nor Border points and are not included in any cluster.

This algorithm poses the possibility, apart from being able to detect noise, to cluster regions that show a high density of elevated signatures but that are not necessarily directly connected. However, a downside is that if the elevated signatures form a narrow structure that is longer than the resolution limit, the algorithm will not properly detect it because it does not form a dense region (Fig. \ref{fig:only_CCL_DBSCAN}).

To overcome the missing detection of these narrow structures, we also implement the Connected Component Labeling \citep[CCL, ][]{Zuo_2023} algorithm. In its simplest form, it extracts spatially connected regions. We use 8-connectivity where diagonal components are considered connected as well. To group objects together, first a minimal number of connected objects $MinPts$ needs to be found.

\subsubsection{Minimal resolved region size}

The spatial resolution of our data is determined by the r-band point spread function (PSF) FWHM which is reconstructed by the DRP for each galaxy. To select galaxies that have significantly large KDRs, for each galaxy we calculate the number of spaxels $MinPts$ that corresponds to an aperture with radius $d_{\rm PSF,px}/2$, where $d_{\rm PSF,px}$ is the extent of the PSF FWHM in pixels, calculated from the individual reconstructed PSF FWHM in arcsec. In this way, perfectly dense circular kinematically elevated regions are detected and if they deviate from a circular shape, the minimal number of spaxels still ensures a sufficiently dense region, that is not only a small filament with length larger than $d_{\rm PSF,px}$. The minimal number of spaxels we consider forming a region larger than the PSF FWHM varies from $MinPts = 14$ for a minimal achieved $\rm PSF\; FWHM \approx 2.14\arcsec$ to $MinPts = 32$ for the maximal $\rm PSF\; FWHM \approx 3.19\arcsec$ and takes a mean value of $MinPts = 19.7$.

\subsubsection{Applying clustering}

\begin{figure*}[t]
	
    \includegraphics[width=\textwidth]{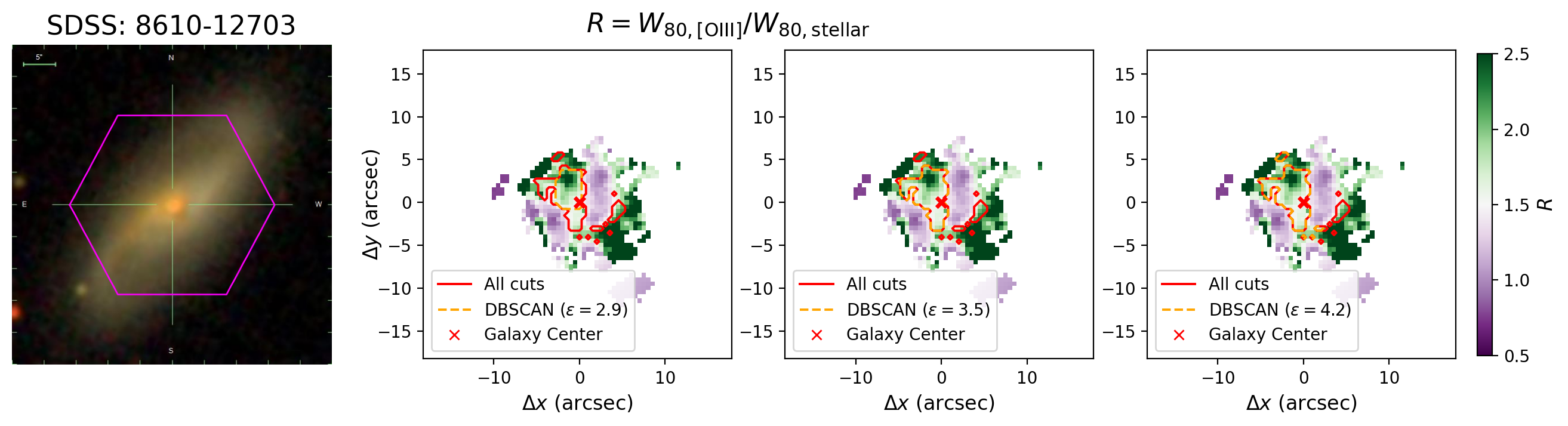}

    \caption{DBSCAN clustering of the kinematically elevated region with varying $\varepsilon$. The left panel shows the SDSS \textit{gri} composite image of galaxy 8610-12703 and the other panels the ratio $R = W_{80,{\rm \oiii}} / W_{80,\star}$ maps of galaxy with increasing radius $\varepsilon$ taking the values 2.9, 3.5 and 4.2 from left to right. The red contours show the elevated regions selected by the $S/N$ cut and the kinematic $W_{80}$ cuts and the orange dashed contour shows the clustered region by the DBSCAN algorithm. This galaxy is included in the selected fossil AGN outflow candidates sample.
    }
    \label{fig:DBSCAN_epsilon}
\end{figure*}

\begin{figure*}
	
    \includegraphics[width=\textwidth]{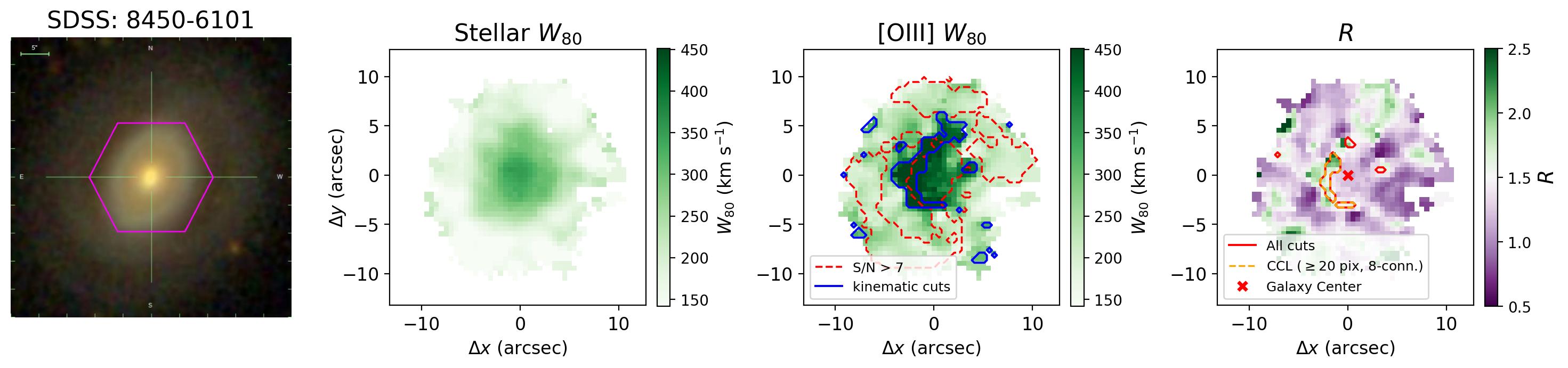}
    \includegraphics[width=\textwidth]{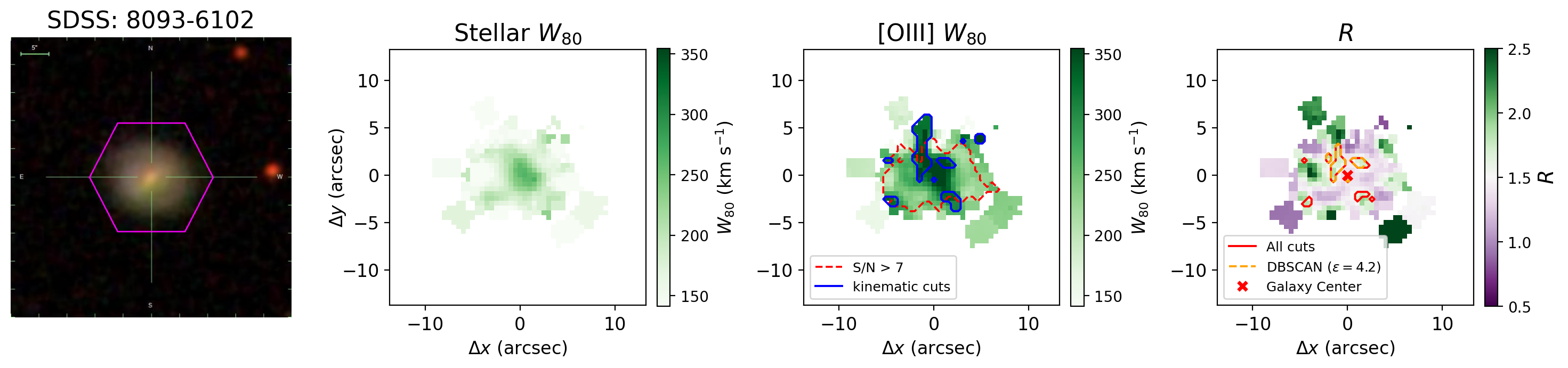}

    \caption{Two examples of galaxies, that have only been selected with the CCL and DBSCAN algorithm. The top panel row shows from left to right the SDSS $gri$ composite image of galaxy 8450-6101, the stellar $W_{80}$ map, the \oiii\, $W_{80}$ map and the $R$ map. The red dashed contours in the \oiii\, $W_{80}$ map represent spaxels that pass the $S/N$ cut and the blue contours the spaxels that pass the kinematic cuts. In the $R$ map the KDRs can be seen in solid red contours and clustered region by the CCL algorithm in dashed orange.
    The lower panel row show the same panels except for galaxy 8093-6102 that was only selected with the DBSCAN algorithm. The only difference is that the orange dashed contours in the $R$ map shows the region selected by the DBSCAN algorithm with $\varepsilon=4.2$. Here, the strength of this algorithm is used that detects a KDR, if enough disturbed spaxels lie sufficiently dense together that are not directly connected.
    }
    \label{fig:only_CCL_DBSCAN}
\end{figure*}

We can now apply the DBSCAN and CCL algorithms to find significantly large detections of KDRs. Only spaxels that fulfill the quality and kinematic cuts as described in Sect. \ref{sec:selection_criteria} are included in the clustering and all other spaxels will be ignored by the algorithms.

For the DBSCAN algorithm, we first determine the minimal distance $\varepsilon$ of two points to be considered neighbors. It has a lower limit because if $\varepsilon$ is chosen too low, no initial core point can be set, which has the upper range of $MinPts = 32$ (maximal found PSF FWHM) neighbors within the radius $\varepsilon$. So, the lower limit for $\varepsilon$, when only perfectly dense circular regions ($MinPts = \pi \varepsilon^2$) are detected is $\varepsilon> 3.2$. However, we also want to allow for regions that are not perfectly circular, but can be elongated and distorted. Therefore a higher $\varepsilon$ needs to be chosen. Fig. \ref{fig:DBSCAN_epsilon} illustrates how the size of the clustered region varies with different choices of $\varepsilon$. For this galaxy $MinPts = 25$, which gives us a minimal $\varepsilon = 2.9$. It can be seen that at $\varepsilon = 2.9$ the connected region is not sufficiently dense for DBSCAN to connect all spaxels with elevated values. Moving up in $\varepsilon$, more of the connected region is clustered and even some extended, not connected points are included.

Because the region of kinematic elevation sometimes forms a thinner, less dense region or is truncated, occasionally the DBSCAN algorithm does not recognize it as a dense cluster. Therefore, we use the CCL algorithm, which groups the elevated spaxels if it detects $MinPts$ elevated spaxels with 8-connectivity. An example of such a galaxy is shown in the top panel of Fig. \ref{fig:only_CCL_DBSCAN}. The CCL algorithm detects 357 galaxies with $MinPts$ connected kinematically elevated spaxels.

Now, we choose a $\varepsilon$ that detects most of the connected regions but also shows the advantage of the DBSCAN algorithm that a cluster is recognized if they lie sufficiently dense together, even if there is a spaxel between two elevated ones. An example of a galaxy that was only detected by DBSCAN is shown in the bottom panel in Fig. \ref{fig:only_CCL_DBSCAN}. With $\varepsilon= 4.2$, 33 galaxies are detected that were not detected by CCL and only 6 galaxies are missed, which were only detected by CCL. The DBSCAN algorithm selects 384 galaxies, where at least one cluster is found. With this choice, 90\% of all galaxies that were detected either by CCL or DBSCAN (390), were detected by both CCL and DBSCAN (351).

\subsection{Cleaning of the final sample}

In a final step, we want to exclude major galaxy mergers from the final sample that influence the gas kinematics. Inspection showed that many clear major mergers were missed by some preexisting MaNGA galaxy merger catalogs. Therefore, we performed a visual inspection to exclude $N=59$ galaxy mergers. During the visual inspection, we encountered some galaxies, where the region selected as a spatially detached KDR is only detected in one Voronoi bin in the outskirts of the galaxy. \citet{Westfall_2019} state that for larger distances from the galaxy center the formally correct $S/N$ for the binning falls short of the desired threshold of $S/N > 10$ which indicates that the stellar kinematic fits at larger radii cannot fully be trusted. On the other hand, at lower $S/N$ the \oiii\, line fitting is prone to noise fitting. We therefore also exclude all galaxies ($N=68$) from the final sample where a clustered KDR is only detected in one Voronoi bin. An example of such a galaxy is shown in Fig. \ref{fig:singlebin}.

In the following, all the selection criteria to find candidate fossil outflow regions (CFORs) that are implemented on the initial non-AGN sample ($N=9,041$) are summarized. We report the number of galaxies $N$ where some region still fulfills the criteria in brackets behind each step:
\begin{itemize}
    \item[(i)] Quality cut: \OIII\, $S/N > 7$ ($N=6,499$)%\hspace{1.2cm} AND
    %\\ AND
    \item[(ii)] Kinematics relative cut: $R>1.5$ with $R = W_{80,\oiii} / W_{80,\star}$ ($N=5,243$) %\hspace{0.77cm} AND
    %\\AND
    \item[(iii)] Absolute cut: $W_{80,\oiii}> 300 \, \text{km\,s}^{-1}$ ($N=2,835$)  %\hspace{0.87cm} AND
    %\\AND
    \item[(iv)] Clustering: DBSCAN with $\varepsilon=4.2$, $MinPts = \pi(d_{\text{PSF,px}}/2)^2$ OR CCL with $MinPts$ ($N=390$)  %\hspace{2.9cm} AND
    %\\AND
    \item[(v)] Cleaning: discard galaxy mergers and detections in only one Voronoi bin ($N=269$)
\end{itemize}
These criteria select 269 unique galaxies as candidates hosting fossil AGN-driven outflows. 

Within our sample of 269 galaxies, some CFORs show an attachment to the galaxy center. Often, these galaxies are observed face-on. In these cases, we cannot fully determine whether the observed outflows are driven by an AGN or whether they are of fossil nature even though we removed AGN from our sample as best as possible (see Sect. \ref{sec:sample}). Another possibility is a very recent shutdown of the AGN. 

In 112 of the 269 galaxies, we detect a full detachment of the CFOR from the galaxy center.

\section{Promising fossil AGN outflow candidates}
\label{sec:Promising}

\begin{figure*}[!htbp]
    \includegraphics[width=\textwidth]{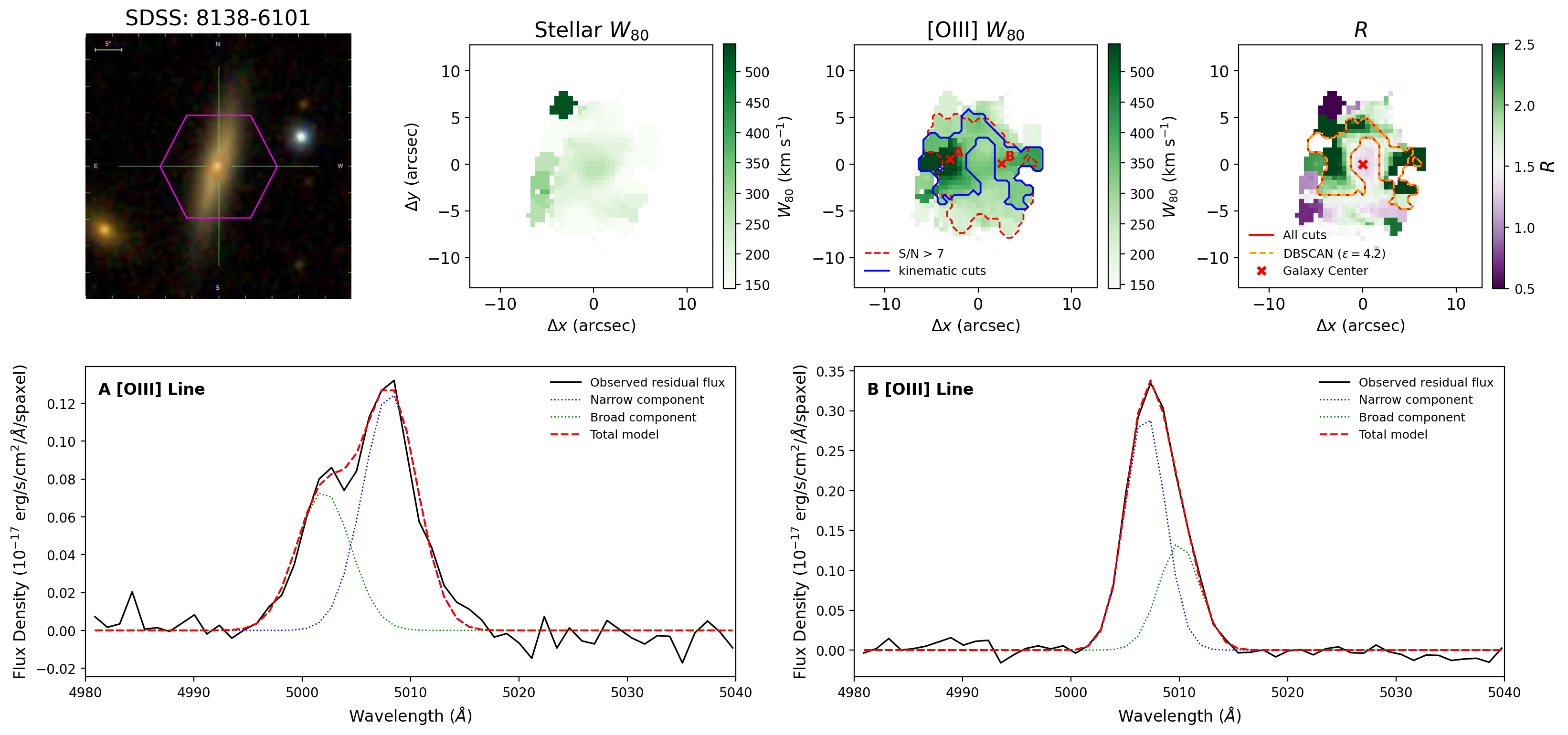}
    \includegraphics[width=0.273\textwidth]{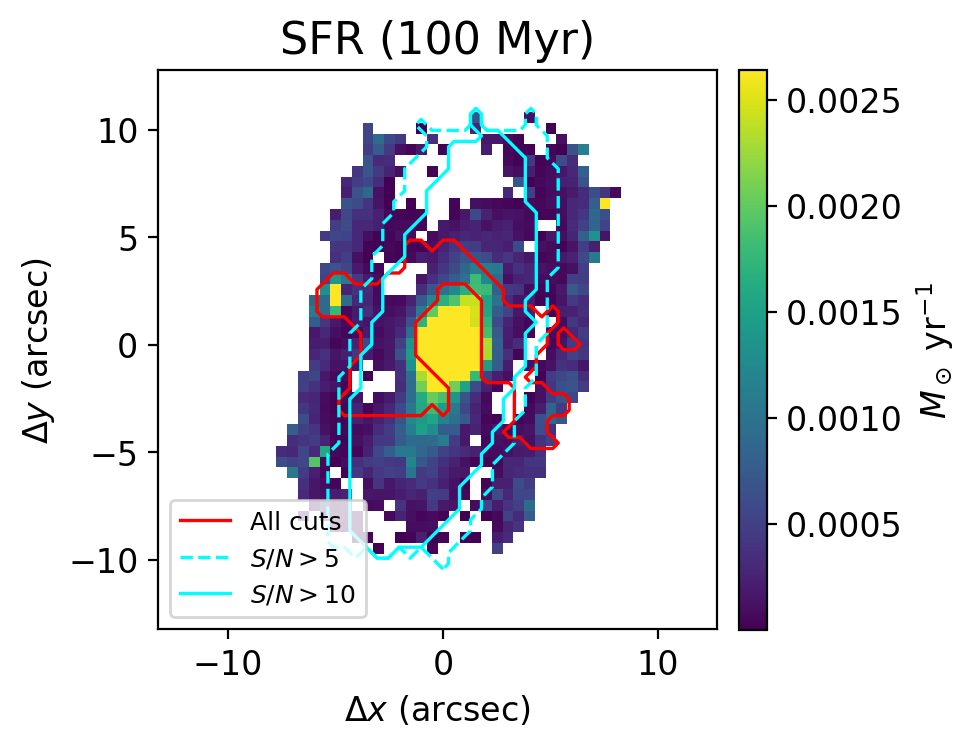}
    \includegraphics[width=0.727\textwidth]{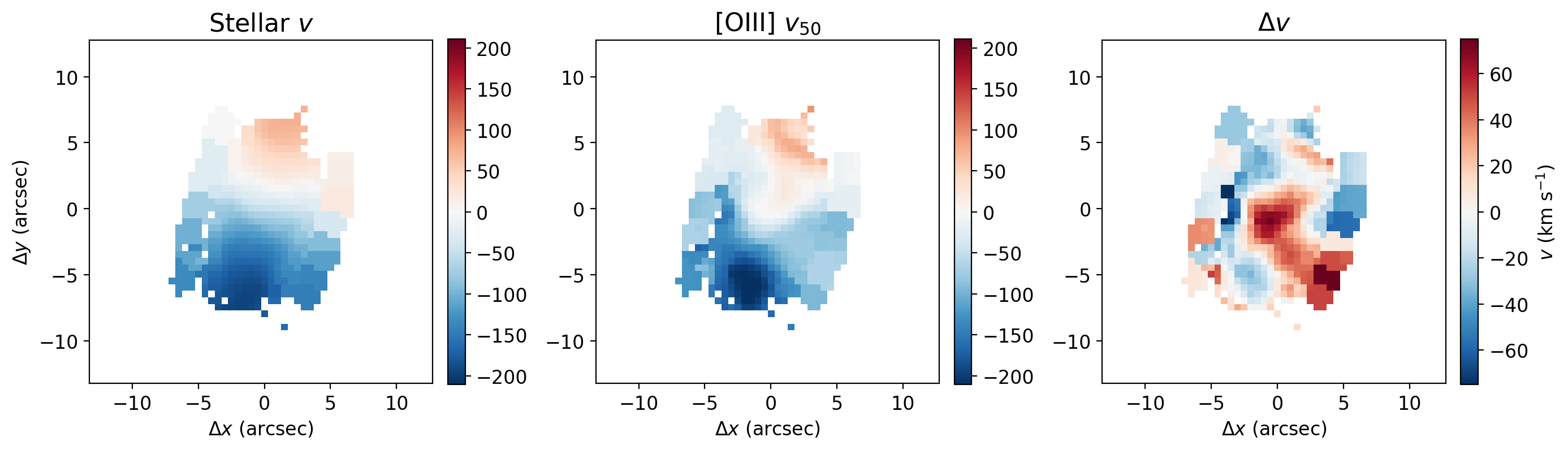}
    \includegraphics[width=0.49\textwidth]{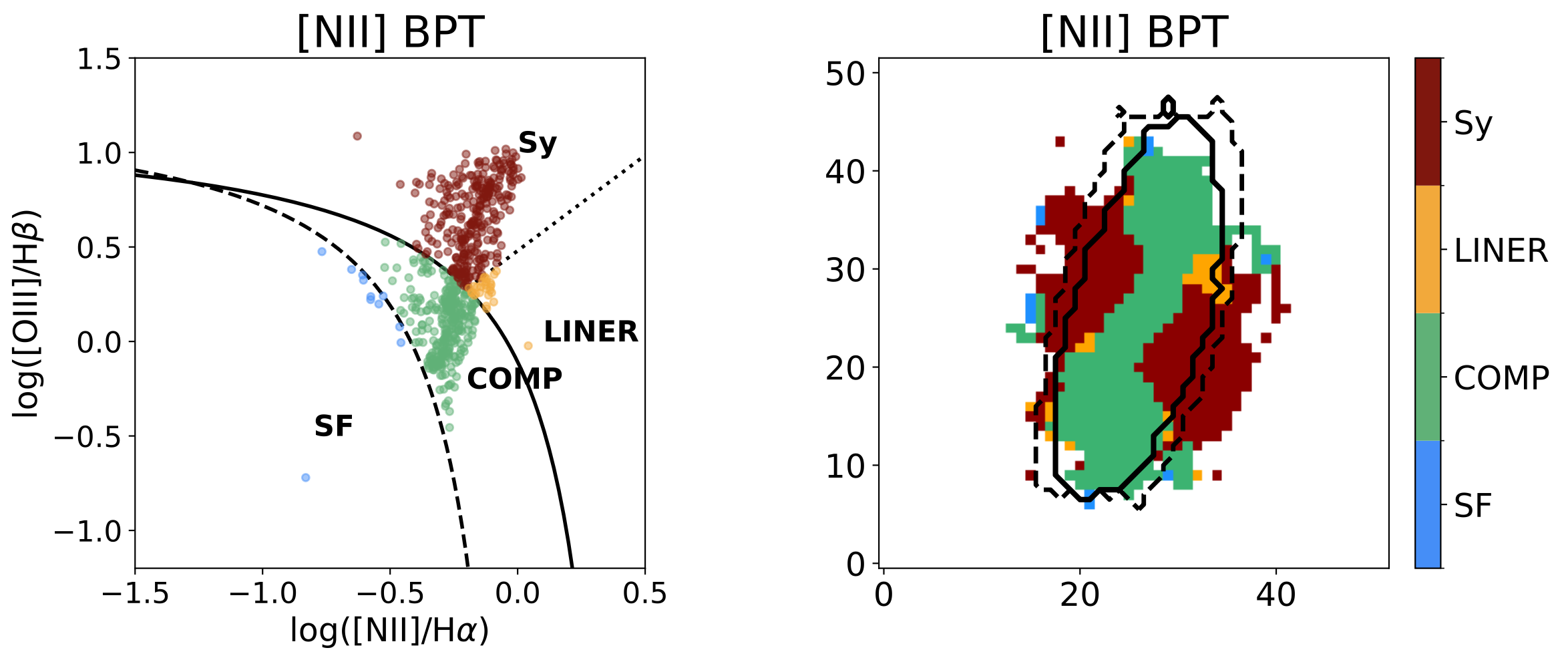}
    \includegraphics[width=0.49\textwidth]{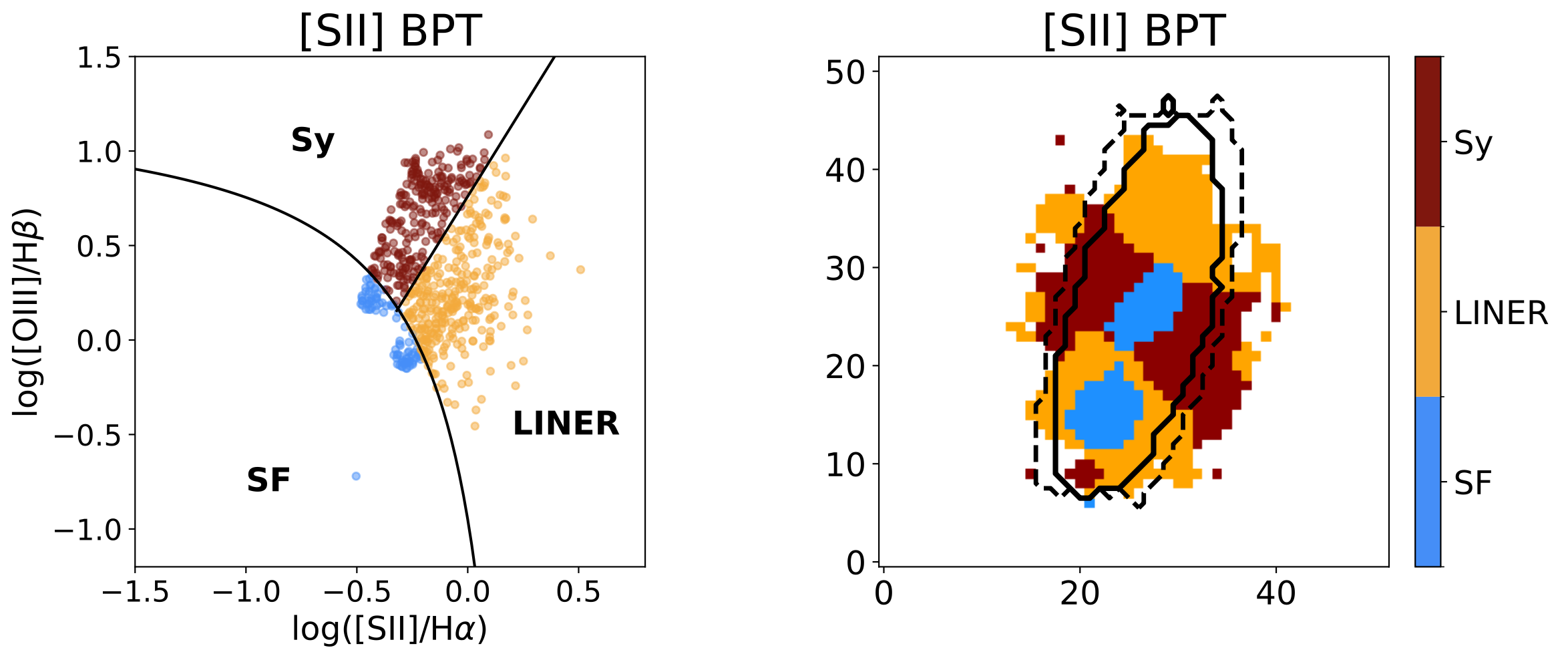}
    \includegraphics[width=0.49\textwidth]{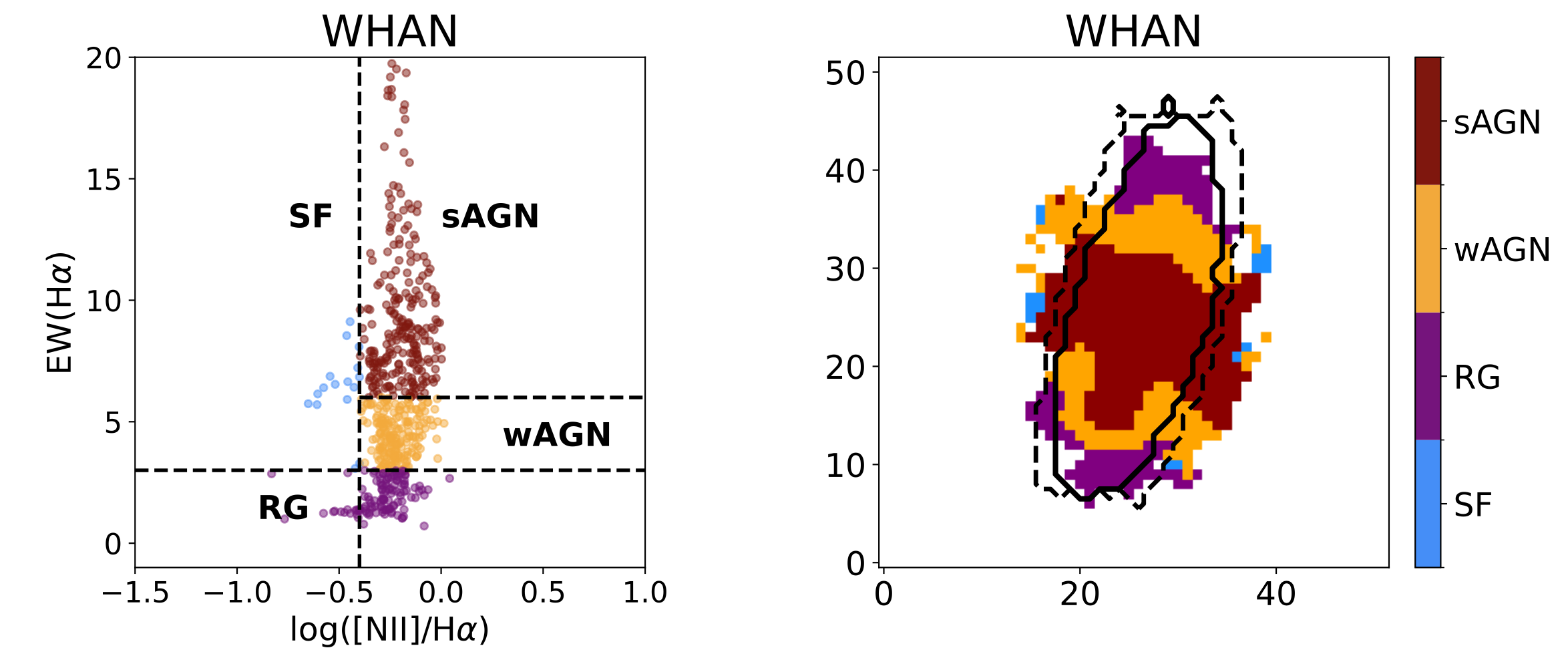} \hspace{0.19cm}
    \includegraphics[width=0.49\textwidth]{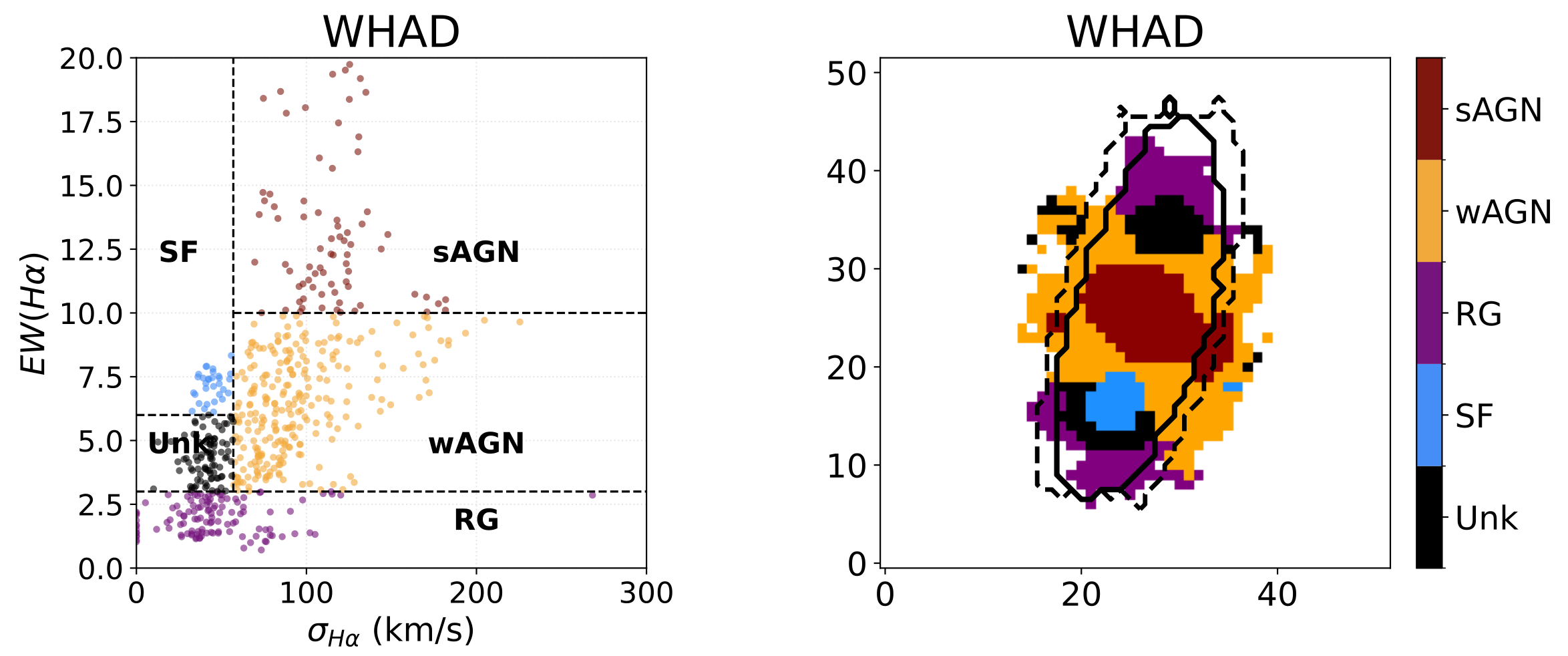}
    
    \caption{Maps and spectra of promising fossil outflow candidate 8138-6101. The top panel row are the same as in Fig. \ref{fig:only_CCL_DBSCAN} in the lower panel row with additional mark for the galaxy center. The panels in the second row show zoomed in spectra of the \oiii\, line in the rest wavelength frame of the with a red cross highlighted spaxel on the \oiii\, $W_{80}$ map. In black the observed residual flux with subtracted stellar continuum is plotted and in dotted blue and green respectively the fitted narrow and broad component. Here it can be seen that both components can have similar widths associated with two distinct kinematical features from the ordinary host and the outflow. The red dashed line shows the total fitted model. In the third panel row the SFR over the last 100 Myr on the left and LOS velocity maps in the other three panels are shown. The red contours in the SFR map show the KDR and the cyan dashed and solid contours respectively show the {\sc megacubes} $S/N > 5$ and $S/N > 10$ masks. The first velocity map shows the stellar velocity, the second the best fit \oiii\, LOS velocity and the third velocity map shows the residual velocity $\Delta v=v_{50,\oiii}-v_{\rm stellar}$. The fourth panel row shows the \nii\, BPT and \sii\, BPT diagrams and their resolved counterparts next to it and the fifth  panel row similarly shows the WHAN and WHAD diagram from \citet{Jaison_2026}. Note that the maps and pictures are oriented north up, east left.
    }
    \label{fig:8138-6101_final_plot}
\end{figure*}

\begin{figure*}[!htbp]
    \includegraphics[width=\textwidth]{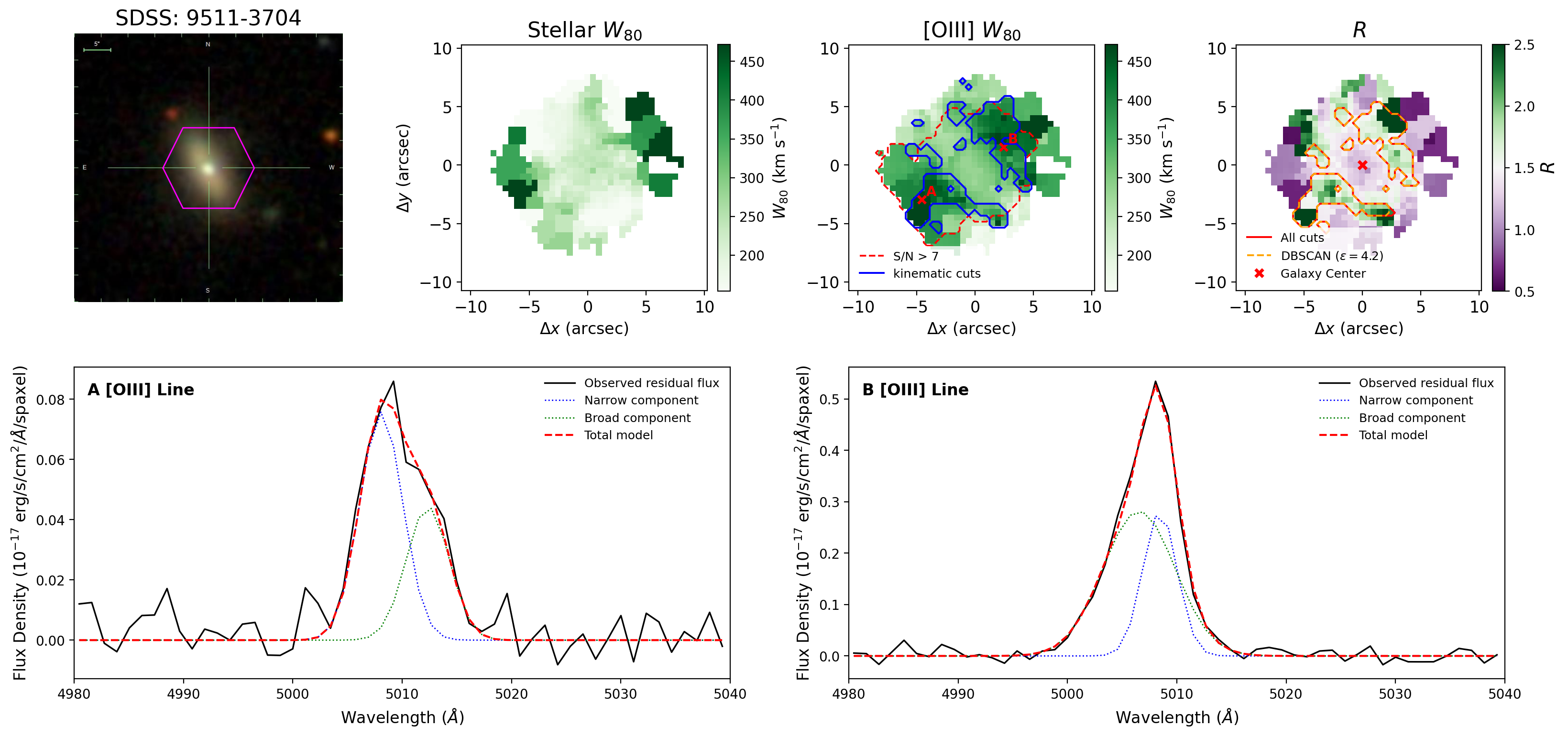}
    \includegraphics[width=0.265\textwidth]{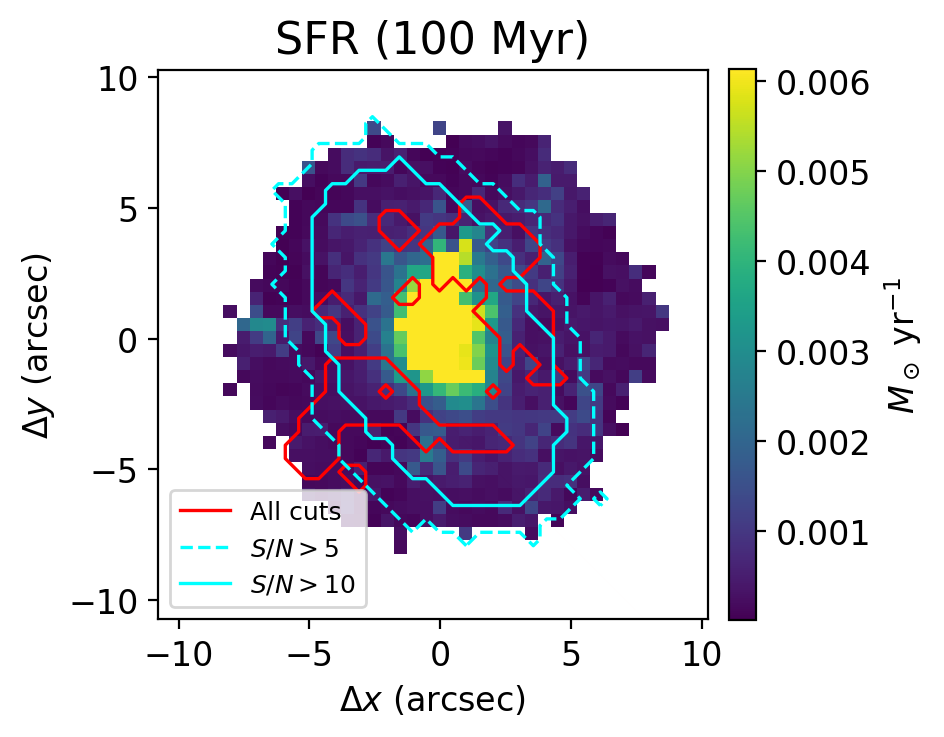}
    \includegraphics[width=0.73\textwidth]{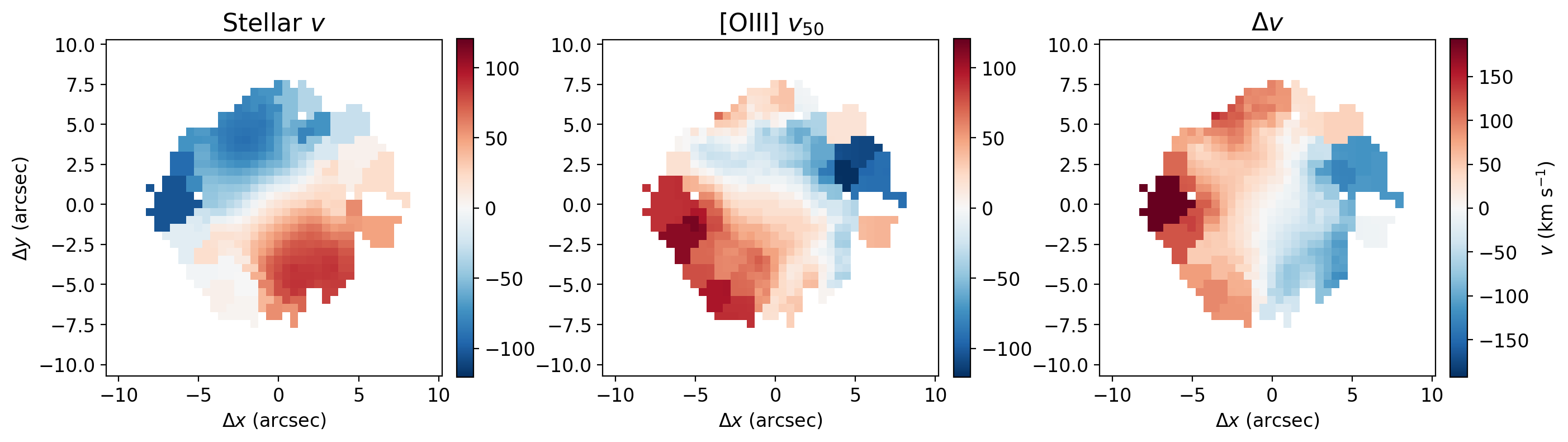}
    \includegraphics[width=0.49\textwidth]{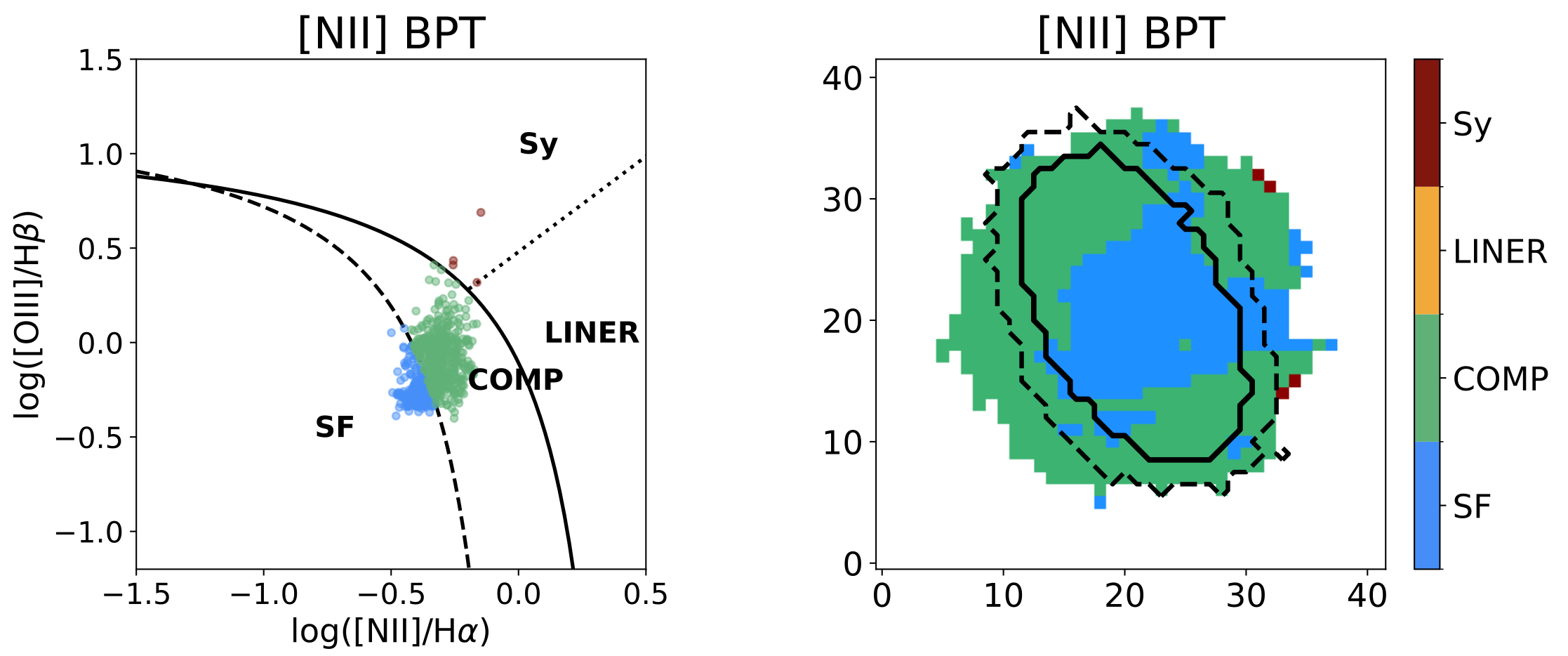}
    \includegraphics[width=0.49\textwidth]{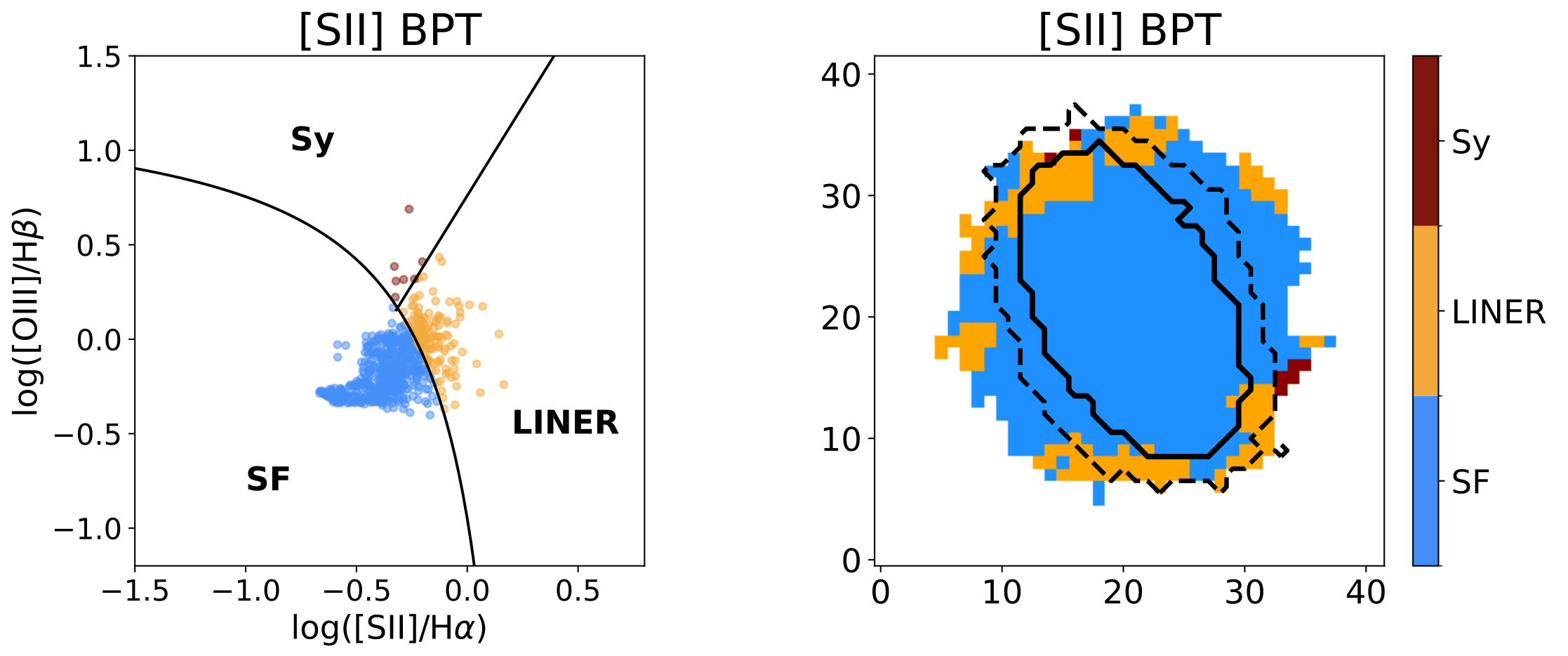}
    \includegraphics[width=0.49\textwidth]{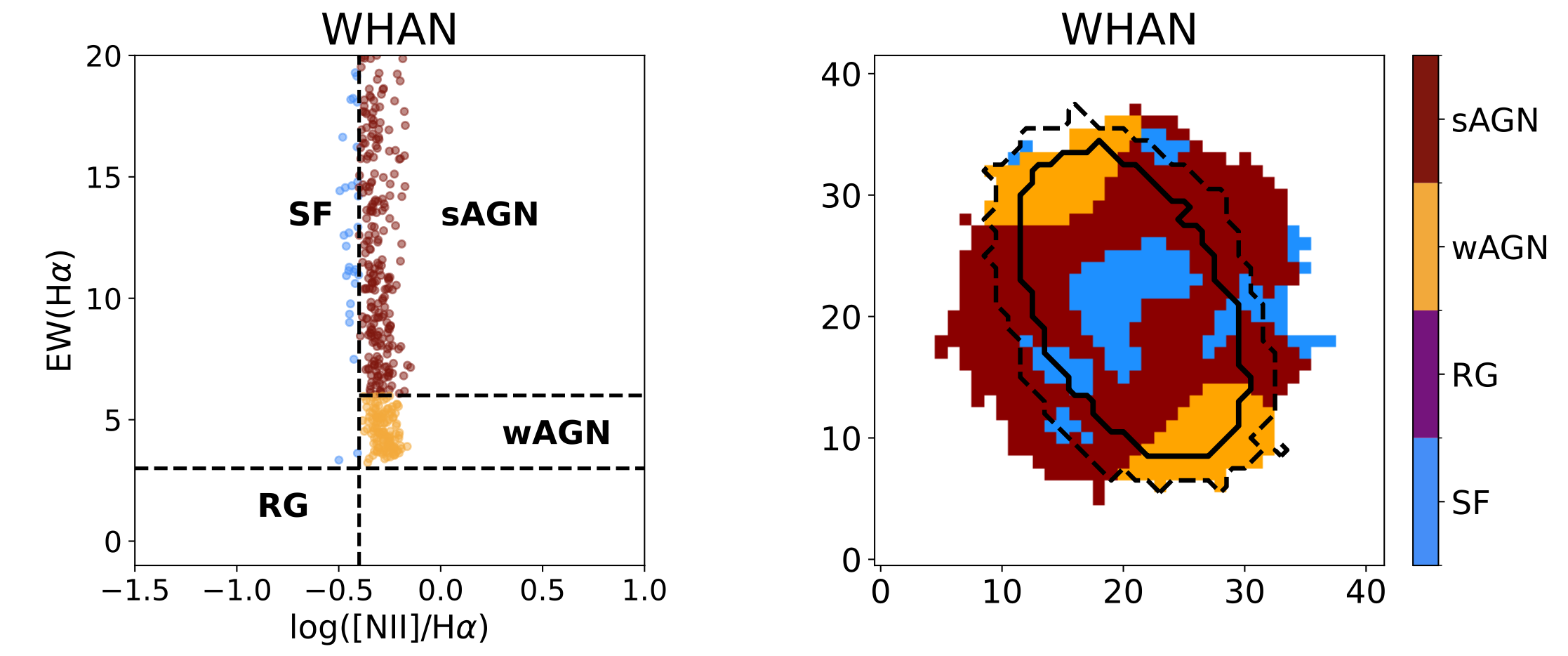} \hspace{0.19cm}
    \includegraphics[width=0.49\textwidth]{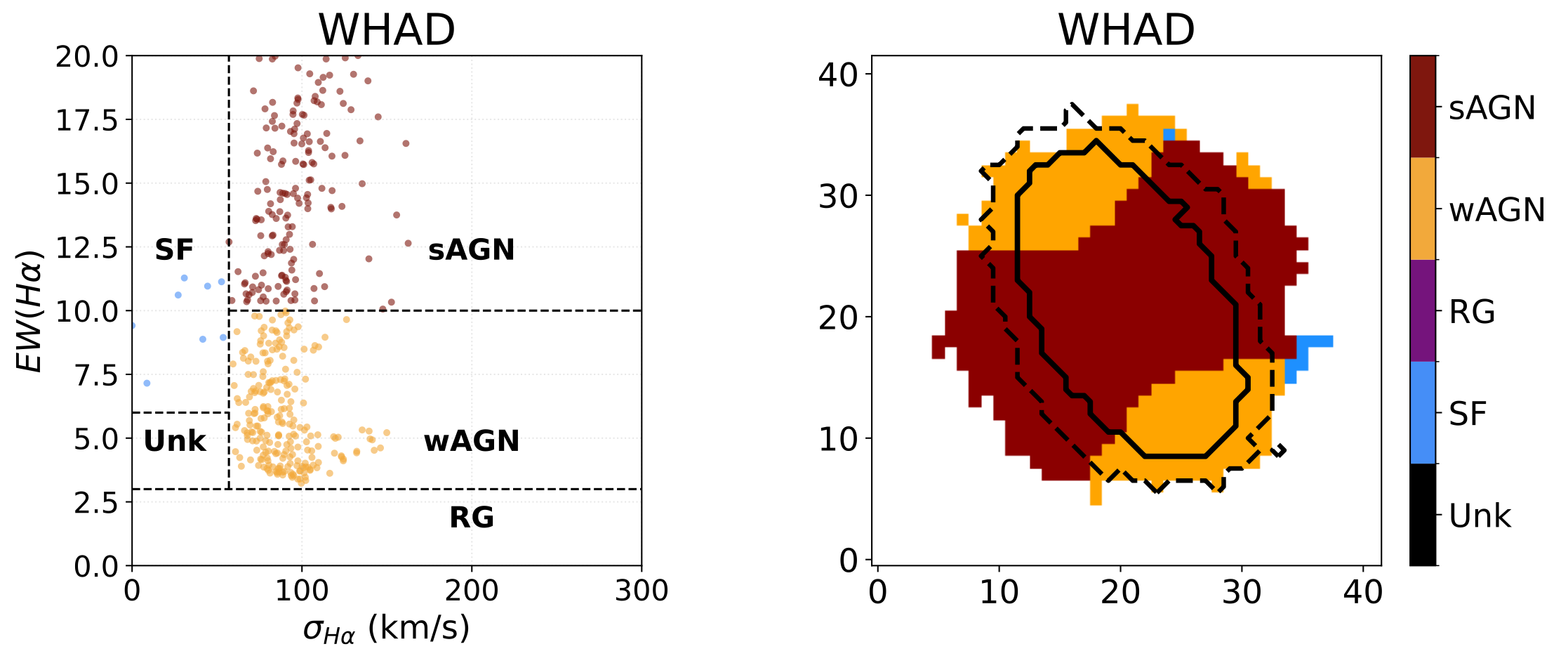}
    
    \caption{Maps and spectra of promising fossil outflow candidate 9511-3704. Same panels as in Fig. \ref{fig:8138-6101_final_plot}.
    }
    \label{fig:9511-3704_final_plot}
\end{figure*}

Through visual screening, we identified a set of promising fossil AGN outflow candidates that show the predicted asymmetric biconical outflow structure in addition to the detachment from the nucleus \citep{Zubovas2023}.

In the following, we present a selection of two promising candidates. In addition to the kinematics, we also discuss their behavior in the optical line diagnostic Baldwin, Phillips \& Terlevich (BPT) diagrams \citep{Baldwin_1981, Veilleux_1987} which use the relative intensities of strong forbidden and permitted emission lines to differentiate between different ionization sources. The separation of the strictly star forming galaxies and the AGN population is primarily done in the \OIII/H$\beta$ vs. \NII/H$\alpha$ diagram (\nii\, BPT) whereas the \sii\,$\lambda\lambda$6716,6731/H$\alpha$ diagram (\sii\, BPT) is used to separate AGN from LINERs \citep{Heckman1980}. To minimize the contamination of LINERs with the weakest emission lines that are probably not powered by an AGN \citep{CidFernandes_2011}, the additional cut of the H$\alpha$ equivalent width $W_{{\rm H}\alpha}> 3$\AA \; is superimposed. While AGN are classified using BPT diagnostics only in a central aperture, resolved BPT diagrams \citep{Wylezalek_2018} can detect galaxies that lack central AGN emissions or might be hidden behind large column densities in the center, off-nuclear AGN or relic AGN. The WHAN diagram \citep{CidFernandes_2011}, uses only the strongest optical lines H$\alpha$ and \NII\, directly dealing with low $W_{{\rm H}\alpha}$ retired galaxies. It can be performed for galaxies with lower quality and also shows the population of passive galaxies that show no or only weak emission lines. A similar diagram, the WHAD diagram \citep{Sanchez_2024_WHAD} uses only the H$\alpha$ line strength and width. It makes use of the different ionization sources producing different velocity dispersions. This diagram also divides weak (wAGN or AGN powered LINER) and strong AGN (sAGN or Seyfert in BPT) with respectively lower and higher $W_{{\rm H}\alpha}$ like the WHAN diagram but adds an unknown region at lower $\sigma_{{\rm H}\alpha}$ and intermediate $W_{{\rm H}\alpha}$ between the star forming and the retired region.

\textbf{Galaxy 8138-6101} (MaNGA ID: 1-339010) at redshift $z = 0.031$ is classified as a spiral galaxy from the Galaxy Zoo 1 project \citep{Lintott_2011}. The CFORs in the $W_{80}$-map (Fig. \ref{fig:8138-6101_final_plot}) show a clear detachment from the nucleus and are lopsided towards the east side of the galaxy. The predominance of the outflow on the east side is more clear from the two spectra in the lower panels, where a more dominant broad component in point A is observed. Looking at the relative elevation of the line width with respect to the stellar kinematics in the top right panel, a biconical shaped outflow along the minor axis of the galaxy can be observed. The outflow velocities reach large \oiii\, line widths well over $W_{80}>500\,\kms$ in the CFOR on the east side of the galaxy.

The stellar velocity map in Fig. \ref{fig:8138-6101_final_plot} shows a profile that is expected for rotation with a rotation axis in the line-of-sight (LOS) velocity along the galaxy minor axis because the galaxy is observed relatively edge on. The \oiii\, velocities seem to follow the rotation with some differences which are visible in the residual $\Delta v$ map. Here the central region shows a redshift of the ionized gas compared to the stellar velocity. This can be interpreted as inflowing gas that separates the outflow from the galaxy center and is also observed for fossil outflows in simulations \citep{Zubovas2023}.

Especially the resolved BPT diagrams, also shown in Fig. \ref{fig:8138-6101_final_plot} show similar regions with AGN signatures that are suggested by the kinematic analysis. While the \nii\, BPT classifies the central region as composite, the \sii\, BPT detects a SF region in the galaxy center. In the WHAD diagram gas turbulences as a result of the remnant AGN activity could cause higher H$\alpha$ velocity dispersions and could push the region into the sAGN domain which would explain the attached signatures to the galaxy core.

\textbf{Galaxy 9511-3704} at redshift $z = 0.027$ also shows a clear detachment from the nucleus with polar outflows along the galaxy minor axis (Fig. \ref{fig:9511-3704_final_plot}). The CFOR towards the southeast side seems to be more collimated at larger distances from the nucleus with larger line widths. 

For this galaxy, the direction of the velocity gradient of the \oiii\, LOS velocity is shifted by approximately $90^{\circ}$ compared to the stellar velocity. While the stellar velocity map coincides with the expectations for rotation, the shifted axis for the \oiii\, velocity map suggests a biconical outflow of the gas along the minor axis, which can also be observed in the \oiii\, $W_{80}$ map. This suggests outflow dominated movement of the ionized gas.

Galaxy 9511-3704 shows predominantly SF/composite signatures in the BPT diagrams, but the WHAN and WHAD diagrams show indications for AGN signatures along the same axis where the CFORs are observed.

We present more promising fossil outflow candidates in Appendix \ref{app_Promising}. One of those candidates (10215-1902) together with galaxy 9862-12703 in the fossil outflow candidate sample were also identified as two of six poststarburst galaxies in MaNGA exhibiting EELRs consistent with ionization from past AGN activity \citep{French_2023}.

\section{Discussion}
\label{sec:Discussion}

\subsection{Outflow properties}

\begin{table*}
\caption{Ionized-gas outflow properties for promising fossil outflow candidates.}
\centering
\begin{tabular}{lllcccccccc}
\hline \hline
Plate-IFU & R.A. & Dec. & $L_{\mathrm{\oiii,wing}}$ & $n_e$ & $M_{\mathrm{gas}}$ & $R_{\mathrm{out}}$ & $v_{\mathrm{out}}$ & $\dot{M}$ & $\dot{E}$ & flag \\
 & (deg) & (deg) & $(10^{39}\,\mathrm{erg\,s^{-1}})$ & $(\mathrm{cm^{-3}})$ & $(10^{3}\,M_\odot)$ & (kpc) & $(\mathrm{km\,s^{-1}})$ & $(10^{-5}\,M_\odot\,\mathrm{yr^{-1}})$ & $(10^{36}\,\mathrm{erg\,s^{-1}})$ & a/d \\
\hline
8138-6101 & 115.964 & 44.724 & 8.43 & 822 & 4.10 & 1.23 & 367 & 125.38 & 53.18 & d \\
9511-3704 & 129.913 & 3.829 & 5.86 & 292 & 8.04 & 1.50 & 367 & 200.86 & 85.22 & d \\
9885-1901 & 239.360 & 23.273 & 1.47 & 176 & 3.33 & 1.26 & 349 & 94.23 & 36.18 & d \\
10215-1902 & 123.857 & 37.341 & 1.25 & 295 & 1.70 & 3.25 & 375 & 20.04 & 8.87 & d \\
8250-6101 & 138.753 & 42.024 & 1.85 & 200 & 3.70 & 2.31 & 348 & 57.03 & 21.82 & d \\
8442-1901 & 199.676 & 32.919 & 7.84 & 677 & 4.63 & 1.23 & 442 & 170.03 & 104.43 & d \\
8723-1902 & 129.984 & 55.567 & 0.70 & 685 & 0.41 & 1.15 & 366 & 13.18 & 5.56 & a \\
8088-3701 & 3.119 & 14.178 & 2.73 & 300 & 3.65 & 1.17 & 485 & 154.27 & 114.40 & d \\
8453-3704 & 154.481 & 46.603 & 1.85 & 380 & 1.94 &	1.54 & 360 & 46.42 & 18.91 & a \\
8466-1901 & 168.480 & 45.488 & 0.36 & 1673 & 0.09 & 1.42 & 359	& 2.20 & 0.89 & d \\
8712-1902 & 120.151 & 53.459 & 0.37 & 81 & 1.80 & 1.36 & 336 & 45.46 & 16.17 & d \\
\hline
\end{tabular}
\tablefoot{From the first to the last column, the table is shown as it is stored at the CDS for the full sample. In the last column, a flag is stored to either indicate the galaxy shows attached (a) or detached (d) CFORs.}
\label{tab:outflow_prop_prom}
\end{table*}

\begin{figure*}[!htbp]
   \centering
   \includegraphics[width=\hsize]{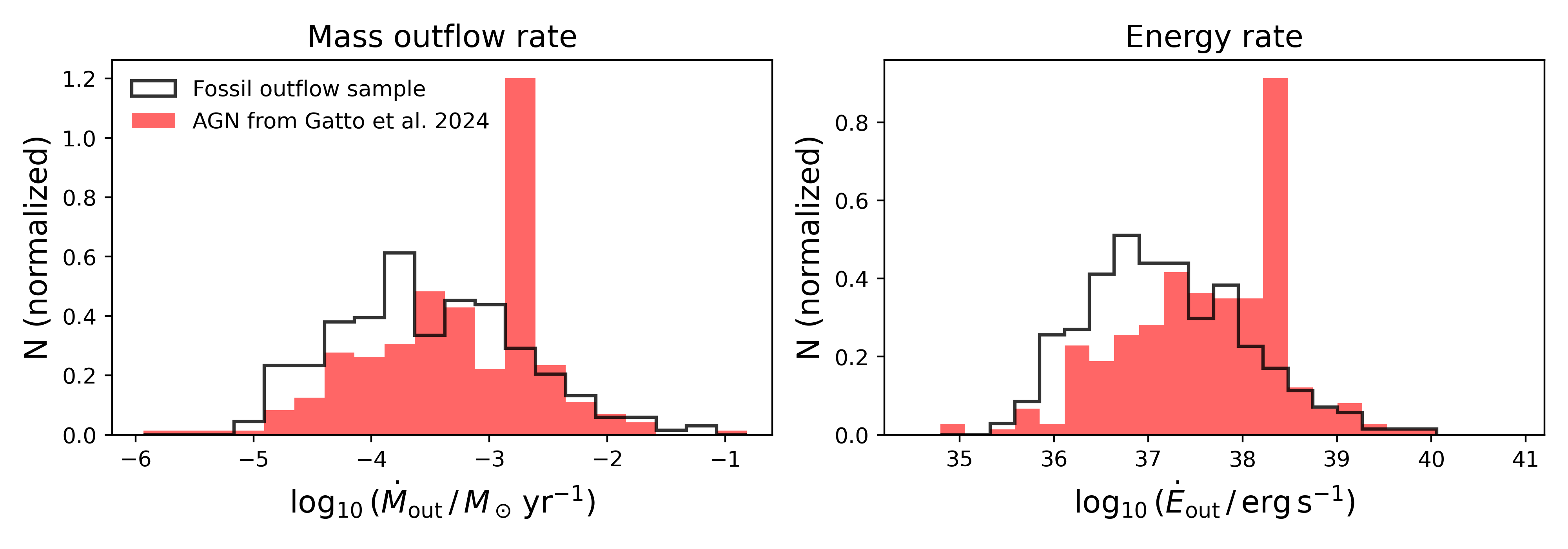}
      \caption{Normalized distribution of the mass outflow rate in the left panel and energy rates in the right panel. The outflow properties for the fossil outflow candidate sample are shown in black and the AGN in red. A KS test shows significant differences in the samples with $p\sim10^{-7}$ and $p\sim10^{-8}$ respectively.
      }
         \label{fig:outflow_rate}
\end{figure*}

To investigate the impact of the outflow on the galaxy and to compare the fossil outflow properties to those found in currently active galaxies, we calculate mass outflow $\Dot{M}_{\text{out}}$ and energy rates $\Dot{E}_{\text{out}}$.  
To compare the outflow properties of our fossil outflow candidates with those of currently active galaxies, we use the MaNGA AGN sample presented in \citet{Gatto_2024}. Their study includes 293 optically-selected MaNGA AGN that were selected using only nuclear spectra. They could estimate the ionized gas outflow properties for 283 of their AGN using a $W_{80}$-based approach. Among these galaxies, 135 also exhibit a broad \oiii\, component, allowing an additional estimation of the outflow properties from the broad-component kinematics. In the present study, we adopt the $W_{80}$-based estimator to ensure methodological consistency between the fossil outflow candidates and the active AGN sample (Fig. \ref{fig:outflow_rate}).
The outflow properties are calculated in the KDR in the entire region covered by the IFU where the AGN significantly affects the gas kinematics. In \citet{Gatto_2024} the KDR is defined over the region where the \oiii\, line width $W_{80,\text{cut}}>315 \,\kms$ and the BPT diagram shows AGN or composite signatures. The kinematic imprint of a past AGN-driven outflow can substantially outlive the radiative signatures of the driving AGN. While fossil outflows are predicted to remain dynamically observable on Myr timescales \citep{Zubovas_2018, Zubovas2023}, the ionization state of the gas responds much more rapidly to changes in the ionizing radiation field. Extended AGN-ionized regions can preserve signatures of past nuclear activity over $\sim10^4-10^5\; \rm yr$ primarily due to light-travel-time effects, whereas local recombination timescales are generally considerably shorter and depend strongly on gas density \citep{Keel_2017, Schirmer_2016}. In addition, the \oiii\, line recombines $\sim 70$ times faster than the other BPT species because of efficient charge transfer recombination, shifting their emission line ratios towards softer ionizing regimes \citep{Binette_1987}. Consequently, emission-line diagnostics such as the BPT diagram may no longer identify AGN-dominated ionization while the gas still retains the kinematic imprint of a past AGN-driven outflow \citep{Mo_2024}. Some CFOR detections in promising fossil-outflow candidates identified in Sect. \ref{sec:Promising} and Appendix \ref{app_Promising}, despite the absence of corresponding AGN classifications in the BPT diagrams, are consistent with this scenario. Therefore, the second KDR criterion of \citet{Gatto_2024} is not implemented in our analysis. Following the derivations in \citet{Gatto_2024} using emission line $S/N>3$ thresholds, we calculate the outflow properties as follows. 

The ionized gas mass $M_{\text{gas}}^i$ in spaxel $i$ can be calculated using the expression \citep{Carniani_2015}:
\begin{align}
    M_{{\rm gas}}^i = 0.8\cdot 10^{8}M_{\odot}\left ( \frac{1}{10^{{\rm [O/H]}-{\rm [O/H]}_\odot}}\right )\left (\frac{L_{\oiii}^i}{10^{44}{\rm \,erg\,s}^{-1}}\right ) \left (\frac{\langle n_e\rangle}{500\,{\rm cm}^{-3}}\right )^{-1}.
\end{align}
 We assume solar metallicity in our calculations. For the luminosity $L_{\oiii}^i$ only the integrated wings of the line profile of each spaxel $i$ in the KDR with absolute velocities larger than $W_{80,{\rm cut}}/2$ are considered. In this way the contribution of the lower velocity gas that should be dominated by the galaxy gravitational potential is excluded. The mean electron density $\langle n_e\rangle$ is obtained using the line ratio of the \sii\, doublet following \citet{Sanders_2016} and \citet{Kakkad_2018}. We note however, that recent studies suggest that the electron densities from the \sii\, lines are significantly underestimated which leads to lower mass outflow rates and energy rates \citep{Holden_2026}. In order to compare the outflow properties of the fossil outflow candidates to those of AGN calculated by \citet{Gatto_2024}, we stick to the \sii\, method.

\begin{figure*}[!htbp]
   \centering
   \includegraphics[width=\hsize]{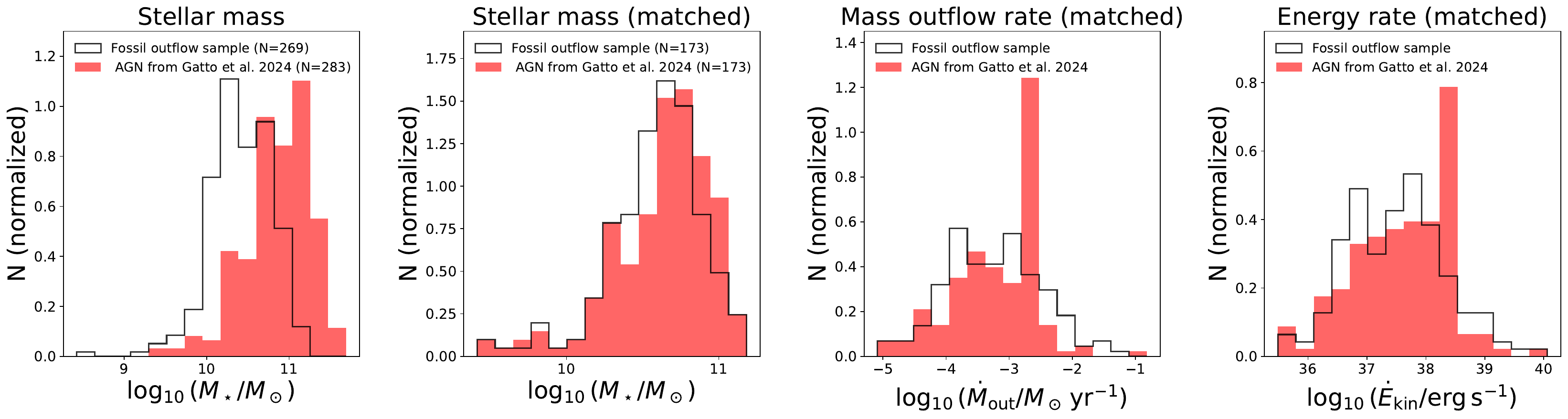}
      \caption{Correction of outflow property distributions with stellar mass matching. From left to right the normalized distribution of the stellar mass for the total samples, the stellar mass for the matched pairs and the mass outflow rate and energy rate for the mached pairs are shown. The mean values for the matched fossil AGN outflow sample compared to the AGN sample is respectively $\langle {\rm log}(\Dot{M}_{\rm out}/M_\odot\; {\rm yr}^{-1}) \rangle =-3.25$ compared to $\langle {\rm log}(\Dot{M}_{\rm out}/M_\odot\; {\rm yr}^{-1}) \rangle =-3.20$ for the mass outflow rate and $\langle {\rm log}(\Dot{E}_{\rm out}/{\rm erg}\, {\rm s}^{-1})\rangle =37.48$ compared to $\langle {\rm log}(\Dot{E}_{\rm out}/{\rm erg}\, {\rm s}^{-1})\rangle =37.60$ for the energy rate. Here, only galaxies are considered for which the stellar mass could be derived using the {\sc megacubes}. 
      }
         \label{fig:mass_matched}
\end{figure*}

Calculating the outflow velocity $v_{\rm out}$ is a difficult task because the outflow direction relative to the observing angle is unknown. The observed line width is less dependent on the orientation and is therefore a better indicator for the outflow velocity than the LOS velocity \citep{Harrison_2012, Liu2013}. Following \citet{Rogemar_2023} and \citet{Gatto_2024} the flux weighted mean of the \oiii\, line $W_{80}$ is adopted as the outflow velocity:
\begin{align}
    v_{\rm out}=\frac{\langle W_{80,{\rm KDR}}F_{\rm KDR}\rangle}{\langle F_{\rm KDR}\rangle}.
\end{align}
Because of the weight with the average flux $\langle F_{\rm KDR}\rangle$ over the KDR, a lower contribution is given to spaxels with lower fluxes that are typically noisier.
Similarly, the radius of kinematic impact $R_{\rm out}$ is calculated with a flux weighted mean over all spaxels in the KDR:
\begin{align}
    R_{\rm out}=\frac{\langle R_{\rm KDR}F_{\rm KDR}\rangle}{\langle F_{\rm KDR}\rangle}.
\end{align}
This is an underestimate of the true radius affected by the outflow both because of projection effects and the flux weighting.

With these properties, the mass flow rate can now be computed using \citep{de_Oliveira_2021, Rogemar_2023, Gatto_2024}:
\begin{align}
    \Dot{M}_{\rm out} = \frac{M_{\rm gas}v_{\rm out}}{R_{\rm out}}
\end{align}

The kinematic power or energy rate of the outflow is then calculated with:
\begin{align}
    \Dot{E}_{\rm out} = \frac{1}{2}\Dot{M}_{\rm out}v_{\rm out}^2.
\end{align}

In Table \ref{tab:outflow_prop_prom}, we present the outflow properties for the galaxies with CFORs that we discussed in Sect. \ref{sec:Promising} and Appendix \ref{app_Promising}. A machine-readable version for the outflow properties for the entire fossil outflow candidate sample is available at the CDS.

We compare our derived mass outflow rates and energy rates for the fossil outflow candidates with those derived for the optically-selected MaNGA AGN presented in \citet{Gatto_2024}. Qualitatively, we observe slightly broader distributions, with a mean value of $\langle {\rm log}(\Dot{M}_{\rm out}/M_\odot\; {\rm yr}^{-1}) \rangle =-3.51$ ($\sigma = 0.77\,\rm dex$) for the mass outflow rate compared to the mean value of $\langle {\rm log}(\Dot{M}_{\rm out}/M_\odot\; {\rm yr}^{-1}) \rangle =-3.25$ ($\sigma = 0.74\,\rm dex$) of \cite{Gatto_2024} and for the energy rate a mean value of $\langle {\rm log}(\Dot{E}_{\rm out}/{\rm erg}\, {\rm s}^{-1})\rangle =37.20$ ($\sigma = 0.84\,\rm dex$) compared to $\langle {\rm log}(\Dot{E}_{\rm out}/{\rm erg}\, {\rm s}^{-1})\rangle =37.60$ ($\sigma = 0.84\,\rm dex$) (Fig. \ref{fig:outflow_rate}). We note that the tail towards higher mass outflow rates and energy rates reach similar maximal values as observed for AGN. 

When analyzing the host galaxy stellar masses we find significantly larger stellar masses in the AGN sample ($\langle {\rm log}(M_{\star}/M_\odot\ ) \rangle=10.86$) compared to the fossil AGN outflow candidates ($\langle {\rm log}(M_{\star}/M_\odot\ ) \rangle=10.42$) with a p-value of $p\sim 10^{-26}$ (Fig. \ref{fig:mass_matched}).
To account for the dependence of outflow properties on host galaxy stellar mass, we additionally compare stellar-mass-matched samples. We perform a global one-to-one matching, requiring $|\Delta \, {\rm log}(M_\star)| \leq 0.1 \,\rm dex$, while maximizing the number of matched pairs and minimizing their total stellar mass difference. The resulting 173 matched pairs no longer show a significant difference in their mass distribution ($p=0.09$; second panel of Fig. \ref{fig:mass_matched}). The mass outflow rates and energy rates for the matched galaxies still show the same qualitative trend of lower mean values and broader distributions for the fossil outflow candidates. However, the mean values notably show a smaller difference and with this sample size a significant difference is no longer observed with $p=0.04$ for the mass outflow rate and $p=0.07$ for the energy rate (Fig. \ref{fig:mass_matched}). This suggests that, assuming the fossil AGN outflow candidates hosted recent AGN, the mass outflow rate and energy rate have been larger in the past. 

\subsection{Contribution of stellar feedback}
\label{SF_feedback}

Stellar feedback is a complex multiphase phenomenon \citep{Veilleux_2005} that is able to launch wide-angle bipolar-outflows along the galaxy minor axis \citep{Chen_2010}. Therefore, we need to account for potential contributions of stellar feedback processes in our fossil AGN outflows sample. 

In the local universe, strong stellar winds are only observed in intense starburst galaxies \citep{Heckman_1990}. \citet{Heckman_2015} showed that the measured outflow velocities correlate well with the global SFR in starburst galaxies and indicated that there is an upper limit for the outflow velocity that can be achieved via SF. 

To rule out that the detected CFORs are caused by strong SF-driven winds which pass the absolute $W_{80}$ cut, we checked the correlation between the global outflow velocities and the SFR. We calculate the global outflow velocity by taking a flux weighted mean $W_{80}$ value over all valid spaxels with \oiii\, line $S/N>7$. Since \citet{Heckman_2015} used a low redshift ($z<0.2$) starburst galaxy sample observed in the UV, they defined the outflow velocity based on the non-parametric flux-weighted line centroid of prominent absorption lines relative to the systemic velocity of the galaxy. This difference in the measurement should not affect the qualitative result of the comparison. To calculate the global SFR, we choose the SFR over the last $100\;{\rm Myr}$ from the {\sc megacubes}. This timespan matches well with the method to calculate the SFR with a combination of far-UV and infrared luminosities used by \citet{Heckman_2015}. 

\begin{figure}[!htbp]
   \centering
   \includegraphics[width=\hsize]{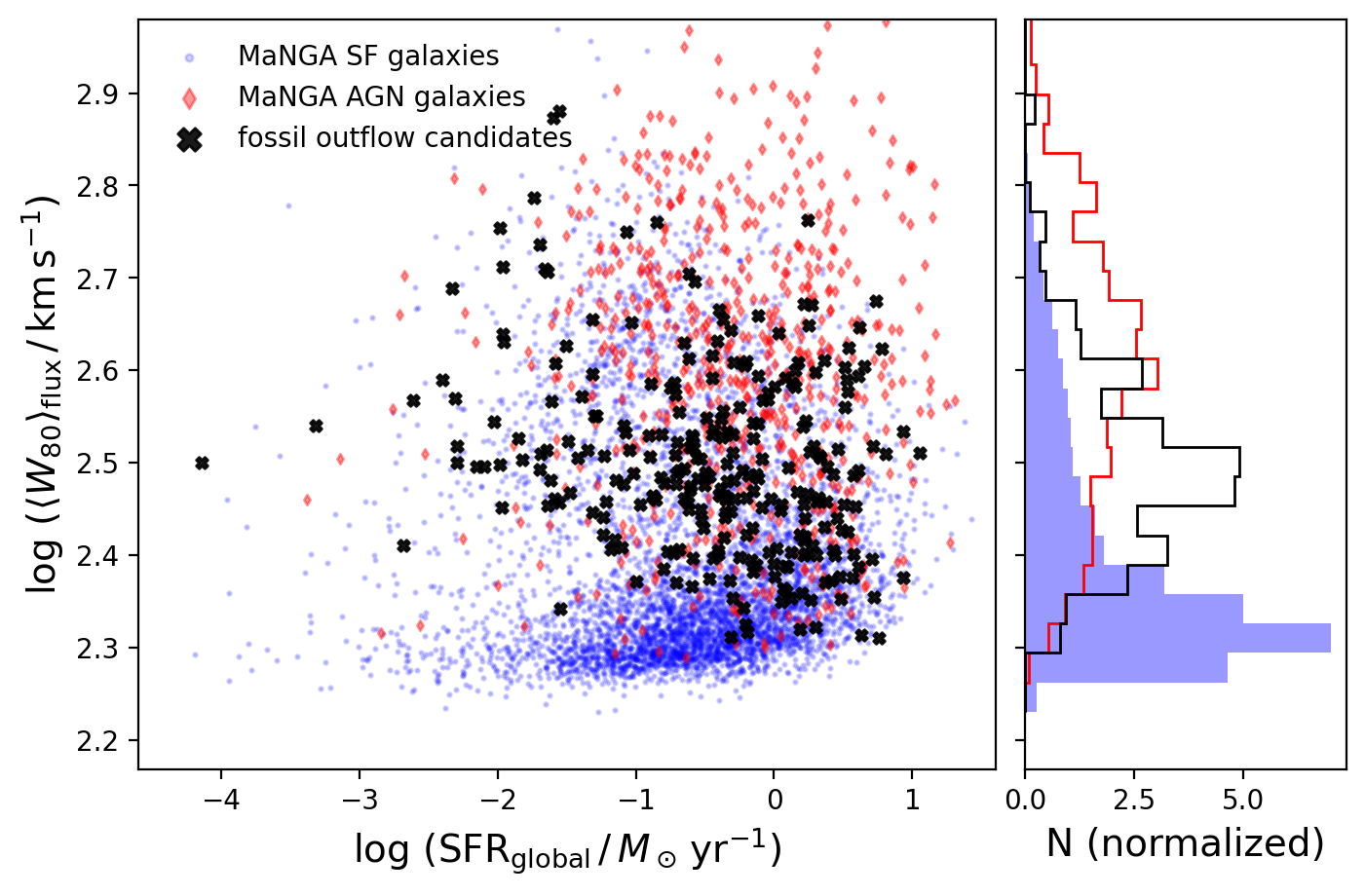}
      \caption{Global outflow properties of the flux weighted mean $W_{80}$ values against the global SFR. The black crosses depict the fossil outflow candidates and the blue dots the rest non-AGN MaNGA galaxies. A galaxy is included here if it has $\geq 20$ spaxels with \oiii\, line $S/N>7$. The MaNGA AGN galaxies here shown with red diamonds are spread over a wide range of mean outflow velocities and show no significant trend with the global SFR.
      }
         \label{fig:outflow_vs_SFR}
\end{figure}

Fig. \ref{fig:outflow_vs_SFR} does not show a positive correlation between the global outflow velocity and the SFR for the fossil outflow candidates, as seen for the starburst sample of \citet{Heckman_2015}. This suggests that the detected CFORs are not dominated by SF-driven feedback. While the rest of the non-AGN MaNGA galaxies predominately reside at low outflow velocities and show a low $\tau$ positive correlation with the SFR, the fossil outflow candidate sample shows a significant negative correlation, which could tentatively be interpreted as a negative feedback of stronger AGN outflows on the SFR.

\subsection{Host galaxy orientation}

\begin{figure}[!htbp]
   \centering
   \includegraphics[width=\hsize]{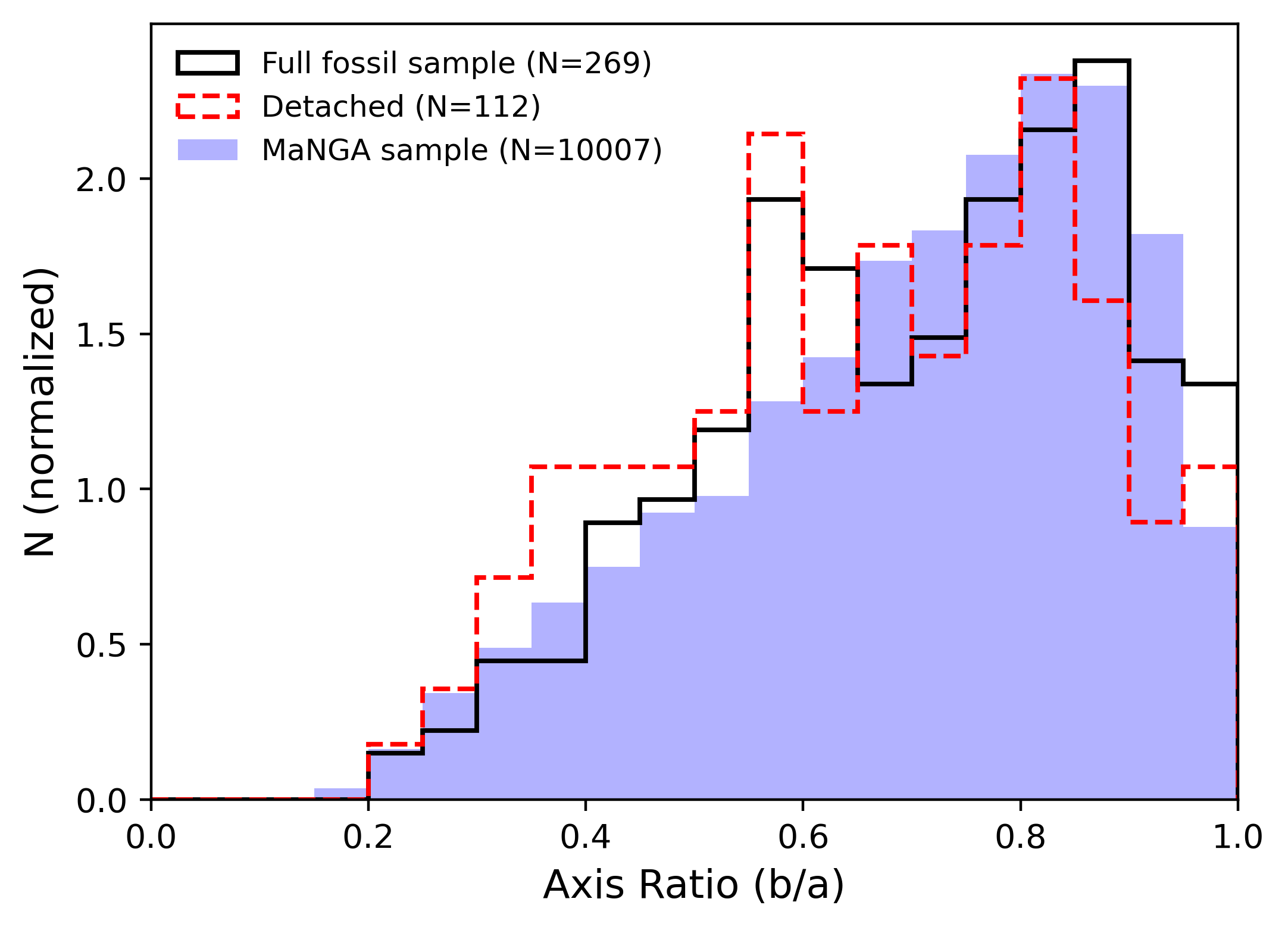}
      \caption{Normalized distributions of axial ratios for the fossil outflow candidates (black), the detached subsample (red) and the full MaNGA sample (blue). For one MaNGA galaxy a valid $b/a$ value is missing. 
      }
         \label{fig:inclination}
\end{figure}

Another concern for the selection of fossil outflow candidates is dust-obscured central AGN activity in heavily inclined systems, which were not detected by the multiwavelength AGN sample. To analyze, whether there exists a bias towards the selection of a CFOR in higher inclined systems, the host-galaxy axial ratio ($b/a$) of the fossil outflow candidates sample is compared with the total MaNGA sample. A KS test shows that the axial ratio distribution of the fossil outflow candidates sample in Fig. \ref{fig:inclination} does not significantly differ from the axial ratio distribution of the total MaNGA sample with a high $p$-value of $p =0.39$. Therefore, CFORs are generally not preferentially found in highly inclined systems. However, the subsample with only detached CFORs shows a larger but not yet significant difference compared to the total MaNGA sample with a $p$-value of $p=0.025$. They show a larger fraction of edge-on systems (11.4\%) with $b/a < 0.4$ compared to the full candidate fossil outflow sample (6.3\%). This can be explained by the fact that an inclined observing angle is necessary to detect the outflow cone along the galaxy minor axis as detached.

\subsection{Outflow age}

A simple estimate of the outflow age can be obtained as $t_{\mathrm{age}} \sim R_{\mathrm{out}}/v_{\mathrm{out}}$. Since fossil outflows decelerate after the AGN switches off, this estimate represents an upper limit on the true age \citep{Zubovas_2024, Zubovas2023}. We note, however, that only the projected outflow distance is accessible to our observations.

\begin{figure*}[!htbp]

    \includegraphics[width=0.243\textwidth]{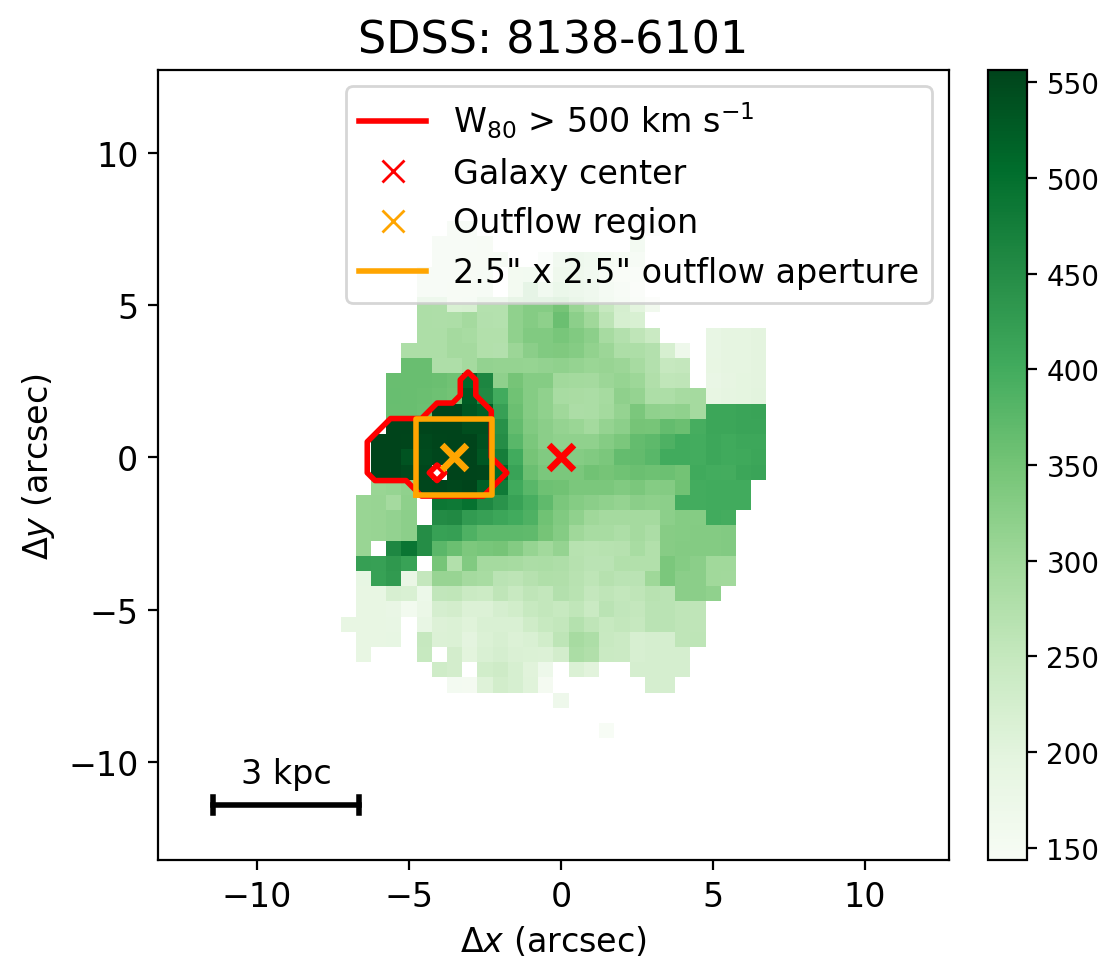}
    \includegraphics[width=0.249\textwidth]{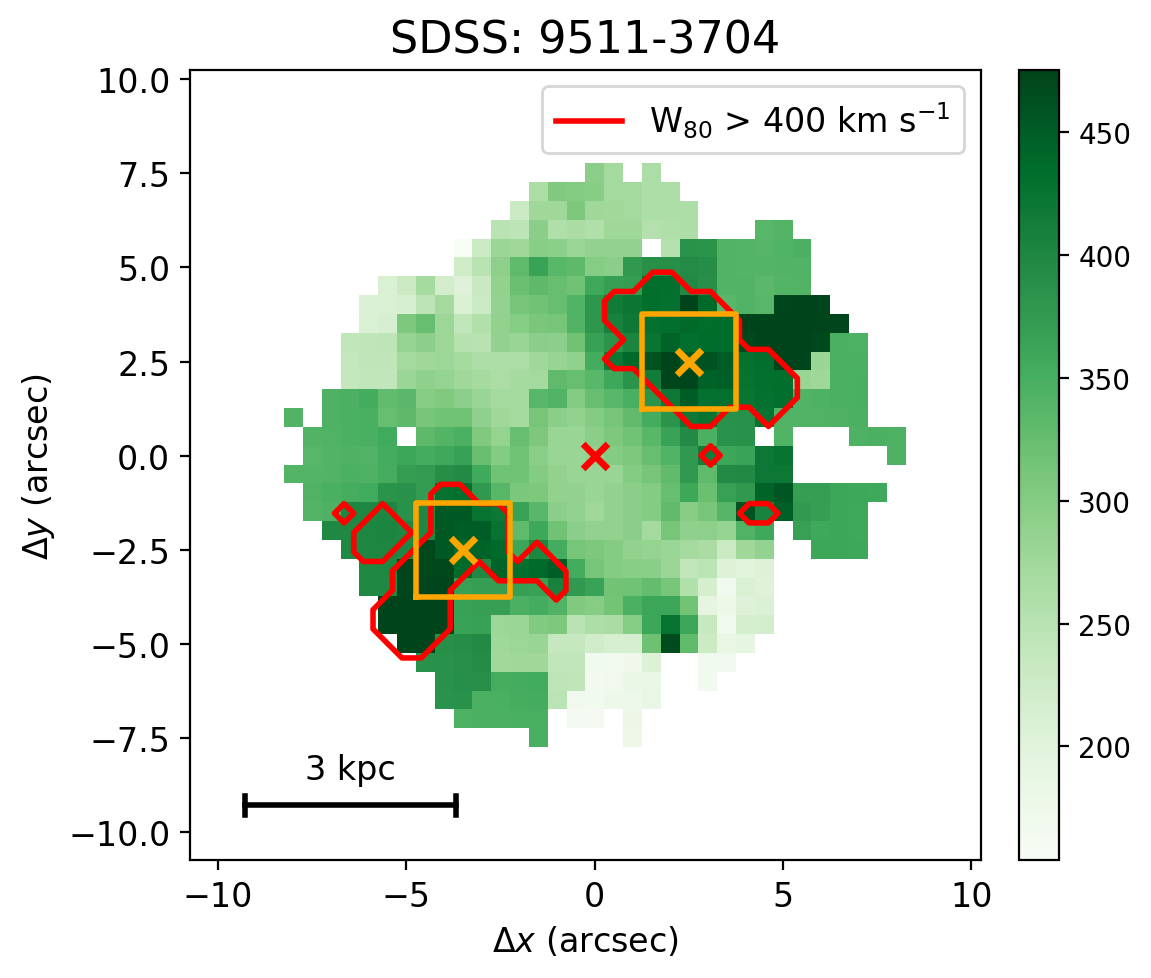}
    \includegraphics[width=0.237\textwidth]{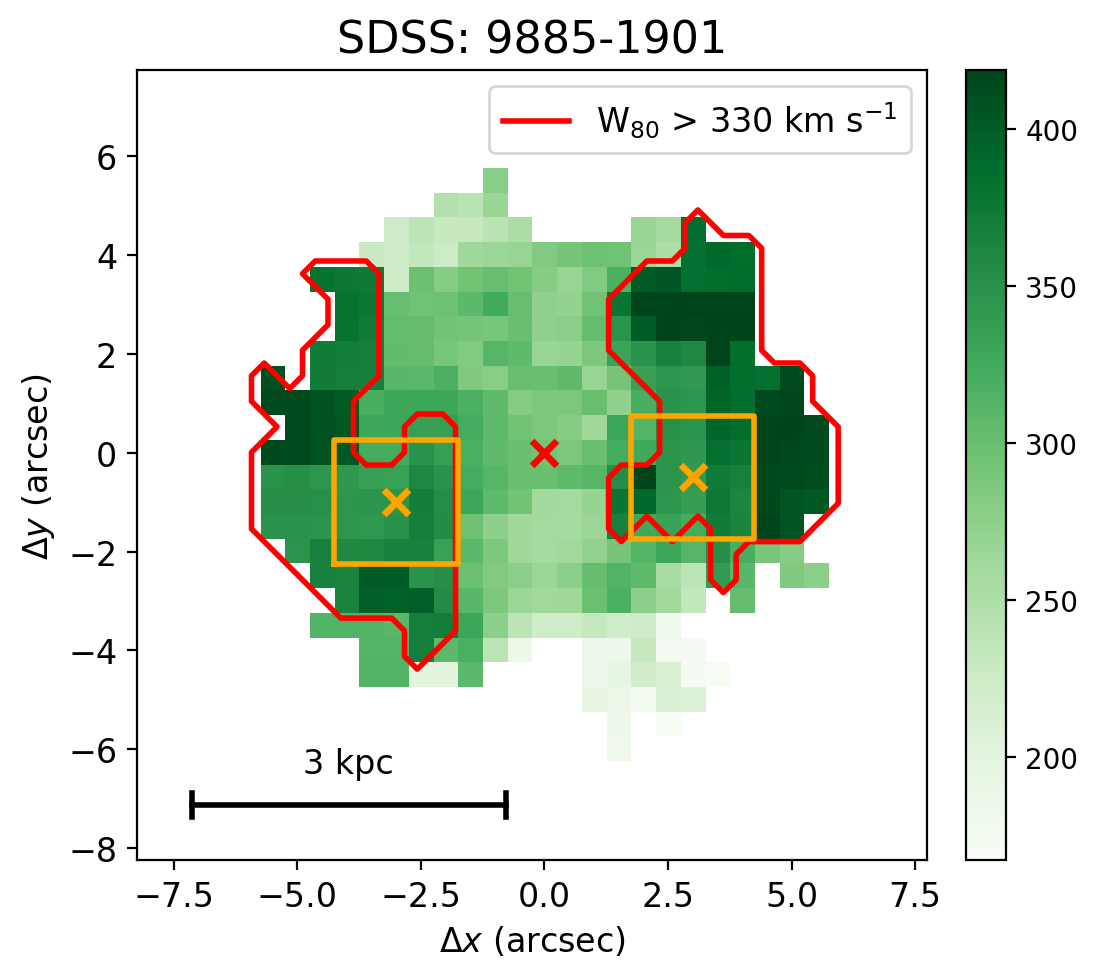}
    \includegraphics[width=0.253\textwidth]{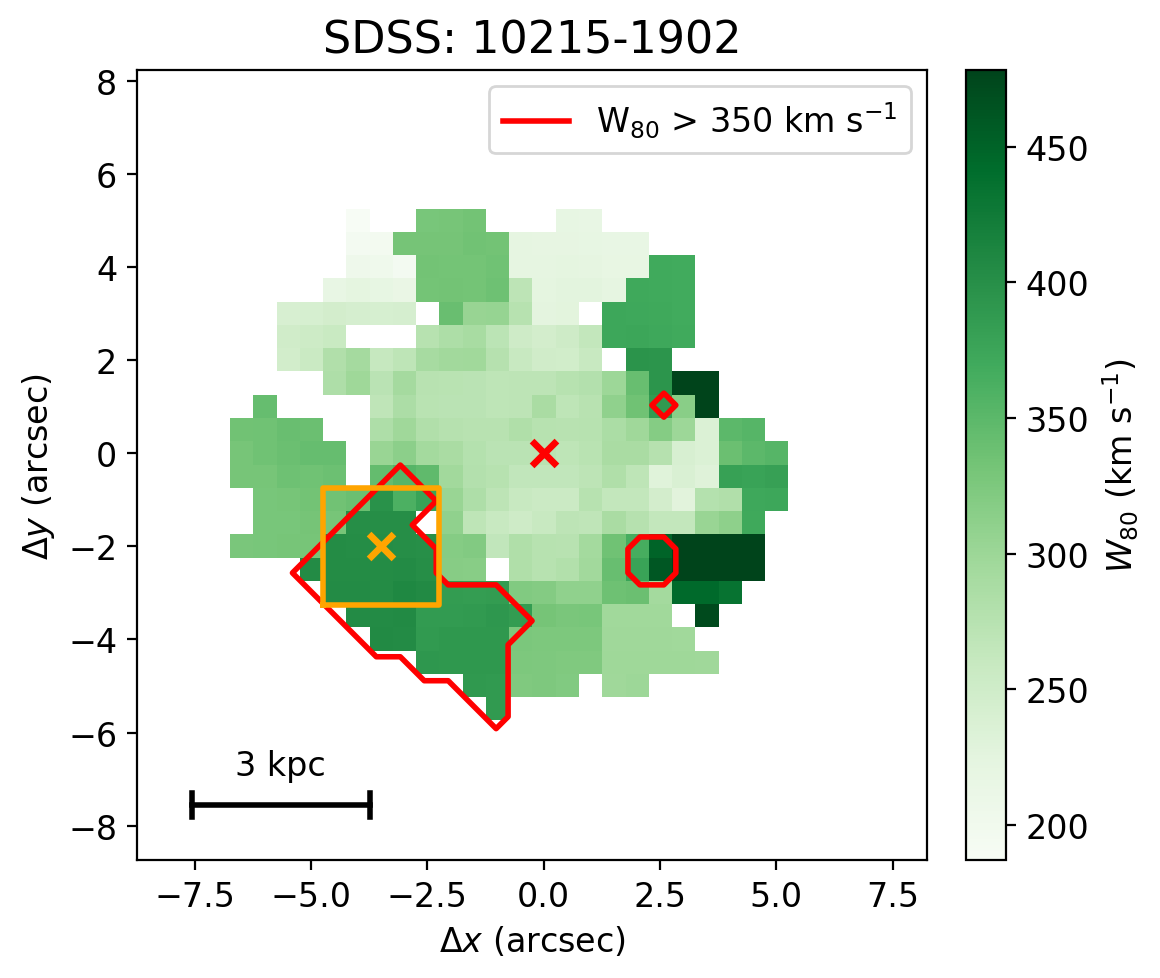}
    
    \caption{Visualization of the detached outflows from the galaxy center. From left to right the \oiii\, $W_{80}$ maps for the promising fossil outflow candidates 8138-6101, 9511-3704, 9885-1901 and 10215-1902 are shown. The galaxy center is indicated by a red cross and the orange cross and square depict the outflow region that is used for the calculations. The red outflow contours for each galaxy were chosen at a high enough absolute $W_{80}$ value to be considered the main outflow. It also visually separates these regions by the less elevated regions.
    }
    \label{fig:outflow_age}
\end{figure*}

The outflow velocity was derived from the flux-weighted mean of the \oiii\, line $W_{80}$ width within a $2.5\arcsec \times 2.5\arcsec$ square aperture, chosen to be larger than the PSF FWHM to ensure a robust spatial average. For $R_{\mathrm{out}}$, we measured the projected distance between the galaxy nucleus and the center of the outflow region, indicated by the square aperture in Fig.~\ref{fig:outflow_age}. This analysis was restricted to sources in which the CFOR is clearly detached from the nucleus and which show a pronounced secondary component in the \oiii\, line.

The results are summarized in Table~\ref{tab:outflow_age}. The outflows span a wide range of kpc-scale distances and remain detectable up to $\sim 8\,\mathrm{Myr}$ after the AGN switched off---more than an order of magnitude longer than the typical duration of a single AGN accretion episode ($\sim 10^{5}\,\mathrm{yr}$; \citealt{Schawinski_2015}). This is in line with the hydrodynamical simulations of \citet{Zubovas2023} who found that the estimated age of a fossil outflow is longer than the duration of the AGN episode that inflated it. These age estimates should nevertheless be treated with caution, as we have no constraints on the outflow velocity at earlier times and only limited information on the outflow orientation with respect to the plane of the sky.

\begin{table}[ht!]
\caption{Outflow ages for selection of detached fossil outflow candidates.}
\centering
\begin{tabular}{lccc}
\hline \hline
Galaxy & $R_{out}$  & $v_{out}$   & $t_{age}$ \\
 & [kpc] & [$\kms$] &  [Myr] \\
\hline
8138-6101 & 1.92 & 588 & 3.20  \\ 
9511-3704 & 2.18 & 435 & 4.90 \\
9511-3704 & 1.63 & 432 & 3.68  \\
9885-1901 & 1.31 & 355 & 3.59 \\
9885-1901 & 1.27 & 348 & 3.57 \\
10215-1902 & 3.18 & 394 & 7.88 \\
\hline
\end{tabular}
\tablefoot{Additionally to the outflow age the flux weighted mean distance to the outflow bubble and its flux weighted mean outflow velocity is displayed. Galaxies 9511-3704 and 9885-1901 are displayed twice because two similarly strong outflow cones can be identified.}
\label{tab:outflow_age}
\end{table}

\subsection{Comparison to emission line diagnostic based relic AGN catalogs}

Despite the fast recombination of the BPT emission lines, searching for off-nuclear AGN emission line signatures has shown to recover light echoes in line with the detached biconical outflow picture. 

\citet{Casey_2026} identify fading AGN candidates in the MaNGA sample if the fractional AGN contribution on the BPT diagram is greater at a larger radius compared to the central kiloparsec. They also exclude a multiwavelength AGN sample, focusing only on SF galaxies. Within their catalog of 34 fading AGN candidates, we recover 10 coinciding sources.

\citet{Jaison_2026} expanded the resolved BPT diagnostics of \citet{Wylezalek_2018} for the full MaNGA sample. They selected off-nuclear AGN candidates if they show a minimum fraction $f>0.15$ of AGN-like spaxels beyond the central kiloparsec in both the \nii\, BPT, \sii\, BPT and the WHAN diagram. Here, 30 of our fossil AGN outflow candidates coincide with their 201 off-nuclear candidates. They further classify 18 of our candidates as quiet AGN (composite-dominated) and 12 as nuclear AGN. 

However, even when applying a less strict \oiii\, line $S/N>3$ requirement as in \citet{Casey_2026} 6/34 (18\%) of their fading AGN candidates have no spaxels with kinematic elevation described in Sect. \ref{sec:selection_criteria}.
Similarly, 18/175 (10\%) of the selected off-nuclear galaxies of \citet{Jaison_2026} show no spaxel with kinematic elevation. They report 201 off-nuclear galaxies but some are contained in our multiwavelength AGN sample.

In all three independent selection methods a common set of 8 galaxies (8252-9101, 8453-1901, 8465-9101, 8610-12703, 8723-1902, 8950-12705, 9027-3701 and 12673-6101) is selected showing fossil AGN signatures both in the line diagnostics and kinematics.

\section{Conclusions}
\label{sec:Conclusion}

We have presented a systematic method to identify candidate fossil outflow regions (CFORs), i.e., outflows that persist after the nuclear activity has ceased, in the low-redshift SDSS-IV MaNGA galaxy sample. Starting from an initial sample of 9,041 non-AGN galaxies, obtained by removing a multiwavelength-selected AGN sample, we searched for KDRs traced by the \OIII\, emission line. The line profiles were modeled with up to two Gaussian components to capture broad, low-amplitude outflow signatures, and the $W_{80}$ line width was compared to the stellar kinematics to distinguish outflow-driven motions from those dominated by the gravitational potential ($R = W_{80,\oiii}/W_{80,\star} > 1.5$). An additional absolute width cut ($W_{80,\oiii} > 300\,\kms$) removes most contamination from star-formation-driven motions. KDRs were then grouped into spatially coherent regions (i.e., CFORs) larger than the PSF FWHM using a combination of the DBSCAN and CCL clustering algorithms. After discarding galaxy mergers and detections confined to a single Voronoi bin, we arrive at a sample of 269 fossil outflow candidates.

Our main conclusions are the following:

\begin{enumerate}
   \item Fossil outflow candidates are common: 269 out of 9,041 non-AGN
   galaxies ($\sim 3\%$) show spatially resolved CFORs. Given that the \oiii\, $S/N$ requirement alone removes
   more than a quarter of the sample, and that low-luminosity or spatially
   unresolved outflows are missed by our cuts, this number represents a lower
   limit on the true incidence of fossil outflows in the local universe.
   \item The mass outflow rates and kinetic energy rates of the fossil
   outflow candidates span a broader distribution that extends to lower
   values than that of an optically selected MaNGA AGN sample, partly because of their systematically lower stellar mass. Nevertheless,
   a significant fraction of the candidates reach mass outflow and energy
   rates comparable to those of currently active galaxies.
   \item We find no positive correlation between the global outflow velocity
   and the SFR for the fossil outflow candidates, in contrast to what is
   observed for starburst-driven winds. This indicates that star-formation
   feedback does not dominate the detected gas kinematics. If anything, the
   candidates show a significant negative correlation, which may tentatively
   be interpreted as negative feedback of stronger (fossil) AGN outflows on
   star formation.
   \item The most promising candidates, identified through visual inspection,
   appear to probe different stages of the AGN remnant phase: some show
   CFORs still attached to the nucleus, consistent
   with a very recent shutdown, while others exhibit clearly detached and
   often lopsided biconical outflows, as predicted by hydrodynamical
   simulations of fossil outflows \citep{Zubovas2023}. Resolved emission-line
   diagnostics frequently show AGN-like ionization coinciding with the
   CFORs, although in some cases only composite or
   star-forming signatures are found, suggesting that line-ratio diagnostics
   alone do not reliably recover fossil outflows.
   \item Simple dynamical age estimates
   ($t_{\mathrm{age}} \sim R_{\mathrm{out}}/v_{\mathrm{out}}$) for candidates
   with clearly detached outflows indicate that fossil outflows remain
   detectable up to $\sim 8\,\mathrm{Myr}$ after the AGN switched off---more
   than an order of magnitude longer than the typical duration of a single
   AGN accretion episode.
\end{enumerate}

The biggest limiting factor for the detection of fossil AGN outflows is the signal quality of the \oiii\, line in the MaNGA data. In order to detect fossil outflows, the \oiii\, line width needs to be traced at larger distances from the galaxy center. The \oiii\, $S/N>7$ criterion alone excludes 2,542 galaxies. For the remaining galaxies it is still possible that they display KDRs at larger distances from the galaxy core without sufficient $S/N$. Since most MaNGA selected AGN are low- to intermediate-luminosity sources with $L_{\oiii}\sim 10^{40}\,{\rm erg\,s}^{-1}$ \citep{Wylezalek_2018} some lower luminosity candidates were not able to launch high velocity outflows and were therefore discarded after their shutdown by the absolute elevation cut. Moreover, smaller scale outflows driven by those lower luminosity sources could be missed because of the limitations in spatial resolution \citep{Wylezalek_2017}. Radio emission can also originate in relic radio jets and lobes. So, there is a possibility that there are some hidden fossil outflow candidates in the radio selected AGN sample that is selected with integrated galaxy radio luminosities. 
These caveats for the implemented selection method indicate that the found number of fossil outflow candidates poses a low estimate of the real total number of CFORs in the entire sample. Still, 269 CFORs compared to 970 AGN from the same parent sample suggest that fossil outflows comprise at least $269/(269+967) = 22\%$ of all outflows. The search for kinematic signatures in the central kiloparsec of the galaxy shows to be a robust fossil outflow detection method that is independent of the coincidental illumination of extended features like tidal tails as in the Voorwerpjes \citep{Keel_2012_more}. Additionally, the comparison with emission line diagnostic based searches for relic AGN signatures demonstrates the effectiveness of the longer lived kinematic imprints in the ionized gas phase.

A prospect for future fossil outflow research is the analysis of radio emission as recent studies show that radio-selected AGN show enhanced ionized-gas kinematics, while restarted radio sources may retain evidence of multiple activity cycles \citep[e.g.,][]{Kukreti_2023, Kukreti_2025, Alban2024AGNwinds, Alban_2026}. Moreover, multiple generations of radio emission may enable the cumulative impact of recurrent AGN feedback to be traced over several hundred Myr in extended structures, bridging the short duty cycles of individual AGN episodes and the longer timescales associated with galaxy quenching (Kukreti, private communication). Connecting these radio activity histories with ionized-gas kinematics could therefore provide important constraints on the long-term impact of recurrent AGN feedback.

Our results demonstrate that CFORs are not a rare phenomenon, even among nearby, low-luminosity galaxies, and that they exhibit the morphologies predicted by simulations. They further highlight the power of large IFU surveys: a purely kinematic selection can uncover relics of past AGN activity that photometric or emission-line diagnostics would miss. Future work could relax the absolute $W_{80}$ cut to recover weaker fossil outflows, investigate the stellar mass and luminosity distributions of the candidate sample relative to the parent MaNGA population, and extend the analysis to the atomic and molecular gas phases, since fossil outflows are predicted to be multiphase.

\section*{Data availability}

Figures for the total 269 fossil AGN outflow candidates including the $gri$ composite image and the $W_{80}$ maps are available on Zenodo at \url{https://doi.org/10.5281/zenodo.21653943}. Table~\ref{tab:outflow_prop_prom}, containing the full fossil AGN outflow candidate sample, will be made available electronically through the Centre de Données astronomiques de Strasbourg (CDS) upon publication of the article.

\begin{acknowledgements}
    DW acknowledges support through an Emmy Noether Grant of the German Research Foundation.
    KZ is supported by the Research Council Lithuania grant no. S-MIP-24-100.
    Funding for the Sloan Digital Sky Survey IV has been provided by the Alfred P. Sloan Foundation, the U.S. Department of Energy Office of Science, and the Participating Institutions. SDSS-IV acknowledges support and resources from the Center for High-Performance Computing at the University of Utah. The SDSS web site is \url{www.sdss.org}. SDSS-IV is managed by the Astrophysical Research Consortium for the Participating Institutions of the SDSS Collaboration including the Brazilian Participation Group, the Carnegie Institution for Science, Carnegie Mellon University, the Chilean Participation Group, the French Participation Group, Harvard-Smithsonian Center for Astrophysics, Instituto de Astrofísica de Canarias, The Johns Hopkins University, Kavli Institute for the Physics and Mathematics of the Universe (IPMU) / University of Tokyo, the Korean Participation Group, Lawrence Berkeley National Laboratory, Leibniz Institut für Astrophysik Potsdam (AIP), Max-Planck-Institut für Astronomie (MPIA Heidelberg), Max-Planck-Institut für Astrophysik (MPA Garching), Max-Planck-Institut für Extraterrestrische Physik (MPE), National Astronomical Observatories of China, New Mexico State University, New York University, University of Notre Dame, Observatário Nacional / MCTI, The Ohio State University, Pennsylvania State University, Shanghai Astronomical Observatory, United Kingdom Participation Group, Universidad Nacional Autónoma de México, University of Arizona, University of Colorado Boulder, University of Oxford, University of Portsmouth, University of Utah, University of Virginia, University of Washington, University of Wisconsin, Vanderbilt University, and Yale University.

\end{acknowledgements}

\bibliographystyle{aa} % style aa.bst
\bibliography{lit.bib} % your references Yourfile.bib

\begin{appendix}

\onecolumn

\section{Additional figures for selection method}
\label{app_selection}

\begin{figure*}[h]
	
    \includegraphics[width=\textwidth]{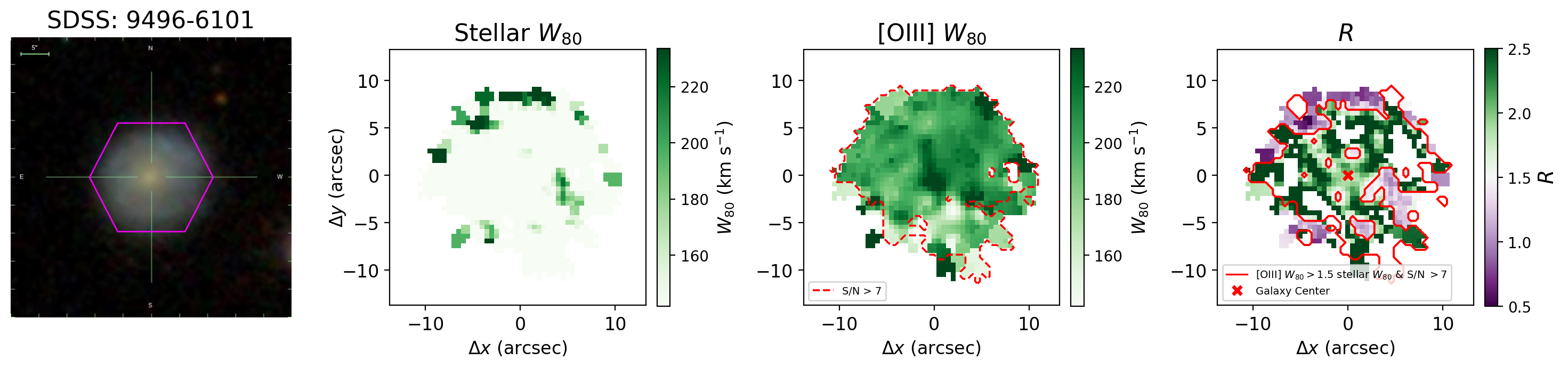}
    \includegraphics[width=0.5\textwidth]{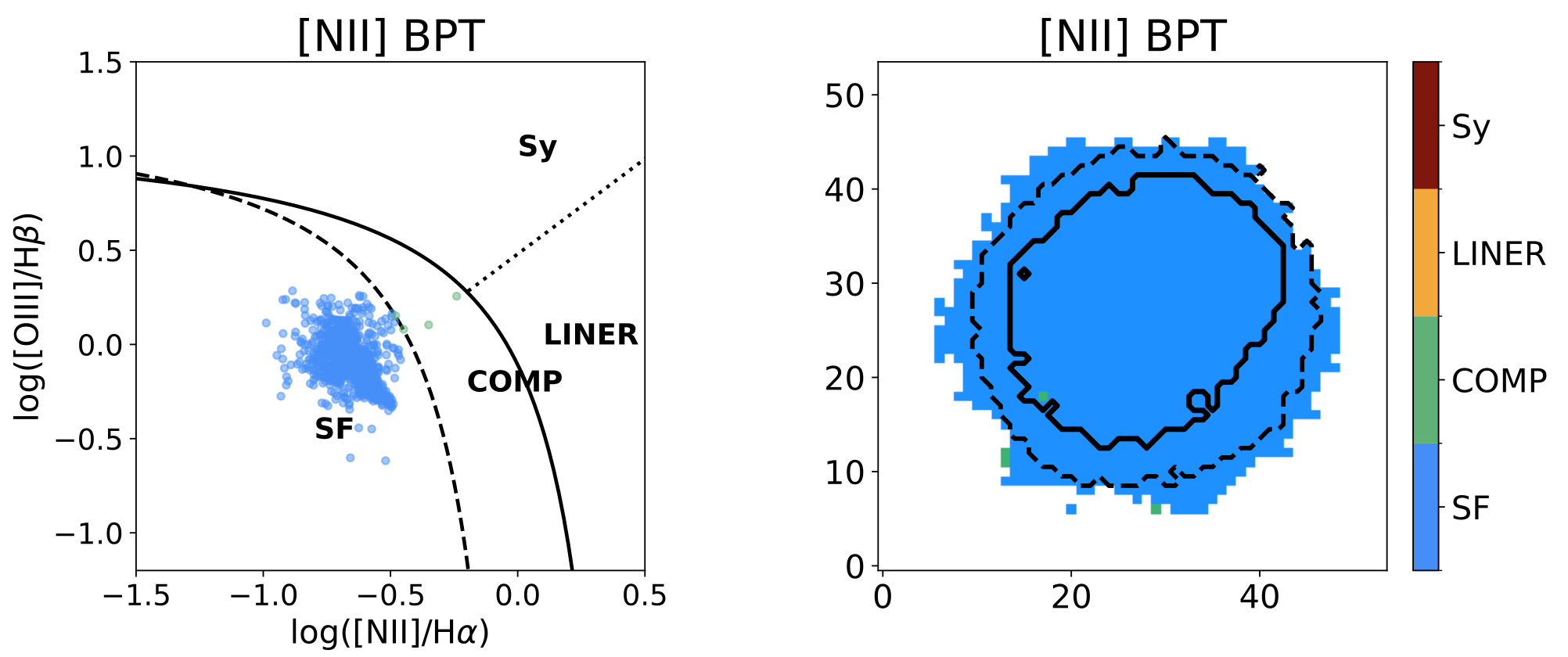}
    \includegraphics[width=0.5\textwidth]{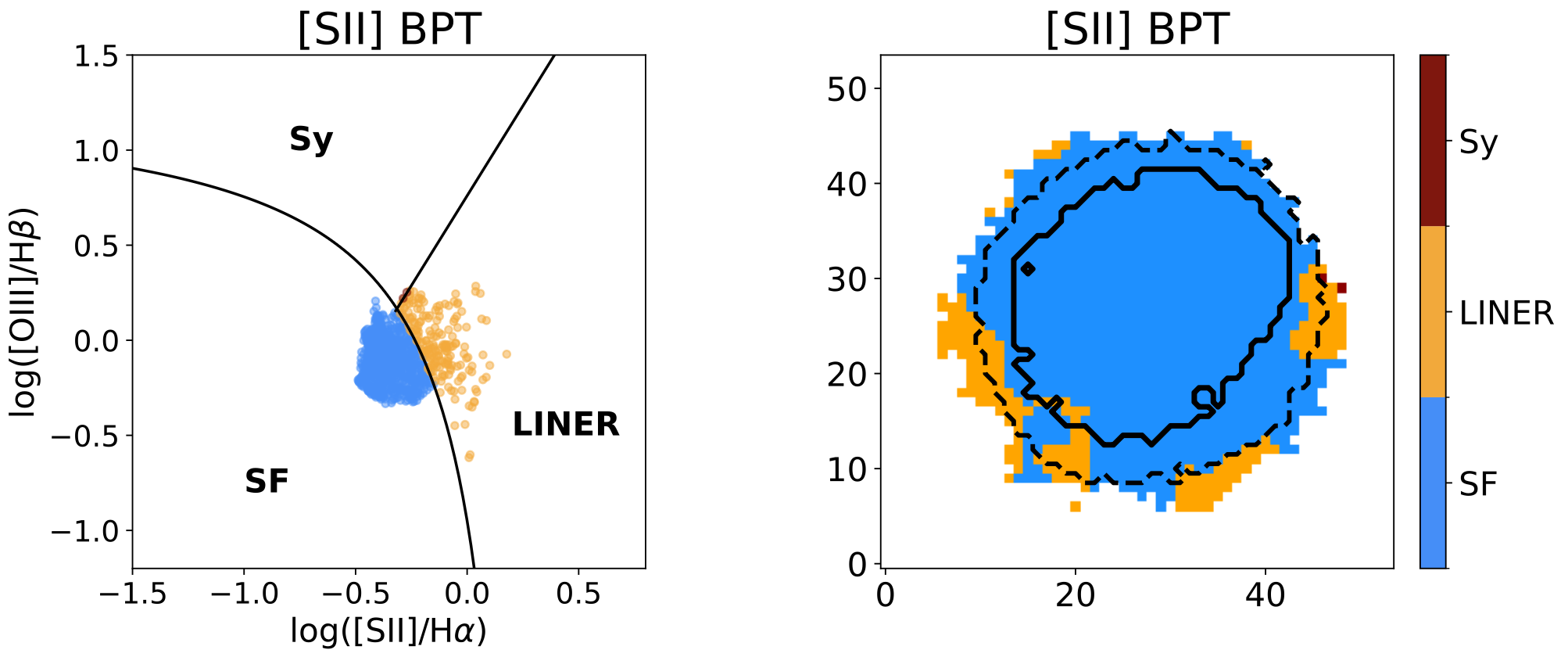}
    \includegraphics[width=0.5\textwidth]{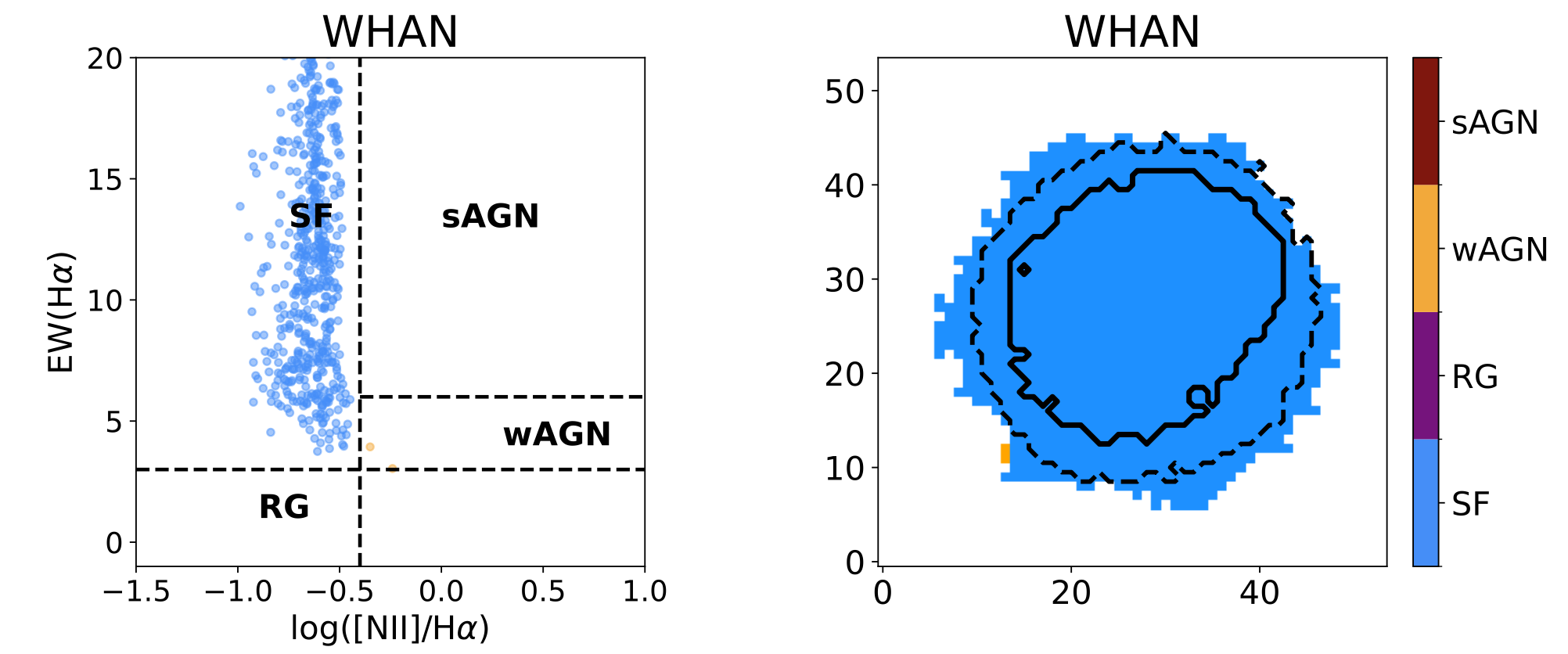}
    \includegraphics[width=0.5\textwidth]{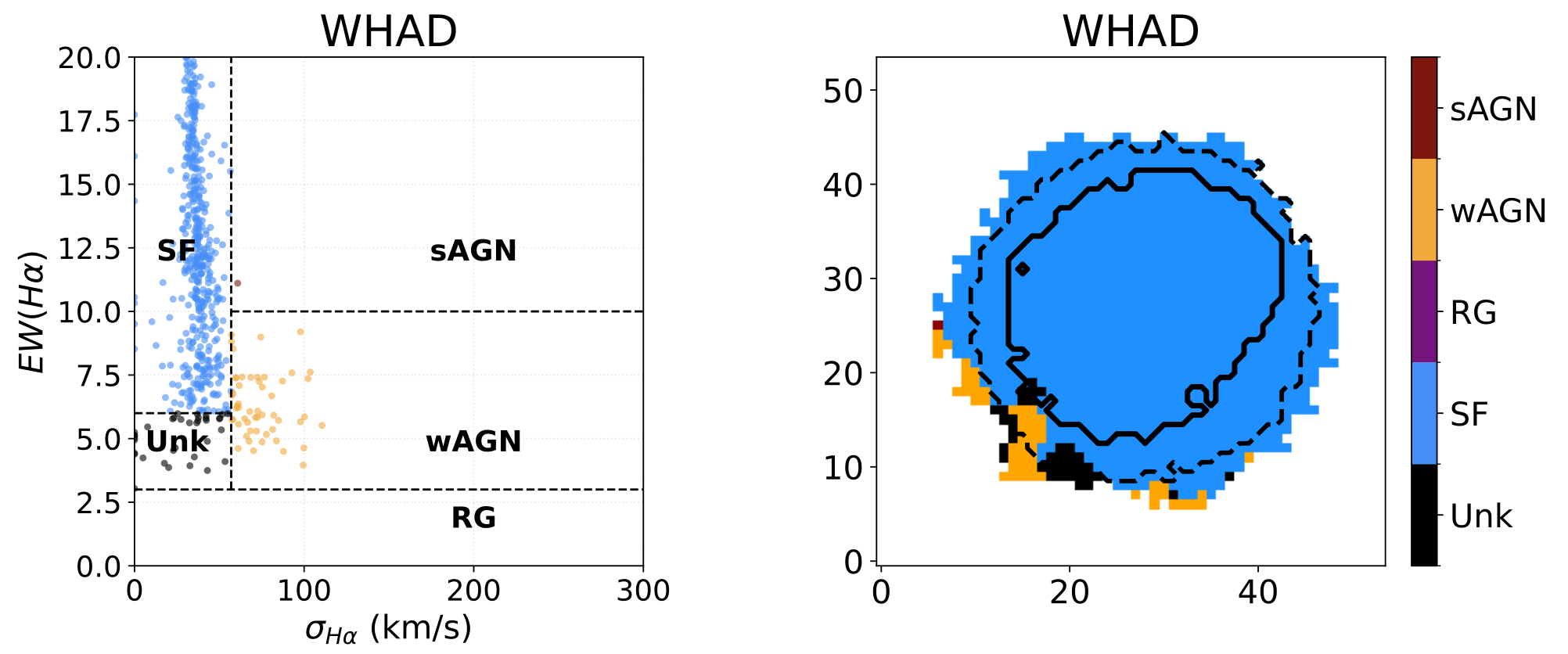}

    \caption{Example of galaxywide fractional gas elevation for galaxy 9496-6101 without an absolute width cut. The top panels show from left to right the stellar $W_{80}$ map, the \oiii\, $W_{80}$ map and the $R$ map. The red dashed line in the \oiii\, $W_{80}$ map indicates the region which passes the $S/N$ cut and the solid red line in the $R$ map the regions that pass the additional fractional elevation cut. The two bottom panel rows show the resolved \nii\, and \sii\, BPT, the WHAN and WHAD diagrams with the black contours corresponding to the {\sc megacubes} $S/N > 5$ and 10 masks \citep{Jaison_2026}. This galaxy shows uniformly distributed fractional elevated regions with low absolute $W_{80}$ values which is not expected for fossil AGN outflows and the line diagnostic diagrams show star forming emission line ratios.
    }
    \label{fig:9496-6101_SF}
\end{figure*}

\begin{figure*}	
    \includegraphics[width=\textwidth]{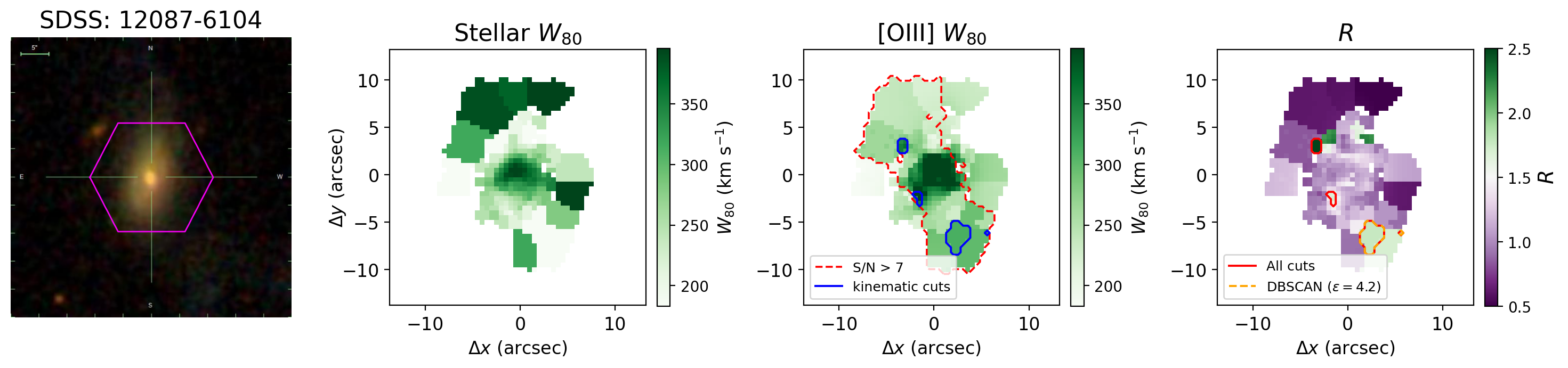}

    \caption{Example of a galaxy with a spatially resolved KDR in only one bin. The panels are the same as in the bottom panel row in Fig. \ref{fig:only_CCL_DBSCAN} but for galaxy 12087-6104.
    }
    \label{fig:singlebin}
\end{figure*}

\clearpage

\section{Additional promising fossil outflow candidates}
\label{app_Promising}

\begin{figure*}[ht!]
    \includegraphics[width=\textwidth]{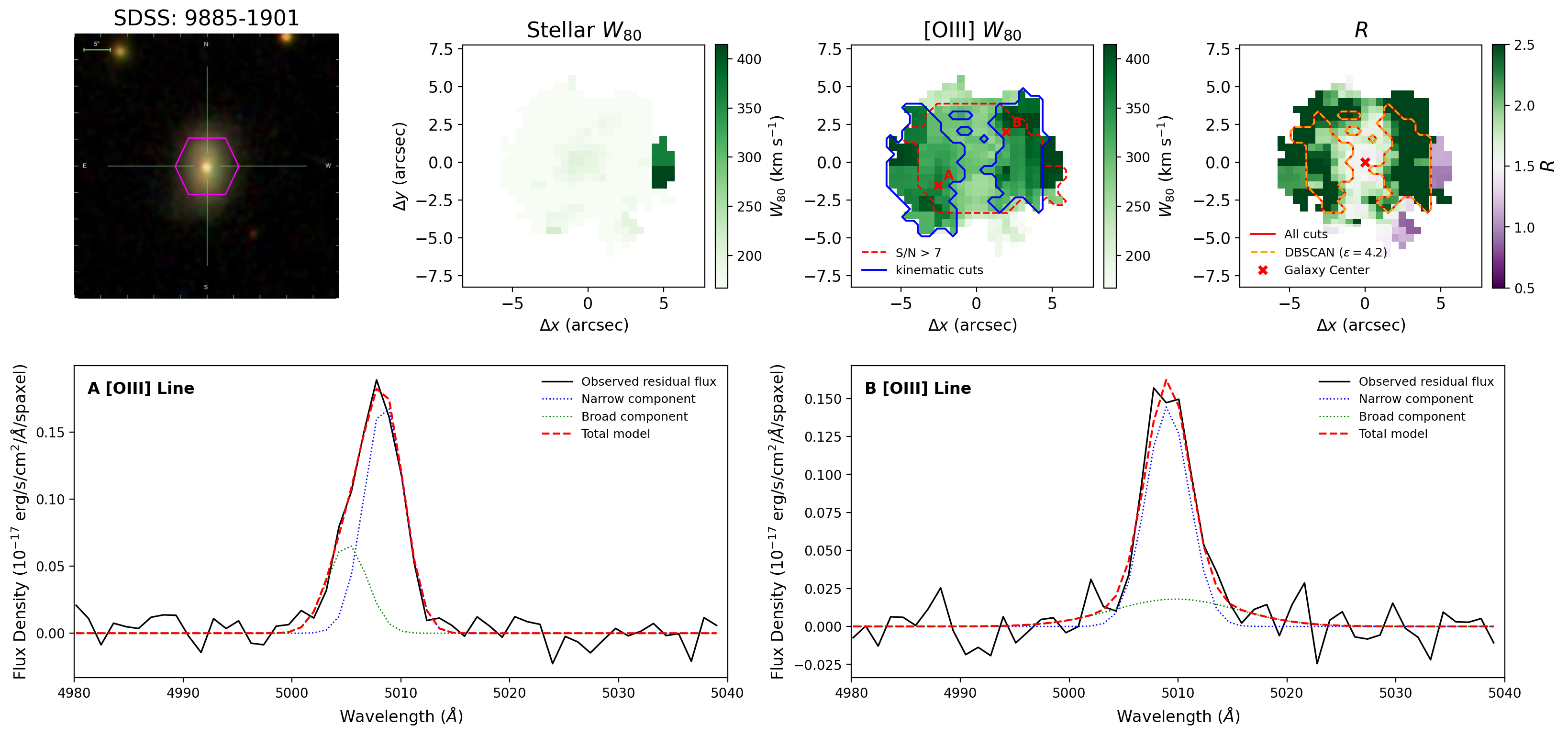}
    \includegraphics[width=0.265\textwidth]{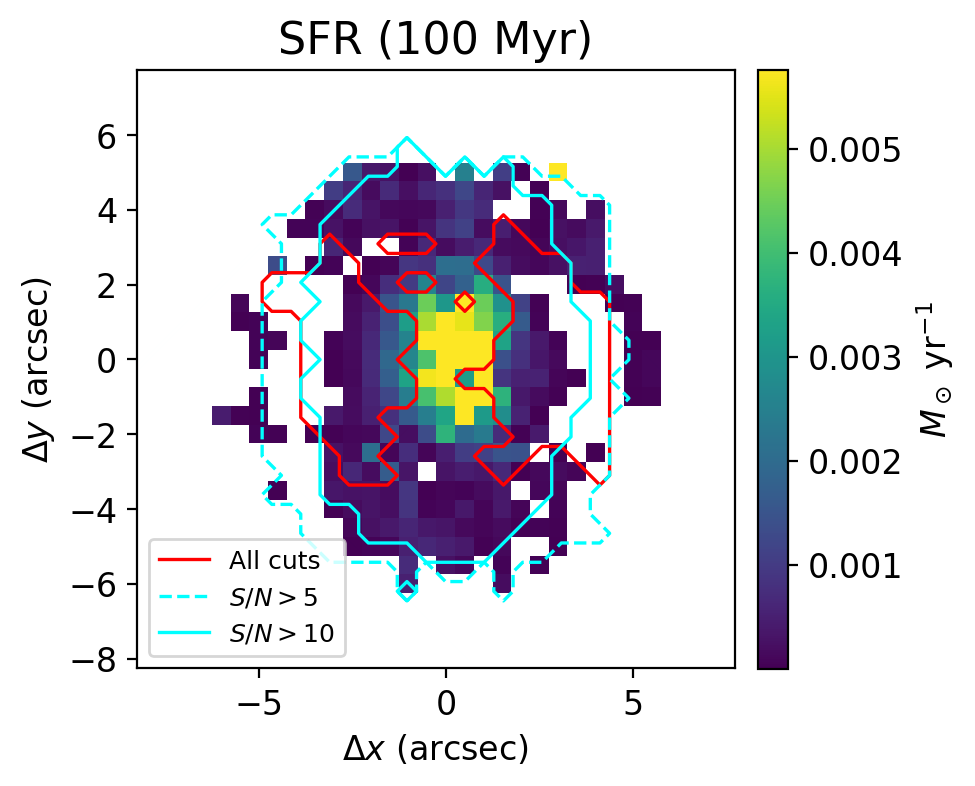}
    \includegraphics[width=0.73\textwidth]{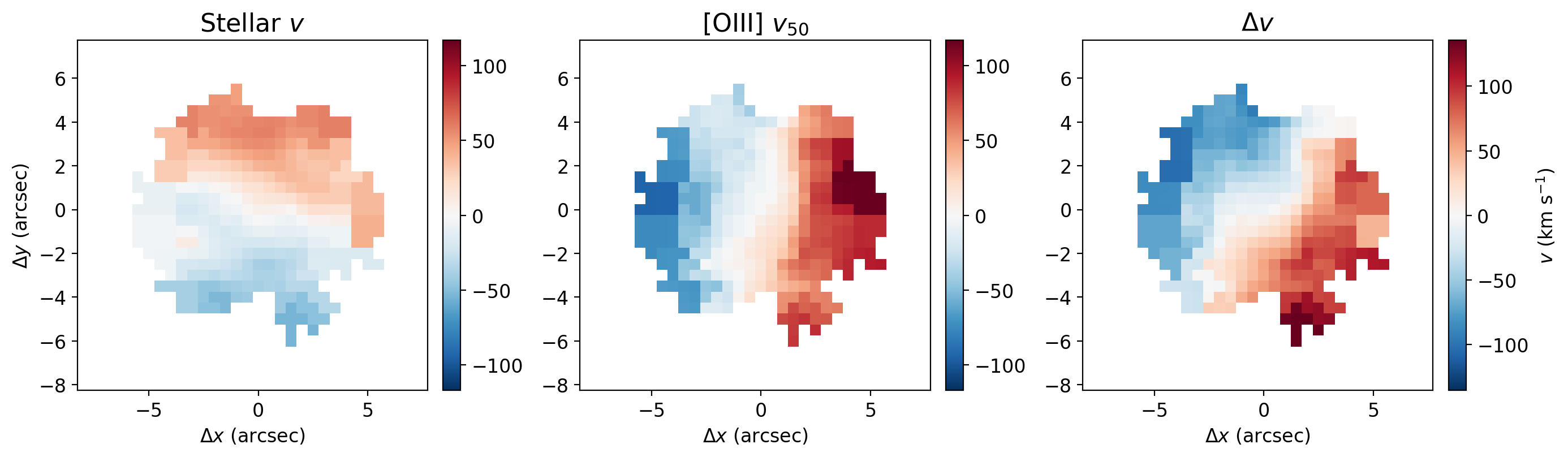}
    \includegraphics[width=0.49\textwidth]{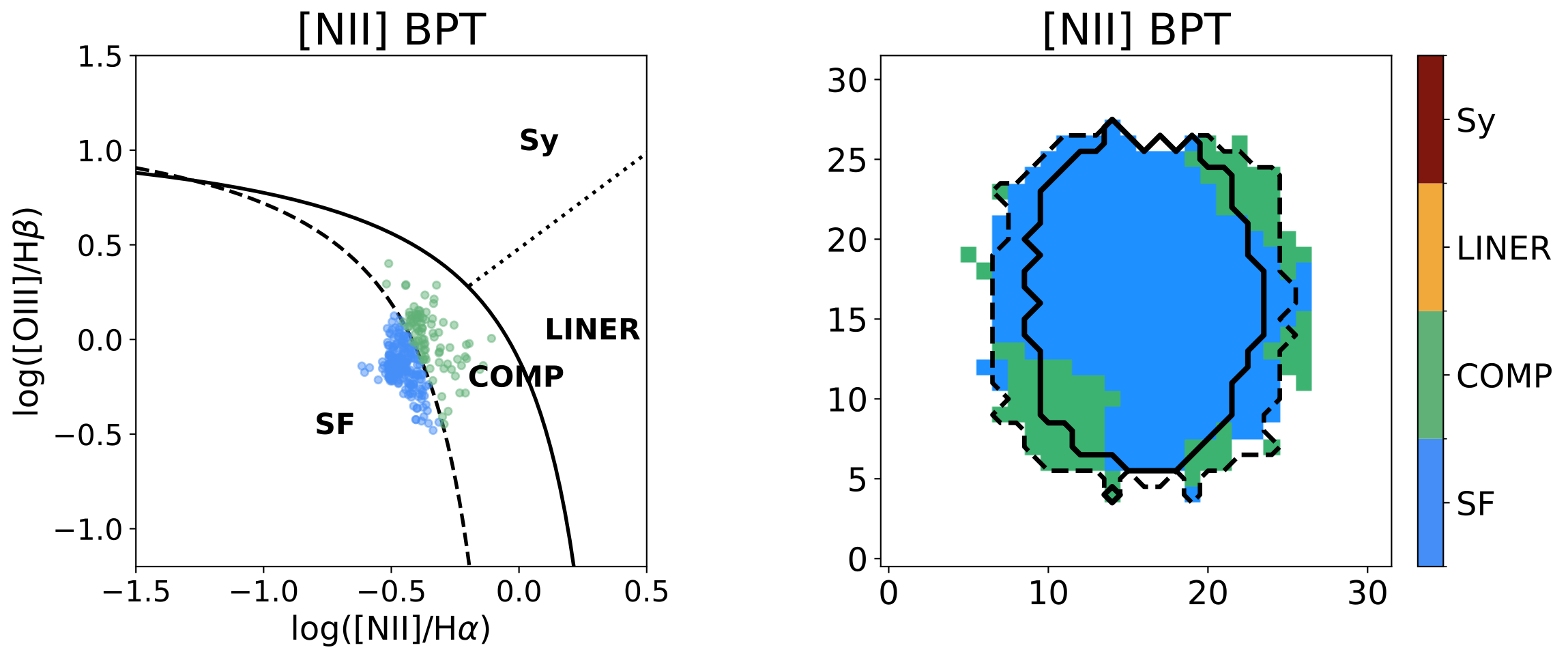}
    \includegraphics[width=0.49\textwidth]{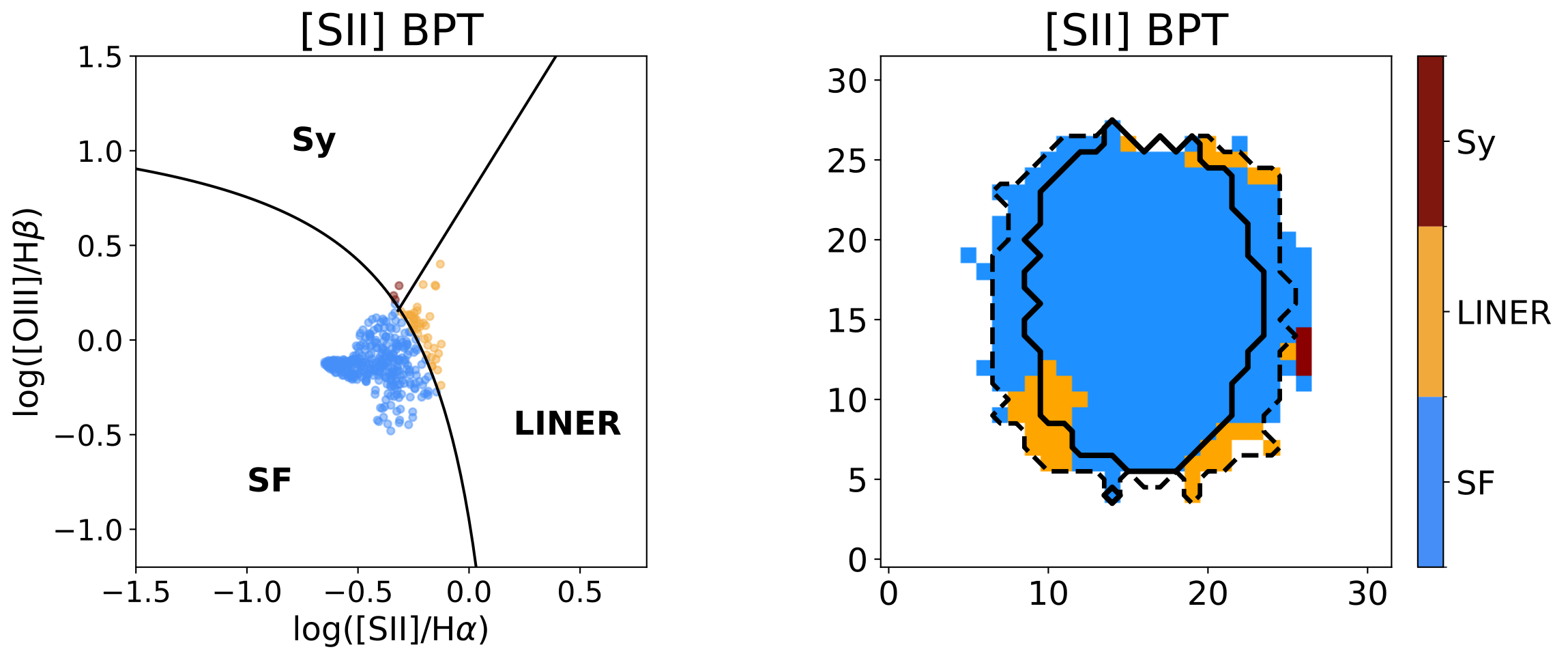}
    \includegraphics[width=0.49\textwidth]{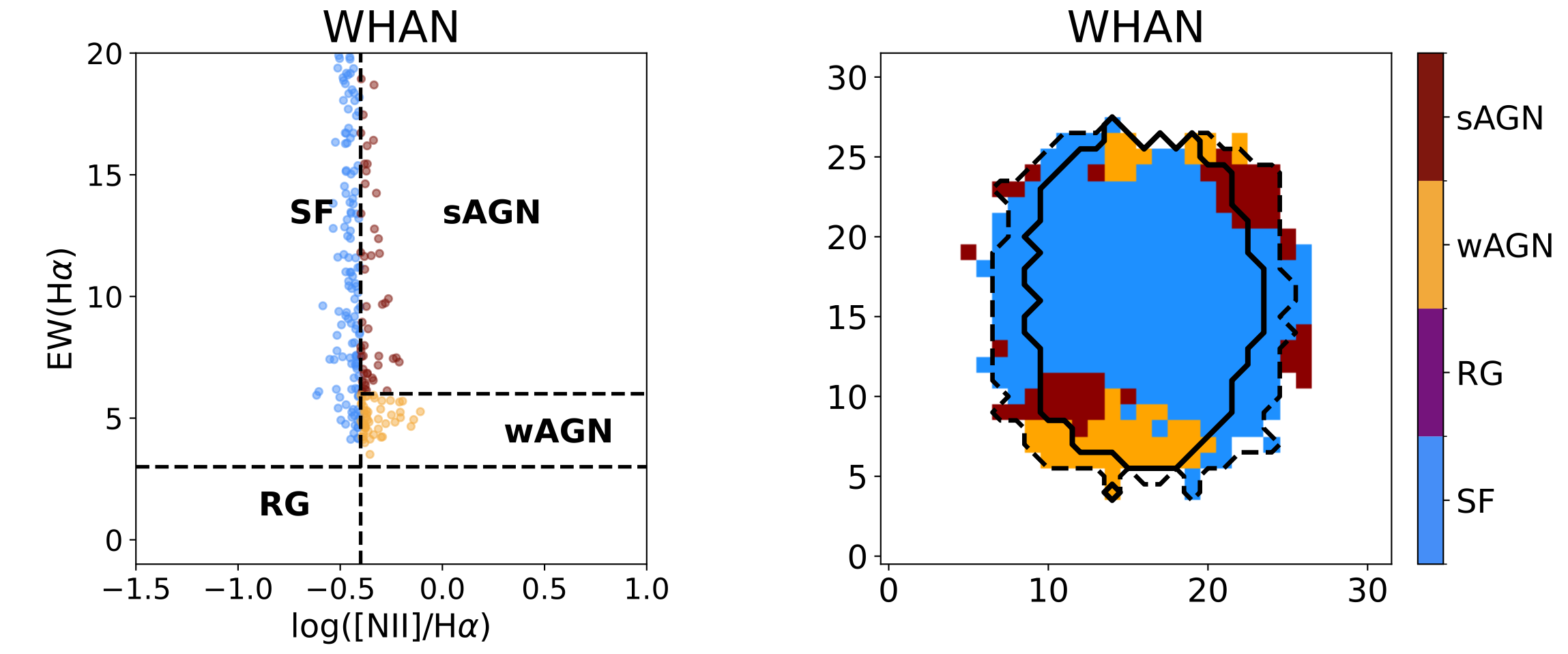} \hspace{0.19cm}
    \includegraphics[width=0.49\textwidth]{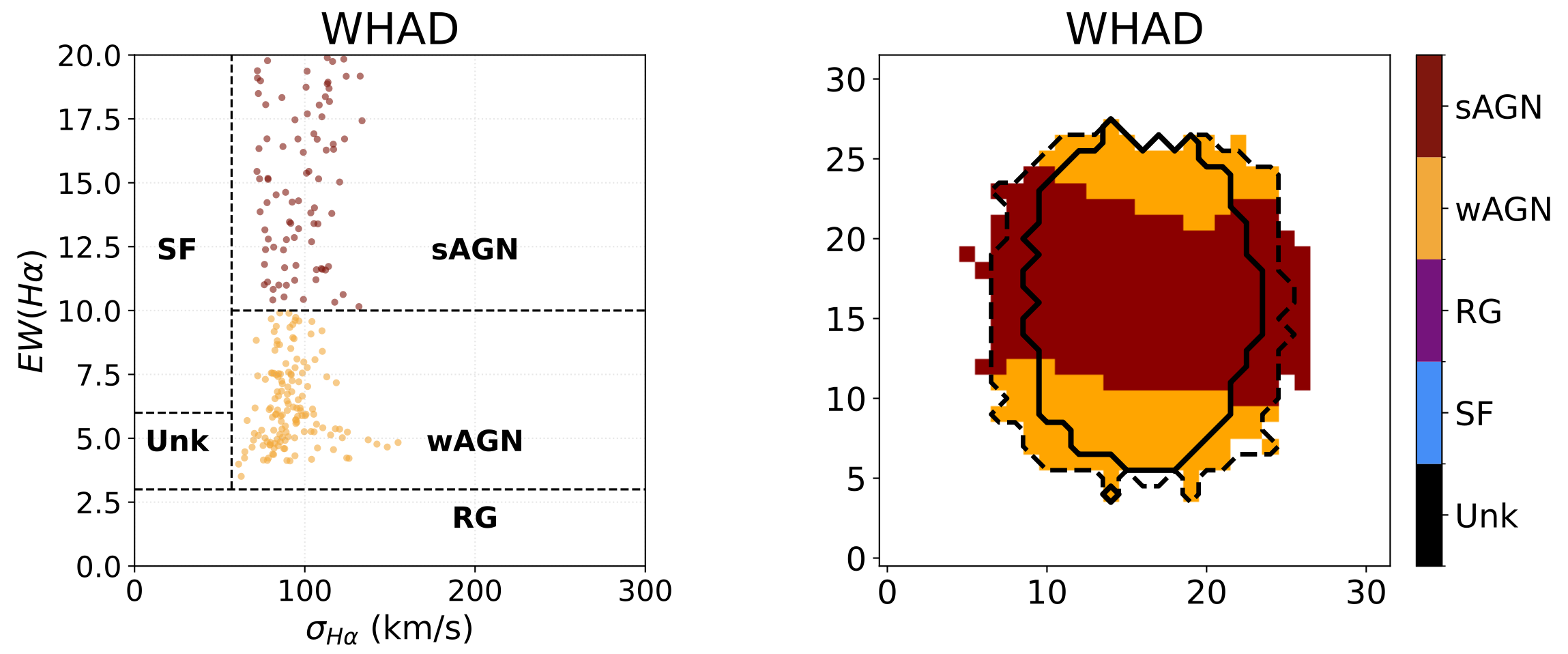}
    
    \caption{Maps and spectra of promising fossil outflow candidate 9885-1901. Same panels as in Fig. \ref{fig:8138-6101_final_plot}. The galaxy at redshift $z=0.023$ shows a relatively symmetric biconical shaped outflow along the minor galaxy axis with detachment from the galaxy core. Although large CFORs are detected, the absolute \oiii\, line width is relatively low compared to the other promising fossil outflow candidates. The resolved diagnostic diagrams show a mainly SF dominated galaxy in the BPT with some wAGN and sAGN signature detections in the WHAN diagram. Only the resolved WHAD diagram, which is also sensitive to broader line widths shows a similar biconical outflow but without a detachment in the center. The \oiii\, $v_{50}$ velocity axis is offset by $90^{\circ}$ compared to the rotation axis of the stellar velocity reinforcing the biconical outflow picture.
    }
    \label{fig:9885-1901_final_plot}
\end{figure*}

\begin{figure*}[ht!]
    \includegraphics[width=\textwidth]{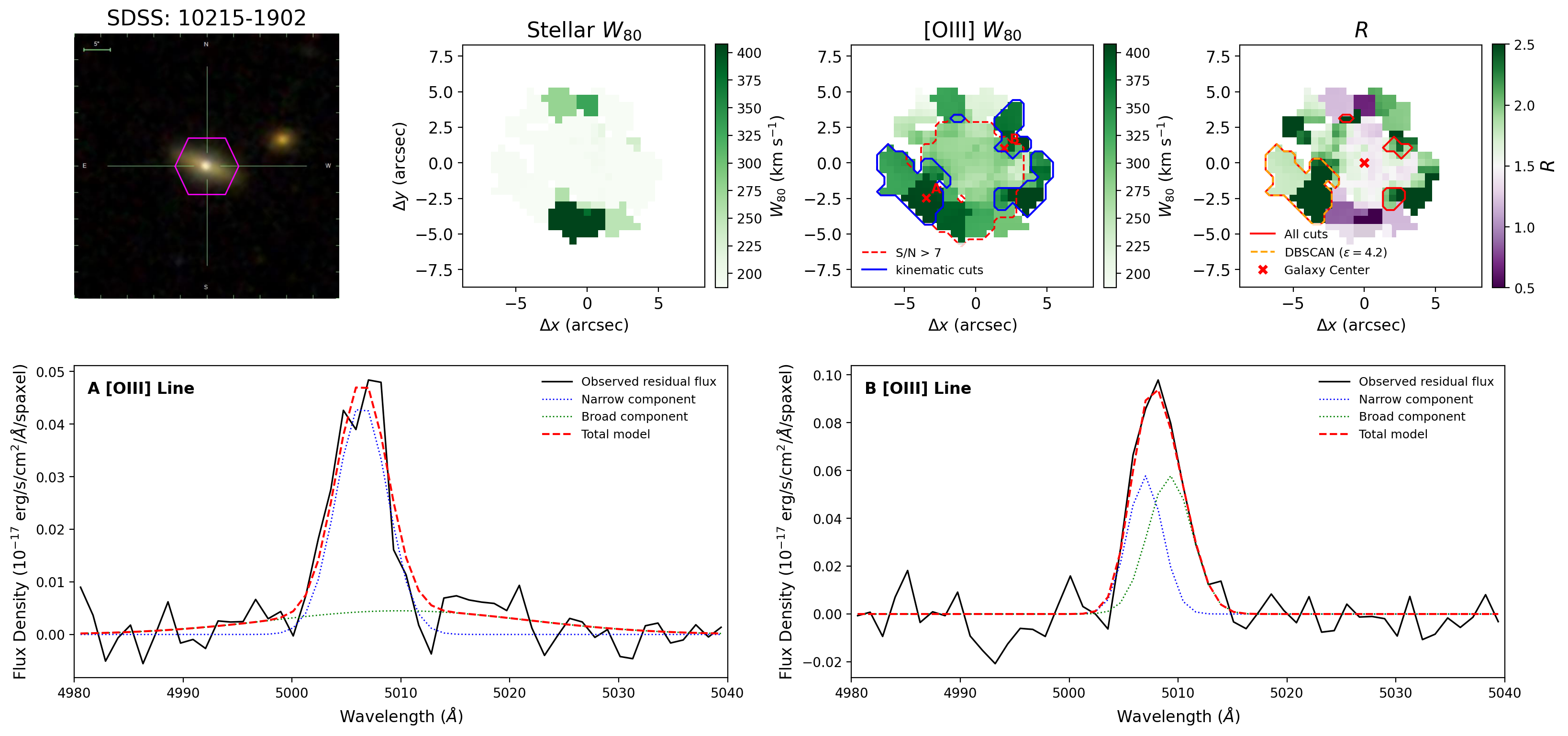}
    \includegraphics[width=0.265\textwidth]{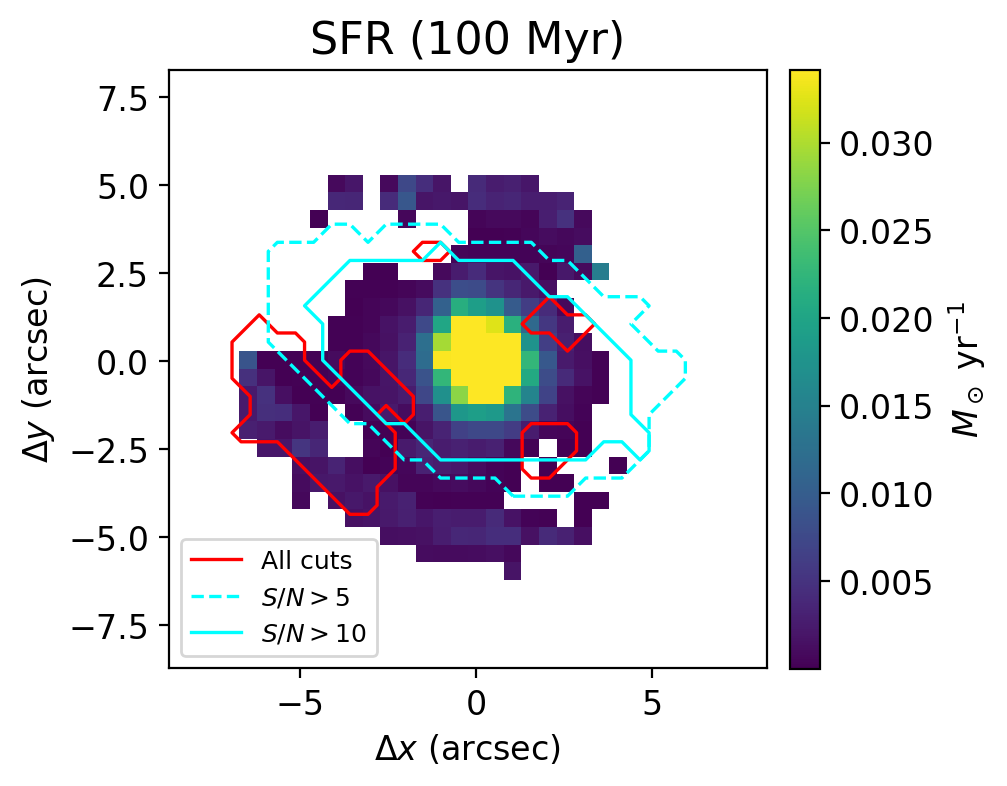}
    \includegraphics[width=0.73\textwidth]{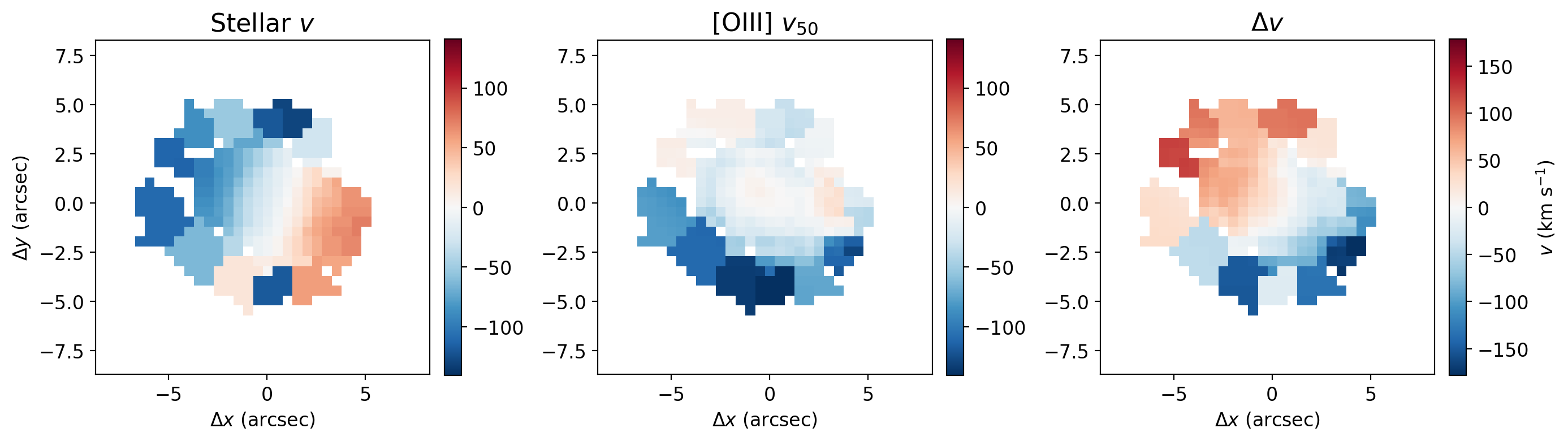}
    \includegraphics[width=0.49\textwidth]{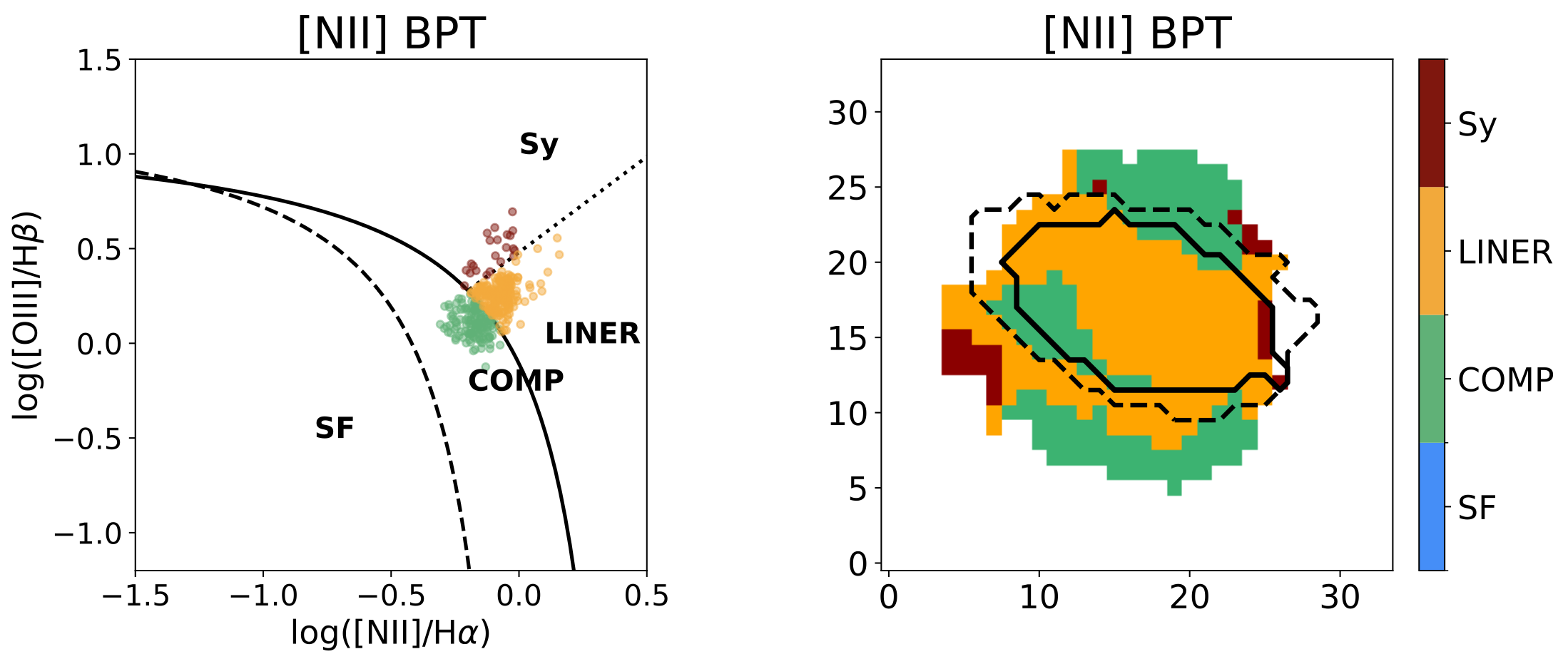}
    \includegraphics[width=0.49\textwidth]{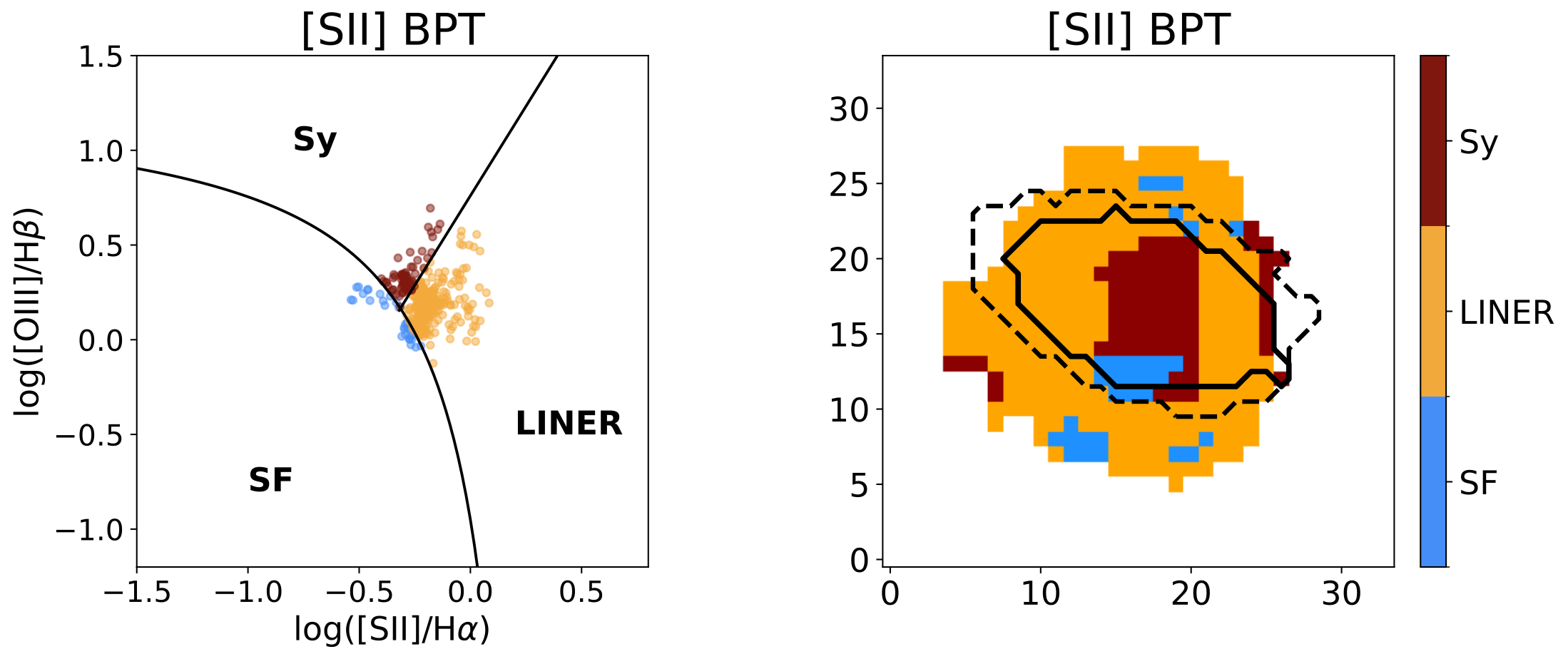}
    \includegraphics[width=0.49\textwidth]{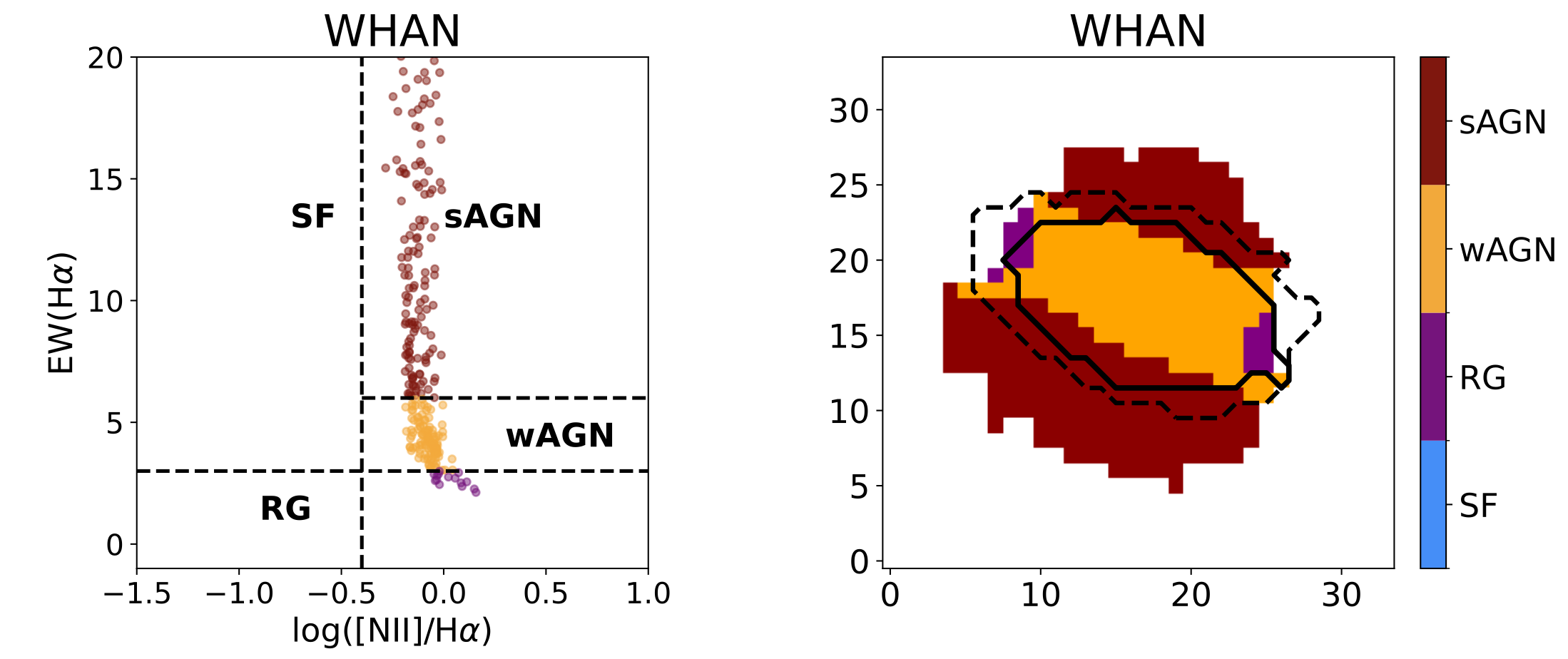} \hspace{0.19cm}
    \includegraphics[width=0.49\textwidth]{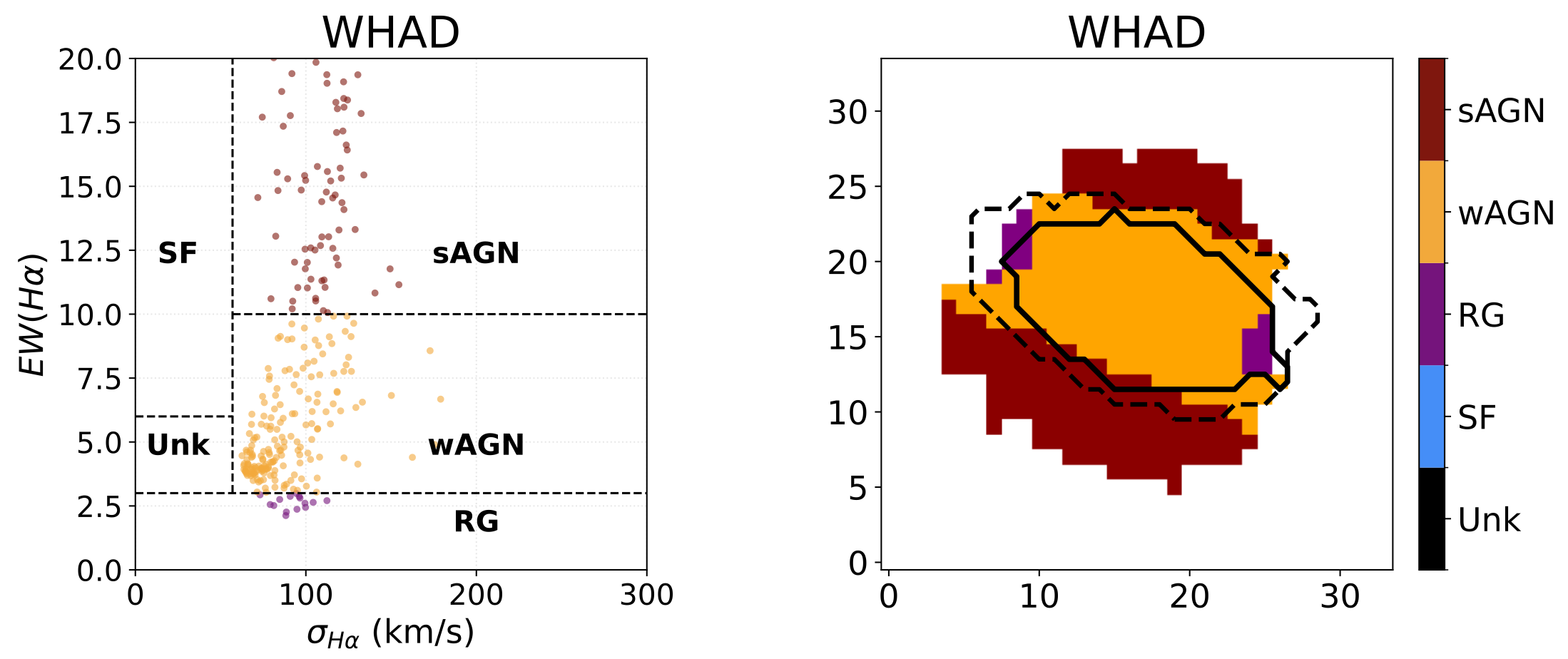}
    
    \caption{Maps and spectra of promising fossil outflow candidate 10215-1902. Same panels as in Fig. \ref{fig:8138-6101_final_plot}. This galaxy at redshift $z=0.040$ shows again a detachment from the nucleus and a lopsided main CFOR along the southeast oriented minor axis with a clear secondary component in the emission line. The \oiii\, velocity map generally shows lower velocity offset compared to the stellar velocity except in the southeast direction, where the CFOR is detected. For this galaxy, the ionized gas movement does not seem to follow the stellar rotation well. In the galaxy center there is a subtle red shifted region, which indicates a gas inflow. This results in a curved axis in the residual velocity map with a redshifted region in the center. Especially the \nii\, BPT shows Seyfert like ionization in the CFOR. The galaxy nucleus is still classified as LINER and even Seyfert like in the \sii\, BPT. The WHAN and WHAD maps also show wAGN like ionization in the galaxy center but further out sAGN signatures in a biconical shape. Generally in the plots displayed here the double Gaussian fits are showcased to highlight the asymmetry of the emission lines. Sometimes when the outflows are located at lower signal, the single component Gaussian was a better fit and was used for the analysis.
    }
    \label{fig:10215-1902_final_plot}
\end{figure*}

\begin{figure*}[ht!]
    \includegraphics[width=\textwidth]{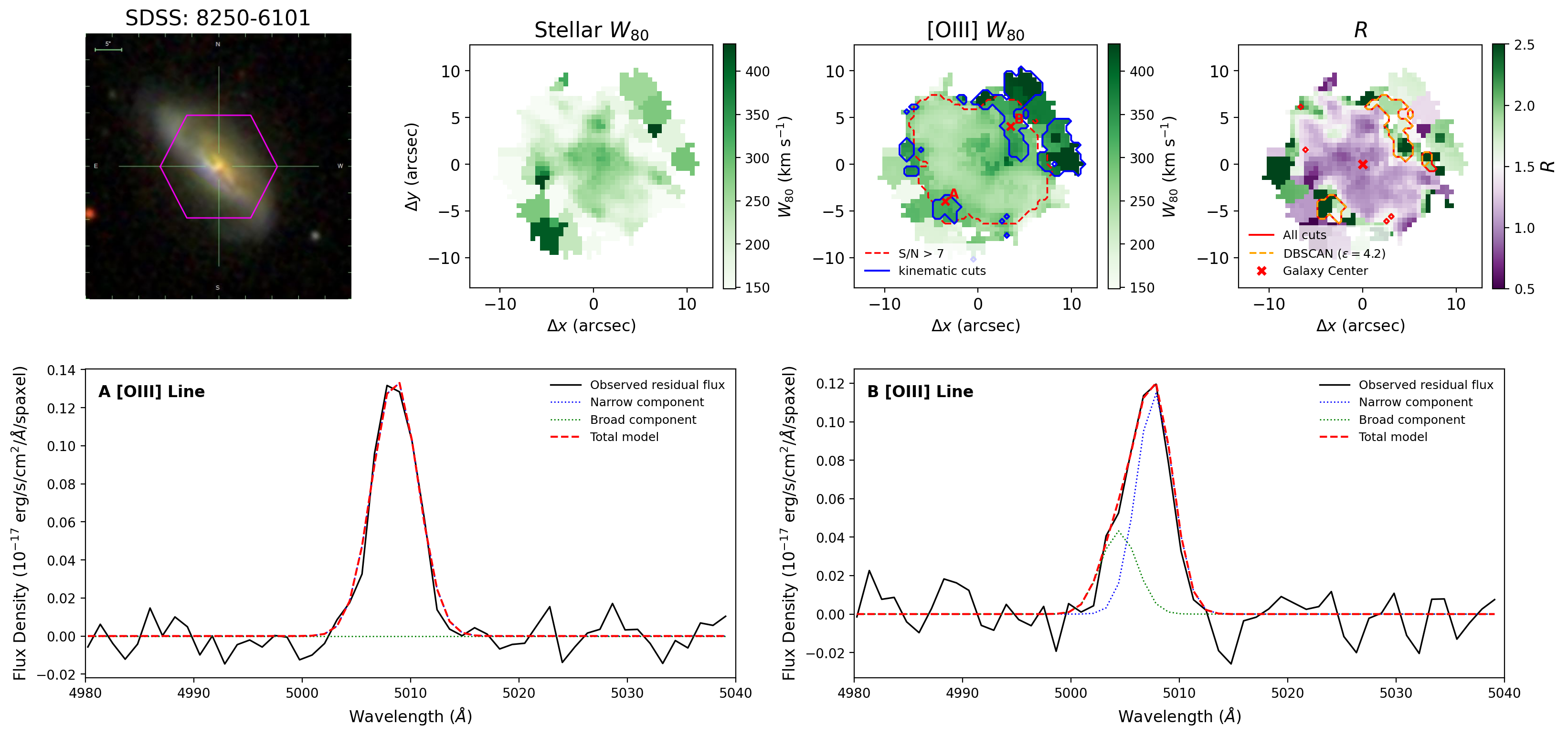}
    \includegraphics[width=0.265\textwidth]{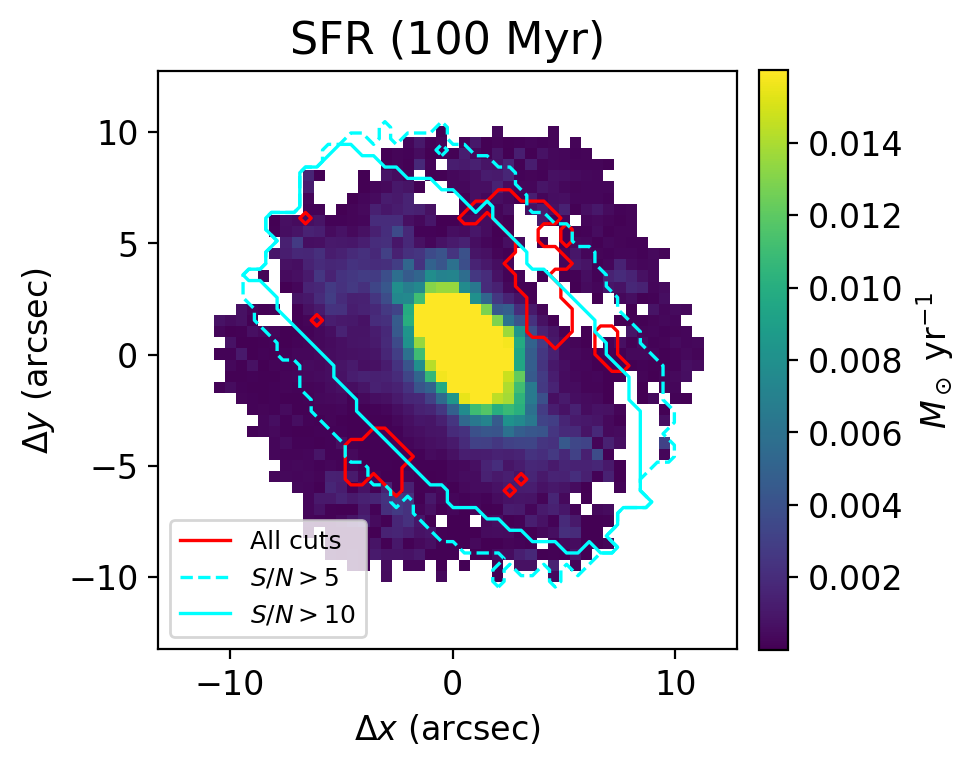}
    \includegraphics[width=0.73\textwidth]{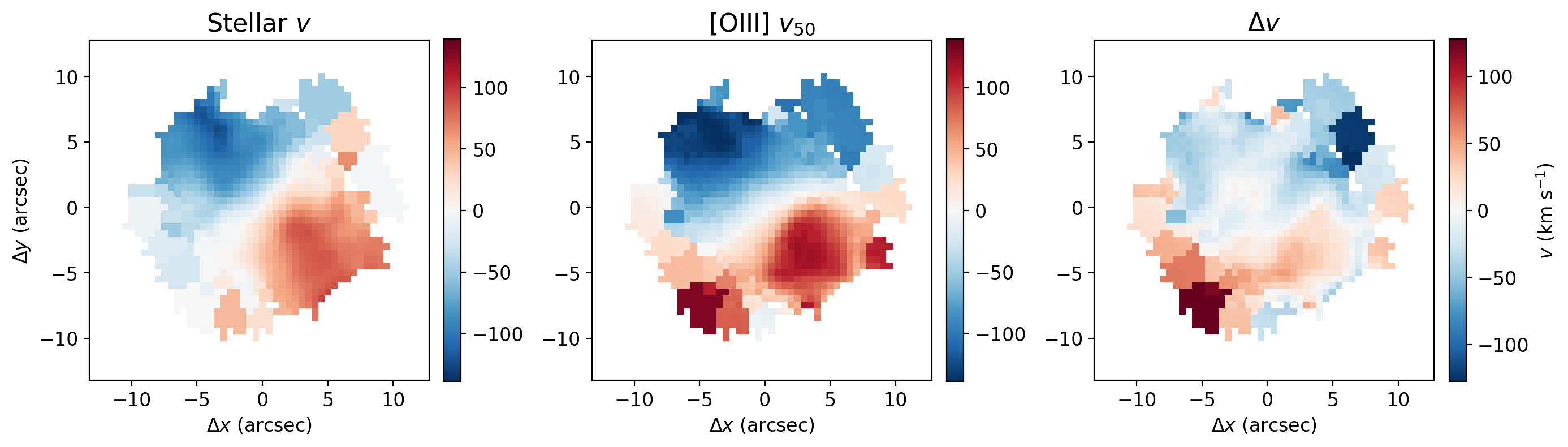}
    \includegraphics[width=0.49\textwidth]{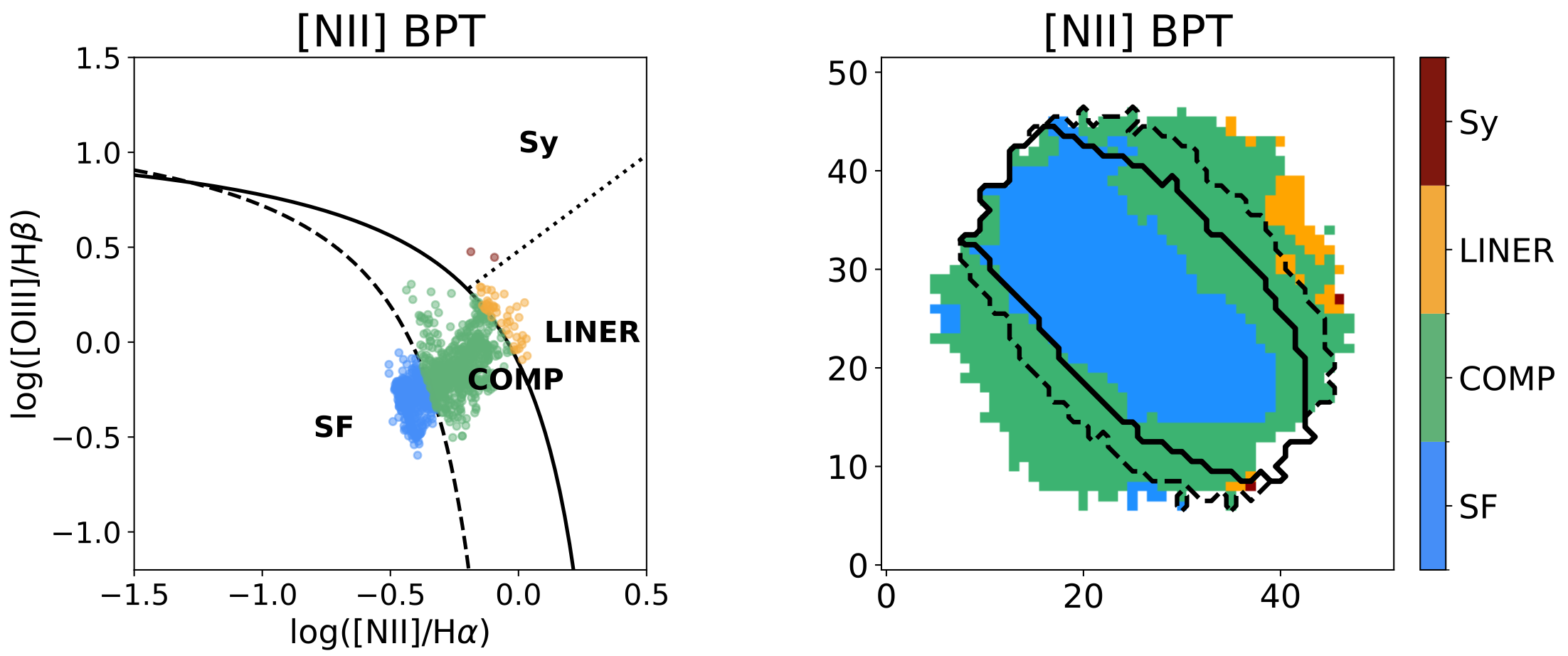}
    \includegraphics[width=0.49\textwidth]{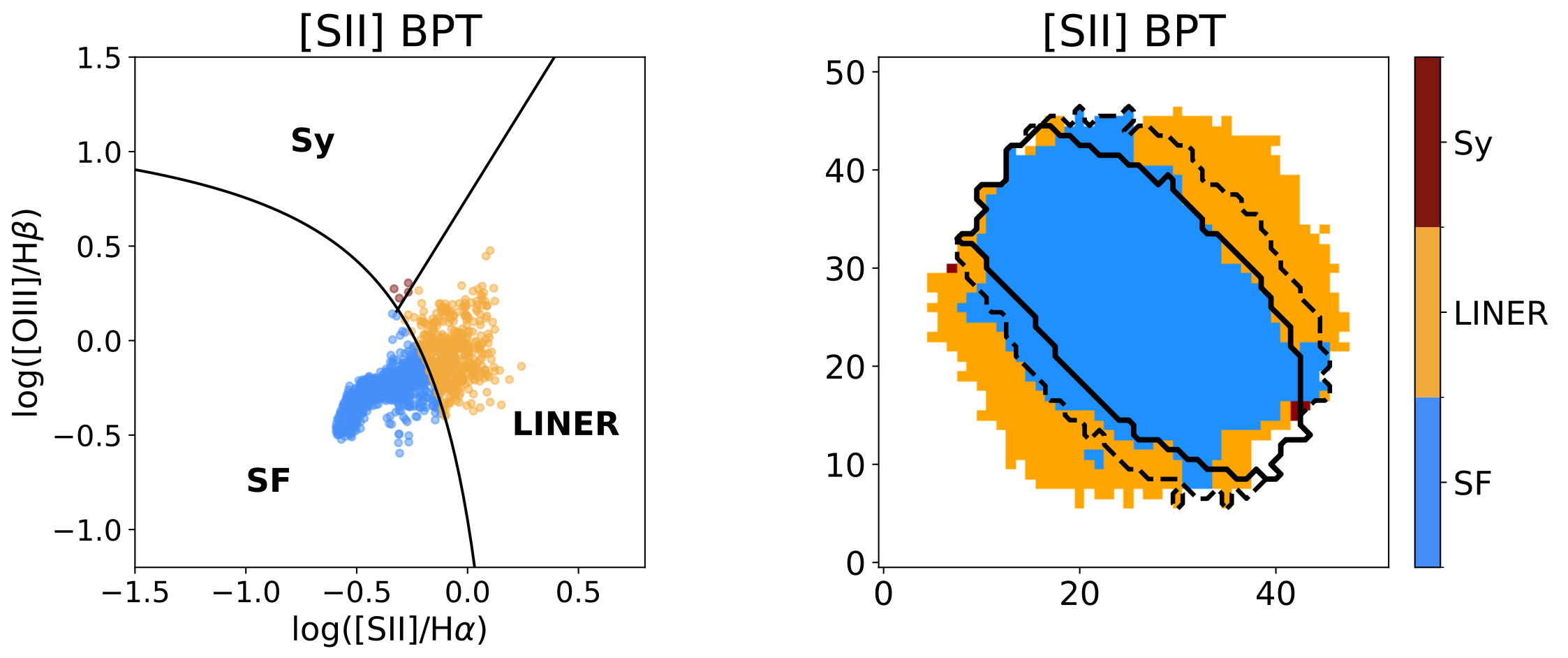}
    \includegraphics[width=0.49\textwidth]{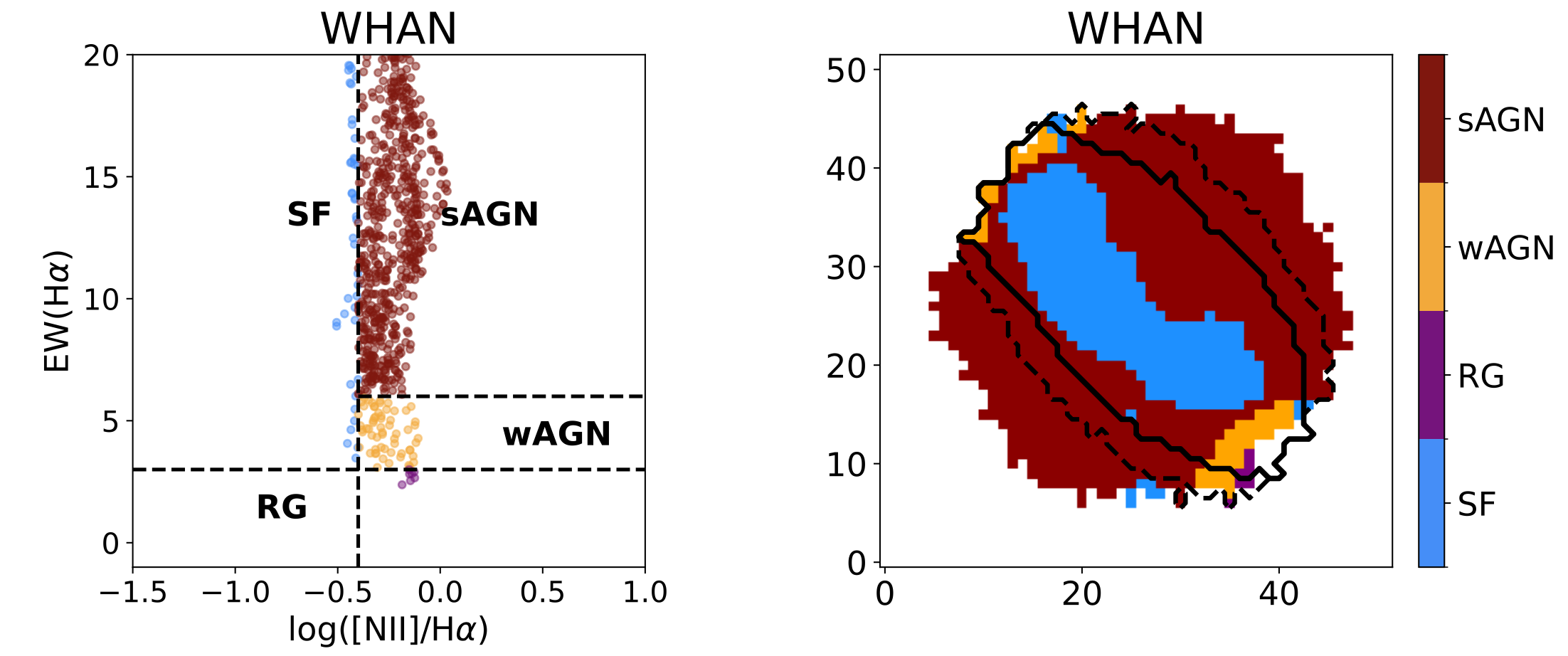} \hspace{0.19cm}
    \includegraphics[width=0.49\textwidth]{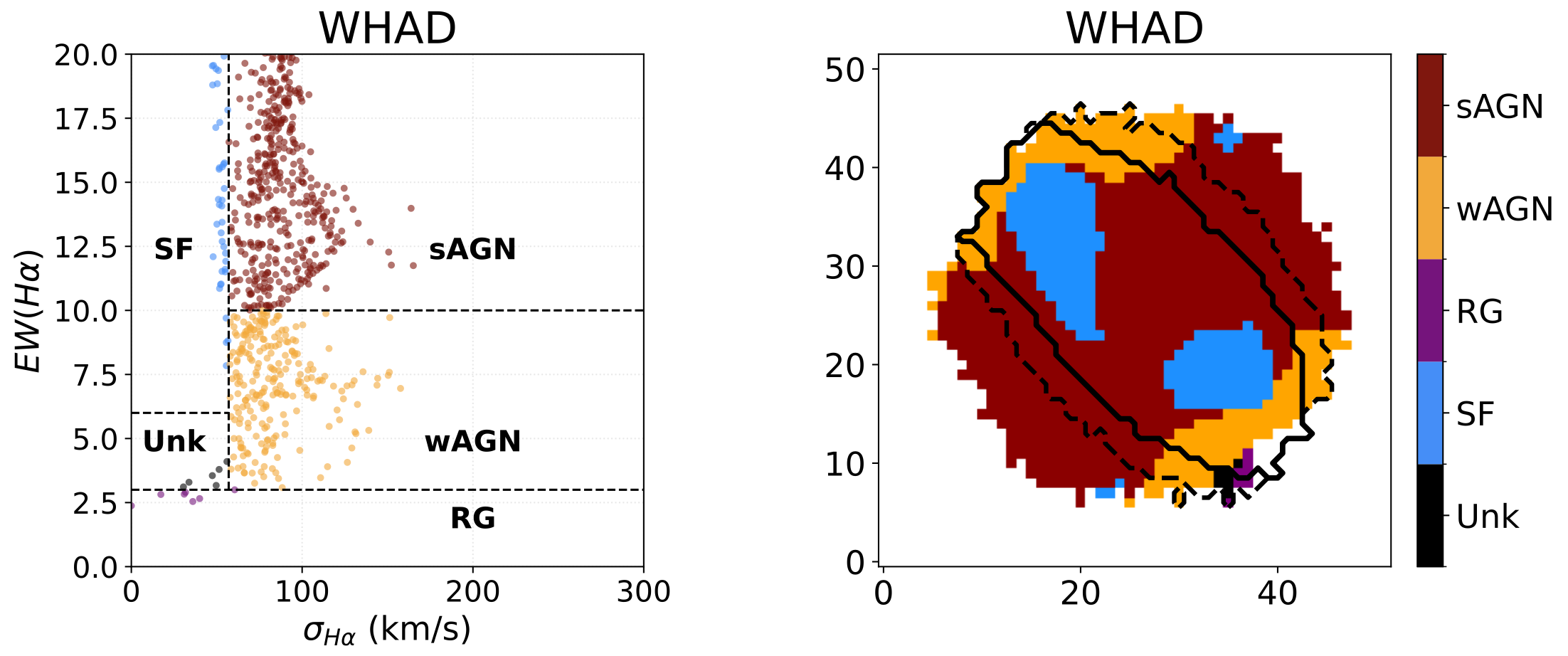}
    
    \caption{Maps and spectra of promising galaxy 8250-6101 (MaNGA ID: 1-217221). Same panels as in Fig. \ref{fig:8138-6101_final_plot}. The galaxy is classified as a spiral galaxy from the Galaxy Zoo 1 project \citep{Lintott_2011} and is at redshift $z=0.028$. Here a detached lopsided CFOR along the northwest minor galaxy axis is observed. In the spectrum B a more pronounced broad component of the \oiii\, line profile, compared to the CFOR in the southeast is shown. The asymmetry might also be caused by the observation angle because the other outflow cone should be located behind the galaxy disk. If the \oiii\, $W_{80}$ map and the $R$ map are inspected in more detail, an extension of higher line widths connecting the galaxy center and the detected CFOR can be observed. If the absolute cut would be lower, the CFOR would still be attached to the nucleus. In the \oiii\, LOS velocity map a curve of the rotational axis and a deviation from the straight rotation axis seen in the stellar velocity map can be seen, where the CFOR is detected.
    }
    \label{fig:8250-6101_final_plot}
\end{figure*}

\begin{figure*}[ht!]
    \includegraphics[width=\textwidth]{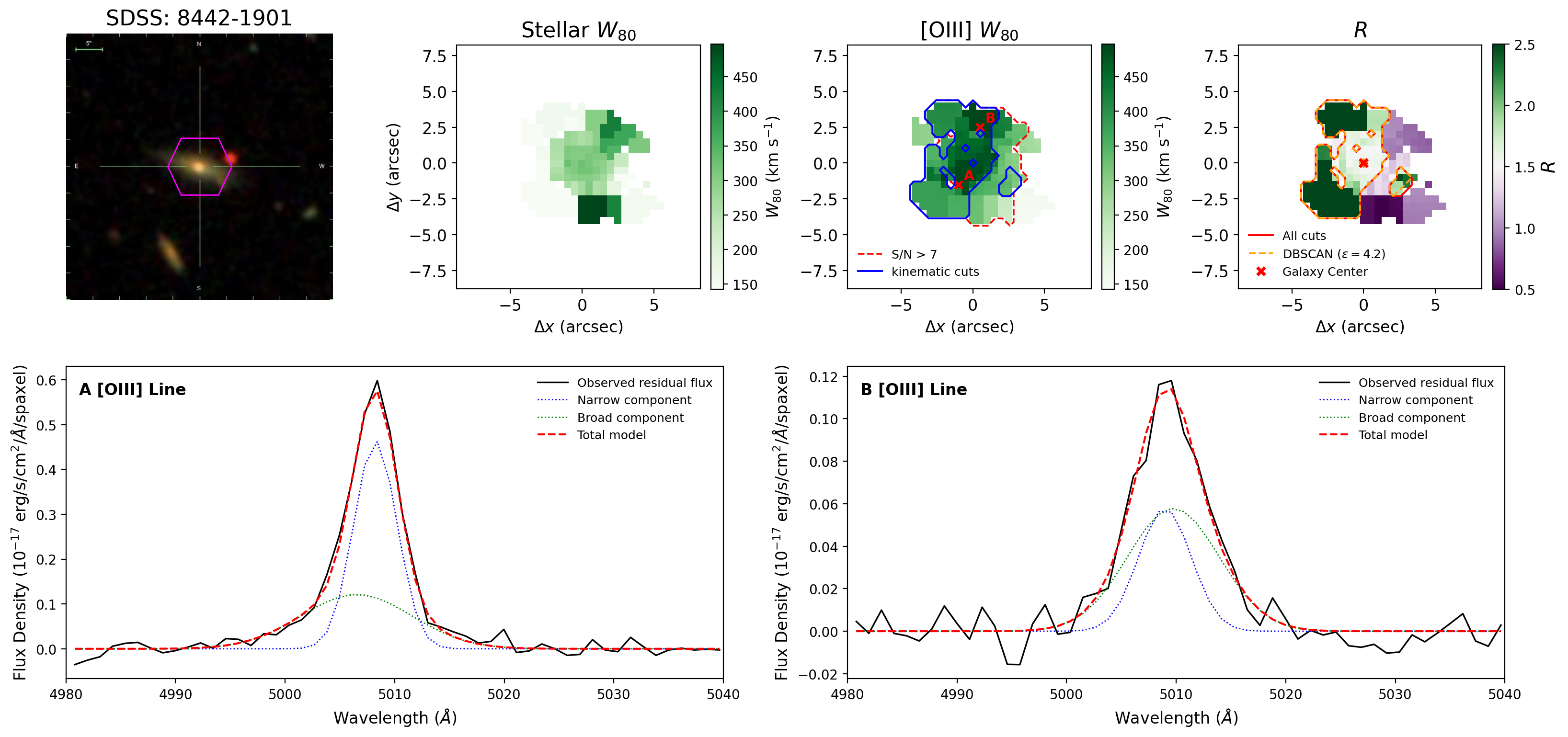}
    \includegraphics[width=0.273\textwidth]{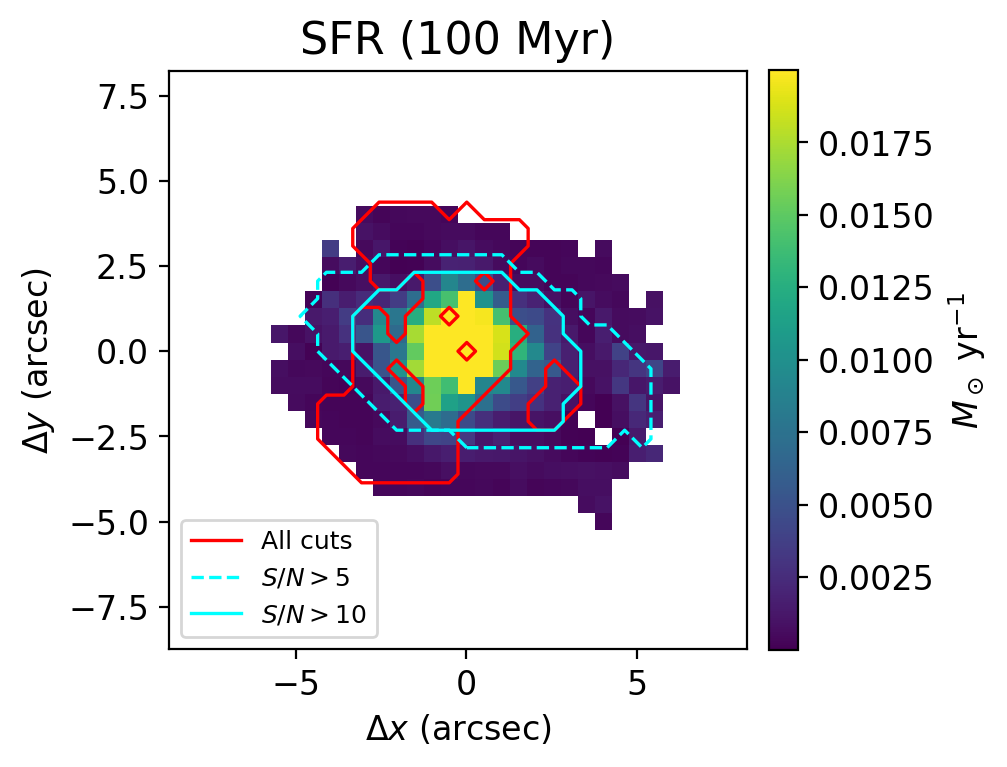}
    \includegraphics[width=0.727\textwidth]{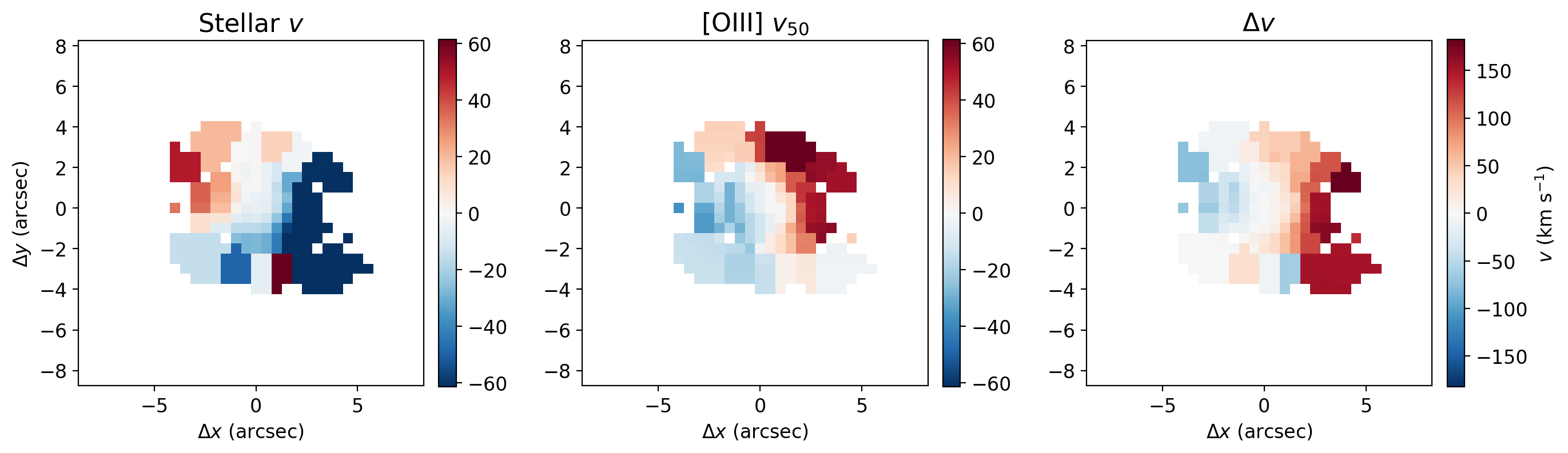}
    \includegraphics[width=0.49\textwidth]{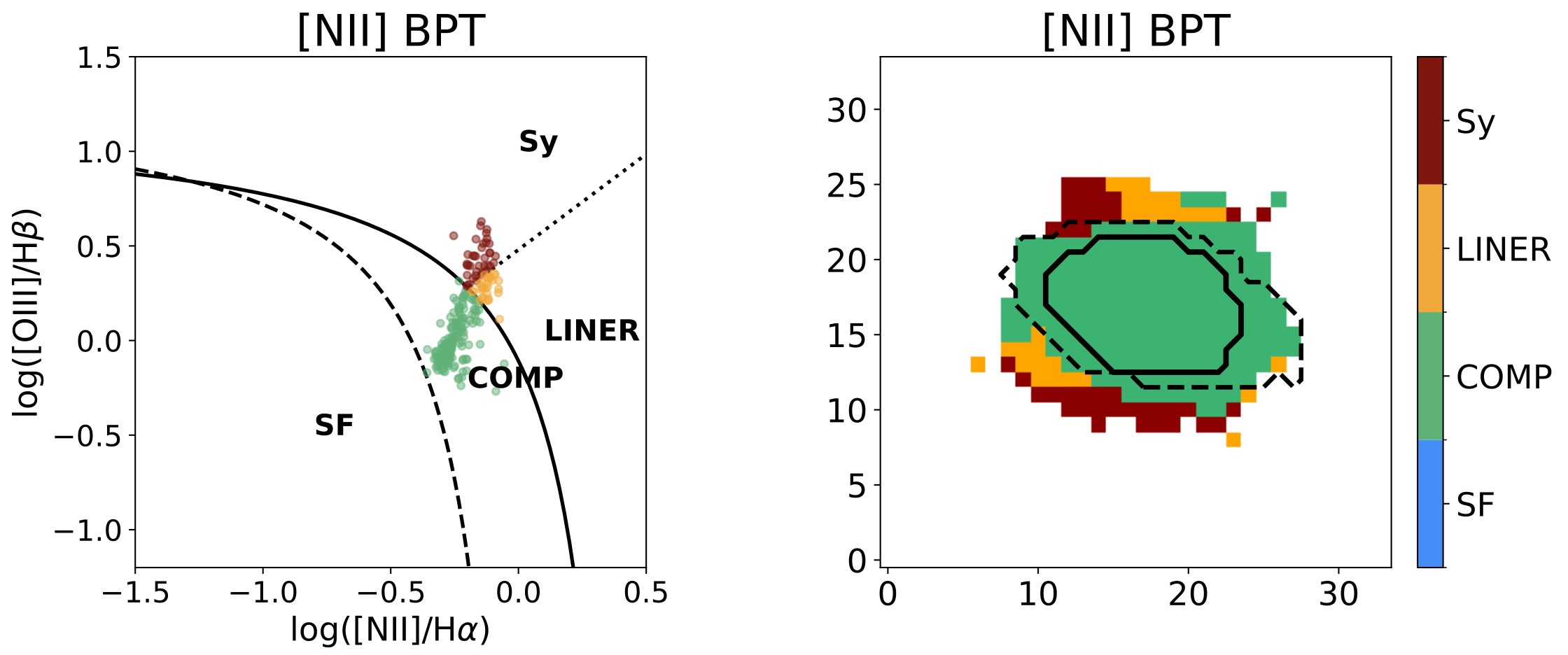}
    \includegraphics[width=0.49\textwidth]{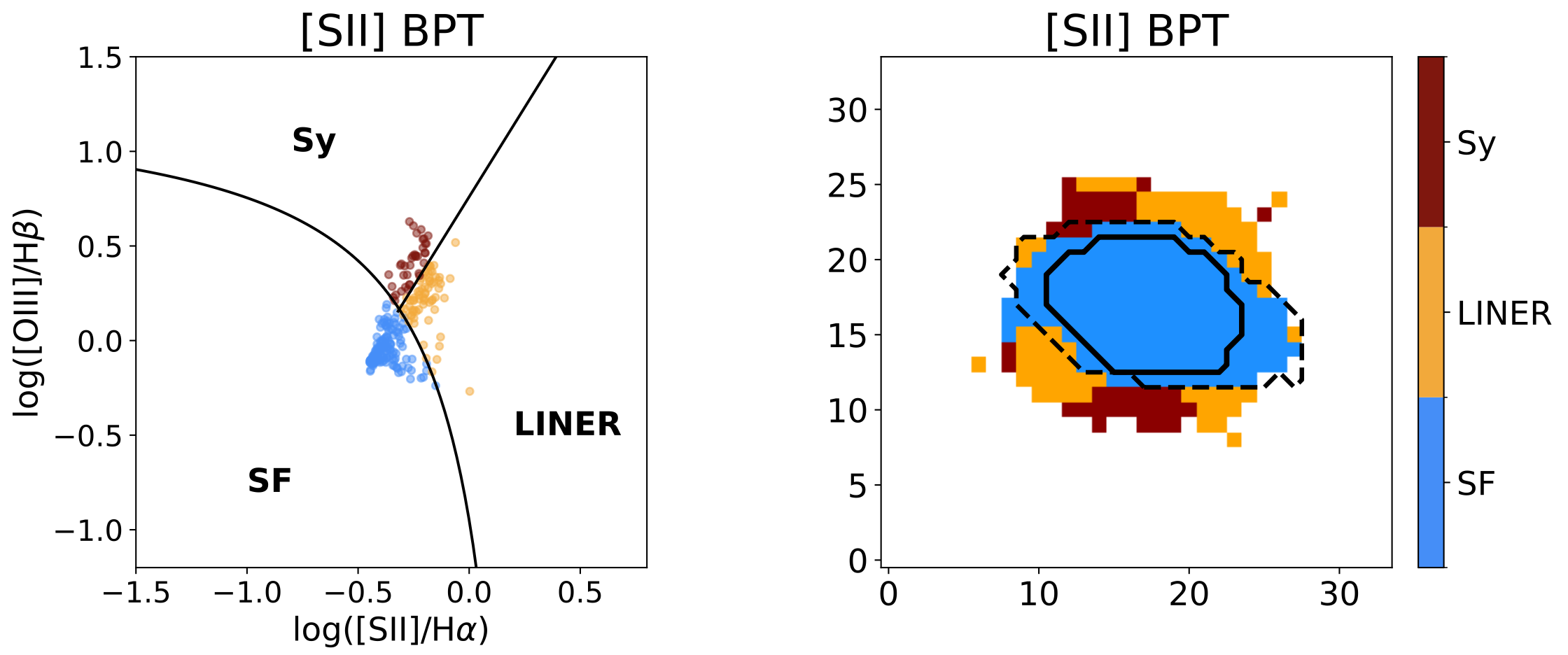}
    \includegraphics[width=0.49\textwidth]{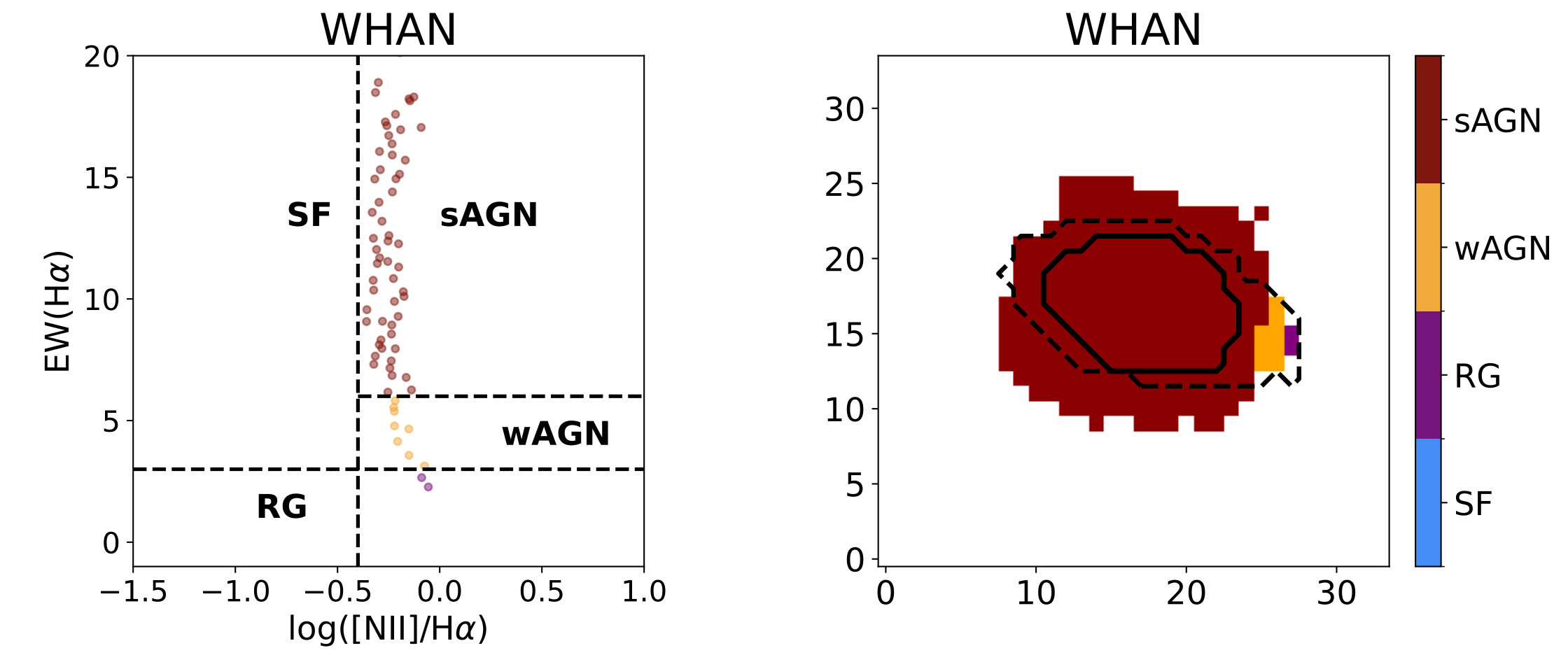} \hspace{0.19cm}
    \includegraphics[width=0.49\textwidth]{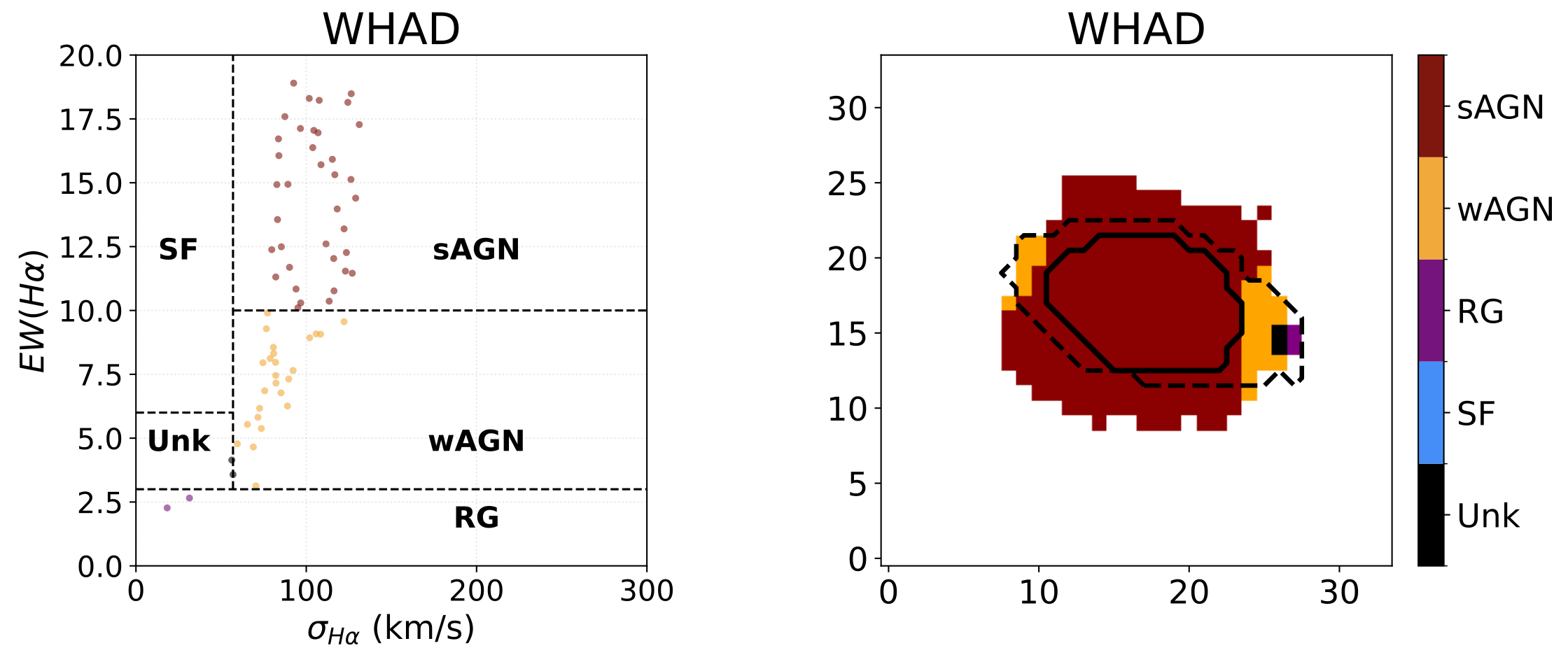}
    
    \caption{Maps and spectra of promising galaxy 8442-1901 (MaNGA ID: 1-415354) at redshift $z=0.036$. The same panels are shown as in Fig. \ref{fig:8138-6101_final_plot}. In the \oiii\, map kinematic elevation for a large part of the galaxy can be seen. Inspecting the CFOR in the $R$ map, we observe that the line widths relatively grow towards larger distances from the galaxy core along the galaxy minor axis compared to the stellar dispersion. In the velocity maps large deviations between the stellar and the \oiii\, LOS velocity are shown. Galaxy 8442-1901 shows Seyfert and LINER signatures in the BPT diagrams towards the outskirts of the galaxy but the \sii\, diagram classifies most of the central region of the galaxy as SF. The WHAN and WHAD diagrams on the other hand classify almost the entire galaxy as sAGN which coincides with the detections of the CFOR also in the galaxy center. 
    }
    \label{fig:8442-1901_final_plot}
\end{figure*}

\begin{figure*}[ht!]
    \includegraphics[width=\textwidth]{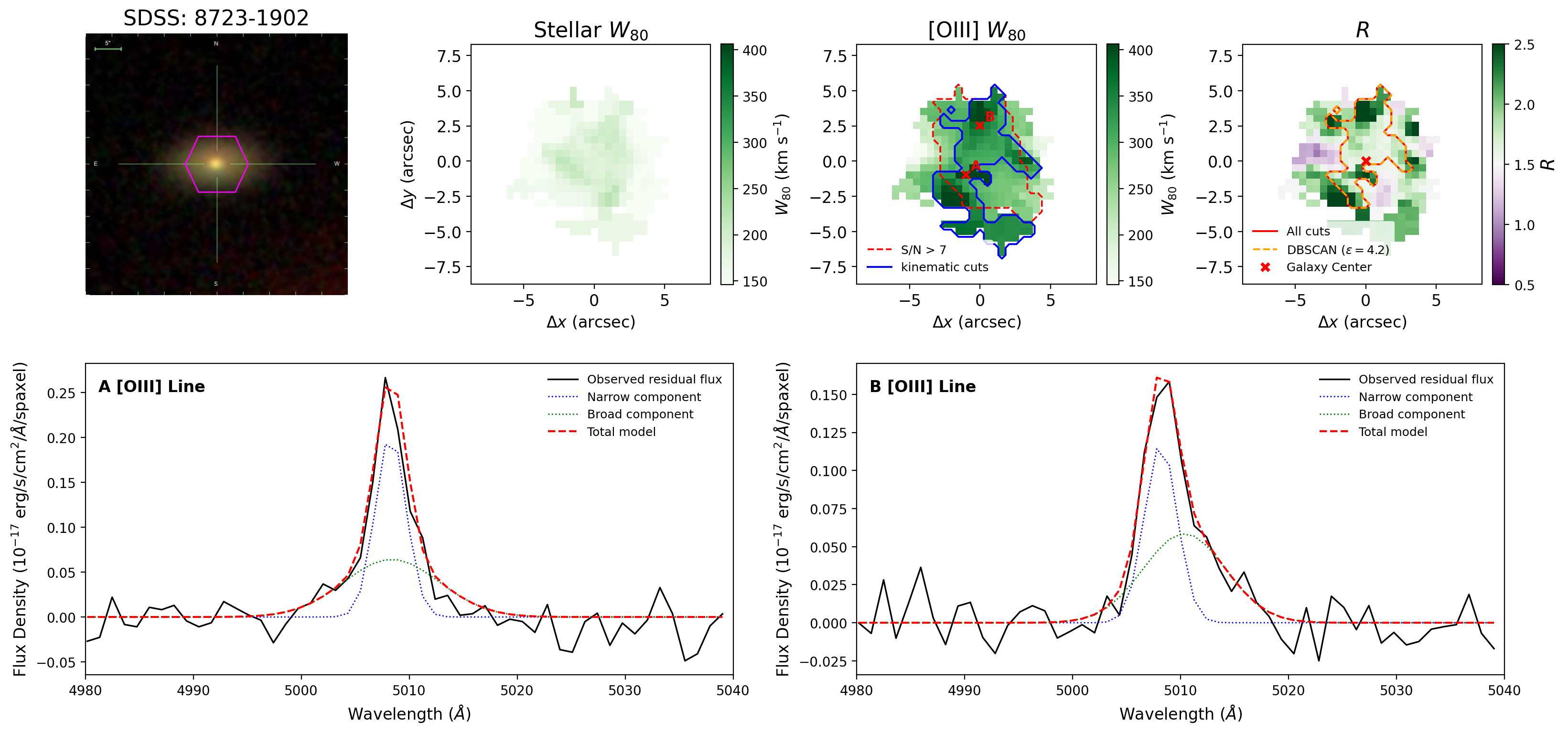}
    \includegraphics[width=0.27\textwidth]{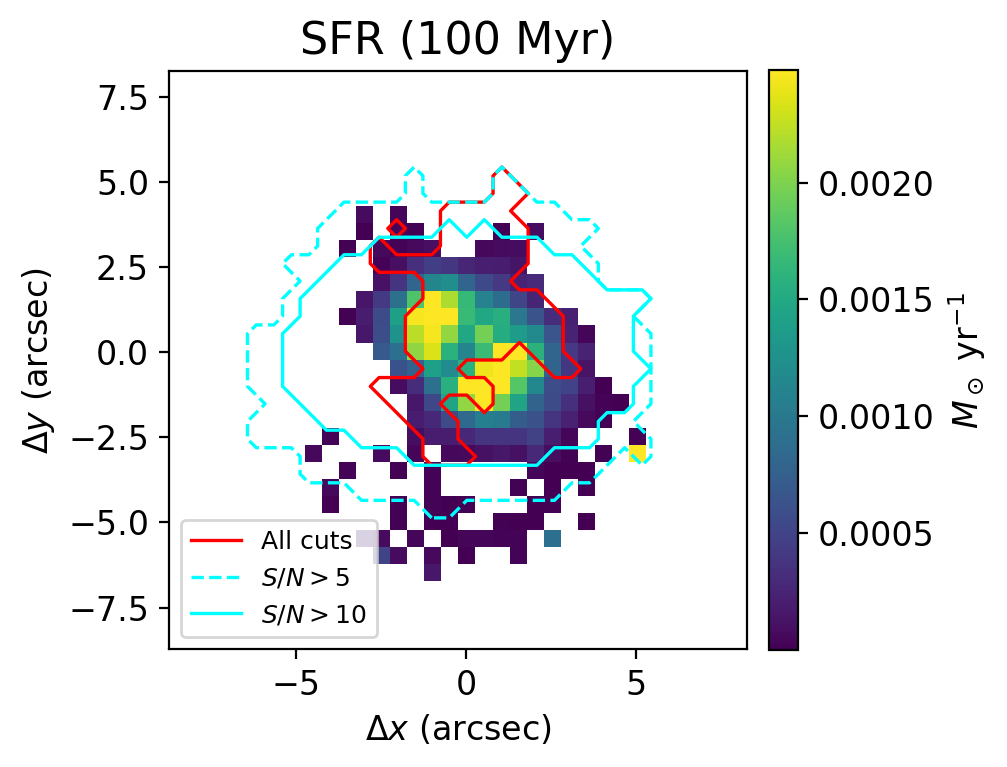}
    \includegraphics[width=0.73\textwidth]{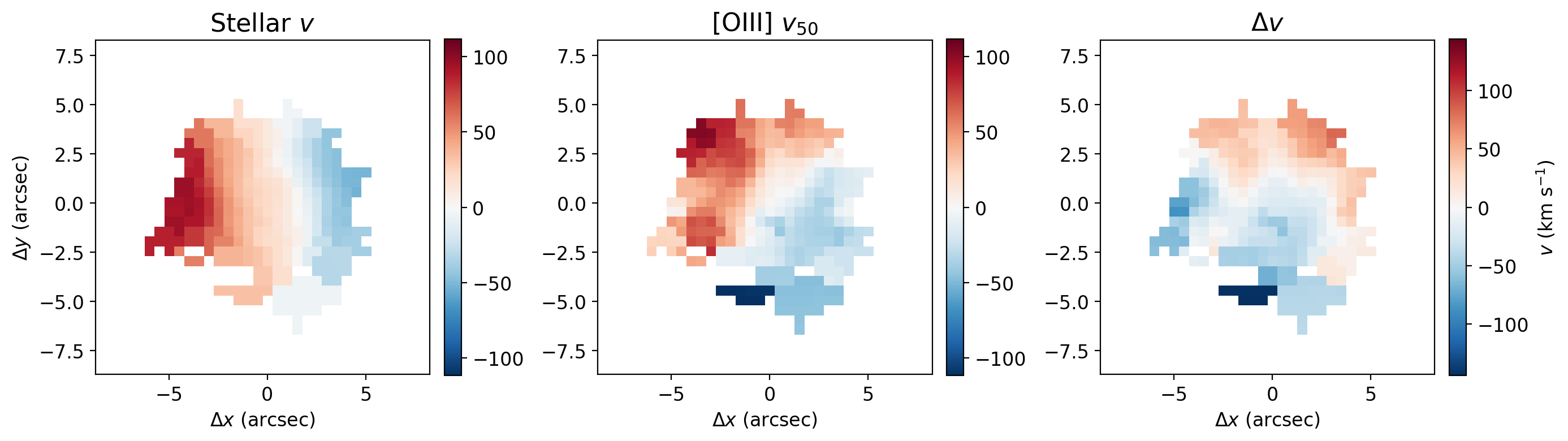}
    \includegraphics[width=0.49\textwidth]{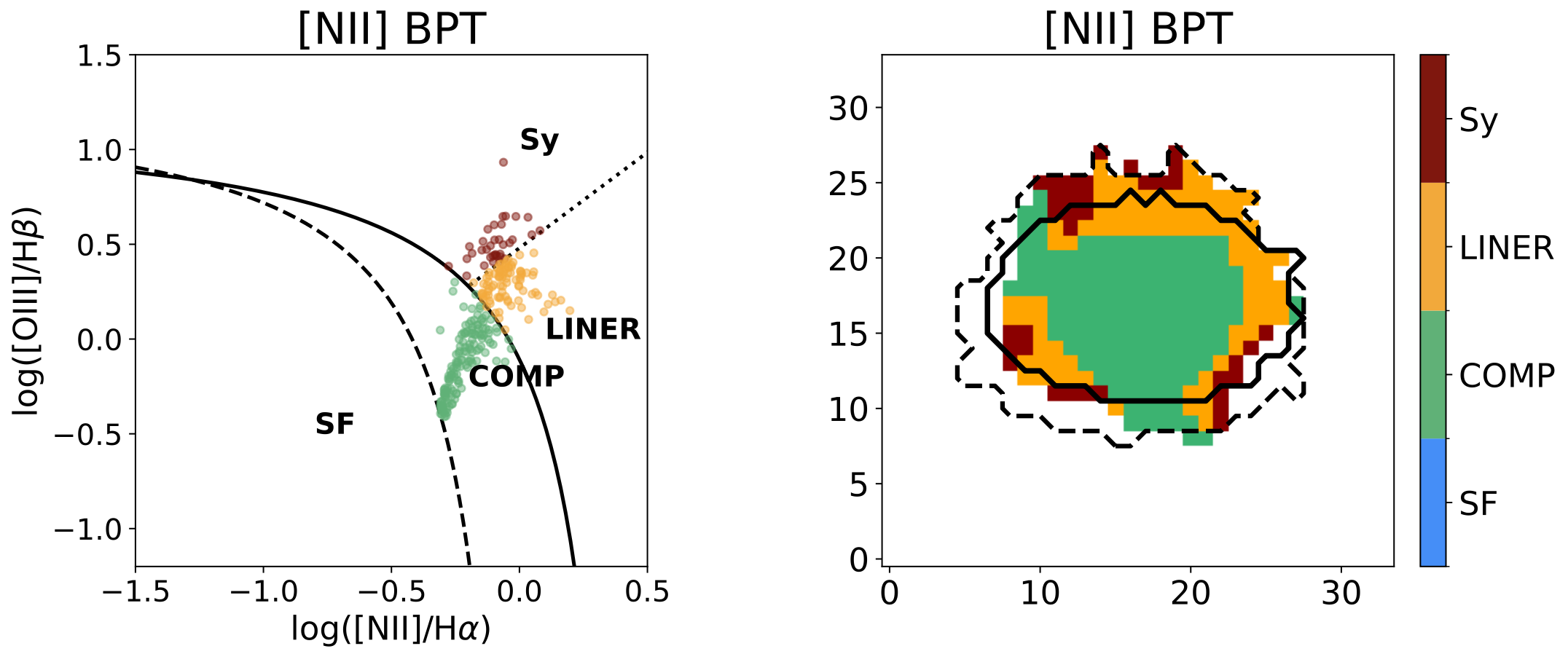}
    \includegraphics[width=0.49\textwidth]{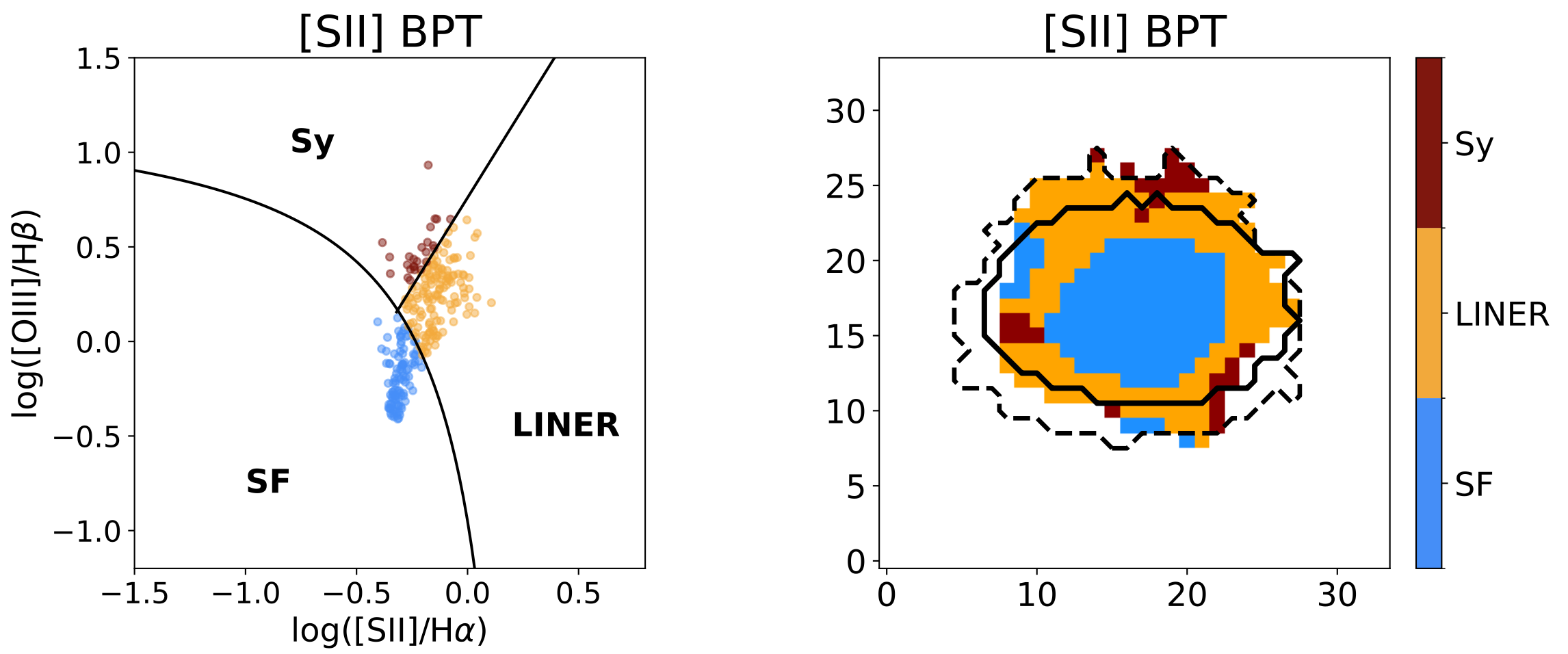}
    \includegraphics[width=0.49\textwidth]{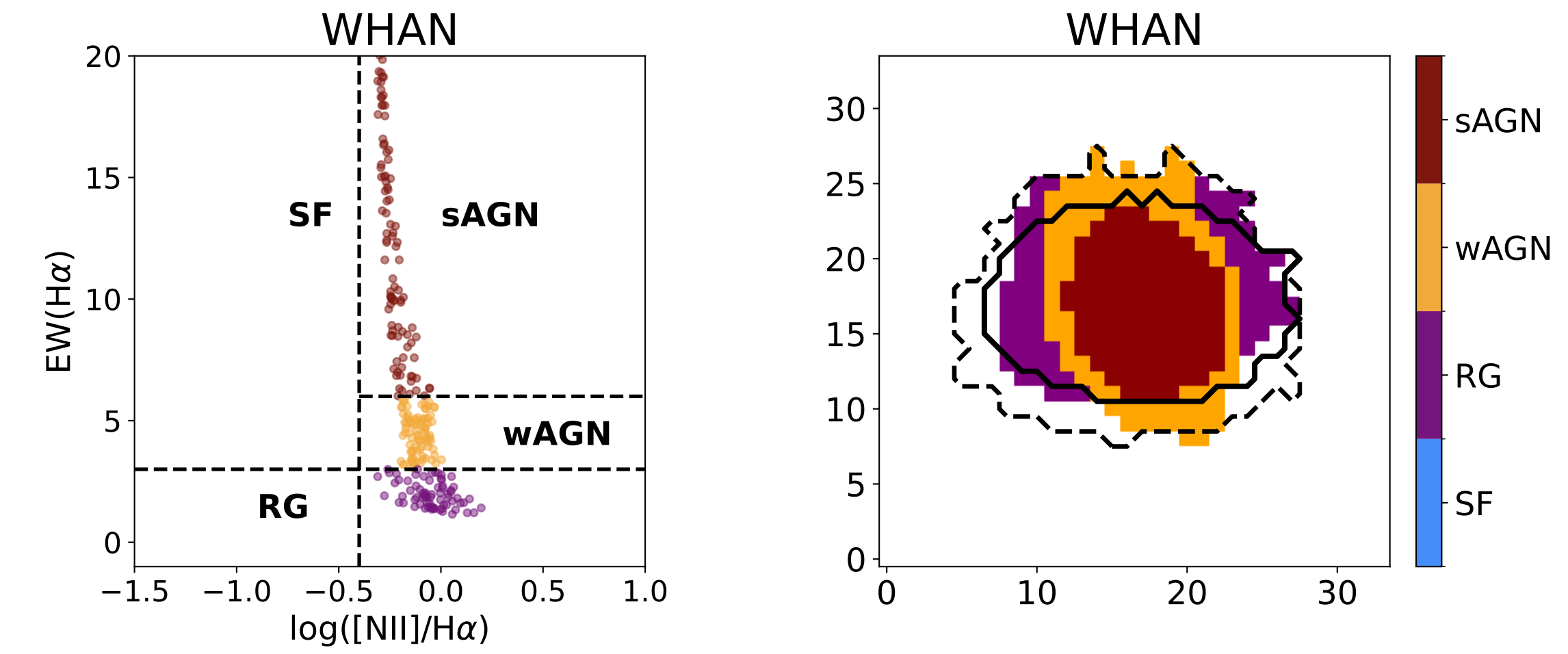} \hspace{0.19cm}
    \includegraphics[width=0.49\textwidth]{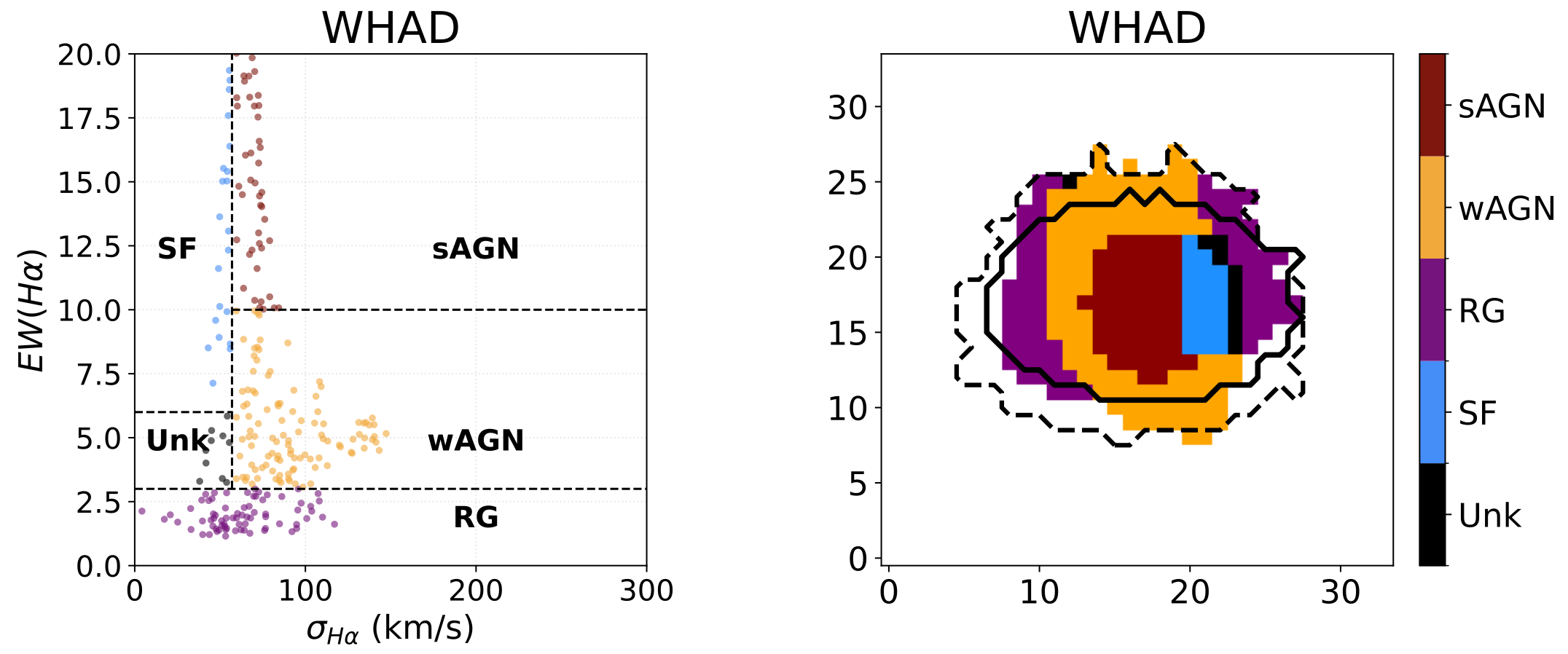}
    
    \caption{Maps and spectra of promising galaxy 8723-1902 (MaNGA ID: 1-352713). Same panels as in Fig. \ref{fig:8138-6101_final_plot}. The galaxy is classified as an elliptical galaxy from the Galaxy Zoo 1 project \citep{Lintott_2011} and is at redshift $z=0.025$. Here a CFOR along the galaxy minor axis can be seen, but the region shows attachment to the galaxy core. The horizontal bar of high \oiii\, $W_{80}$ values right below the galaxy center is a result of the selection algorithm choosing the two Gaussian fit as the best fit. Taking this into account we suggest a scenario of a detached outflow component in the north assuming the central elevation is a result of turbulence from a swept through outflow. The \oiii\, line profile also shows a more pronounced secondary component to the north. The velocity maps show a distorted axis of the \oiii\, LOS velocity compared to the stellar velocity. This is especially visible in the $\Delta v$ map and indicates outflow to the north and south as well. The galaxy shows AGN signatures in the \nii\, BPT in some part of the detected CFOR. In the galaxy center the \sii\, diagram detects a SF region whereas the WHAN and WHAD diagram classify the center as sAGN. 
    }
    \label{fig:8723-1902_final_plot}
\end{figure*}

\begin{figure*}[ht!]
    \includegraphics[width=\textwidth]{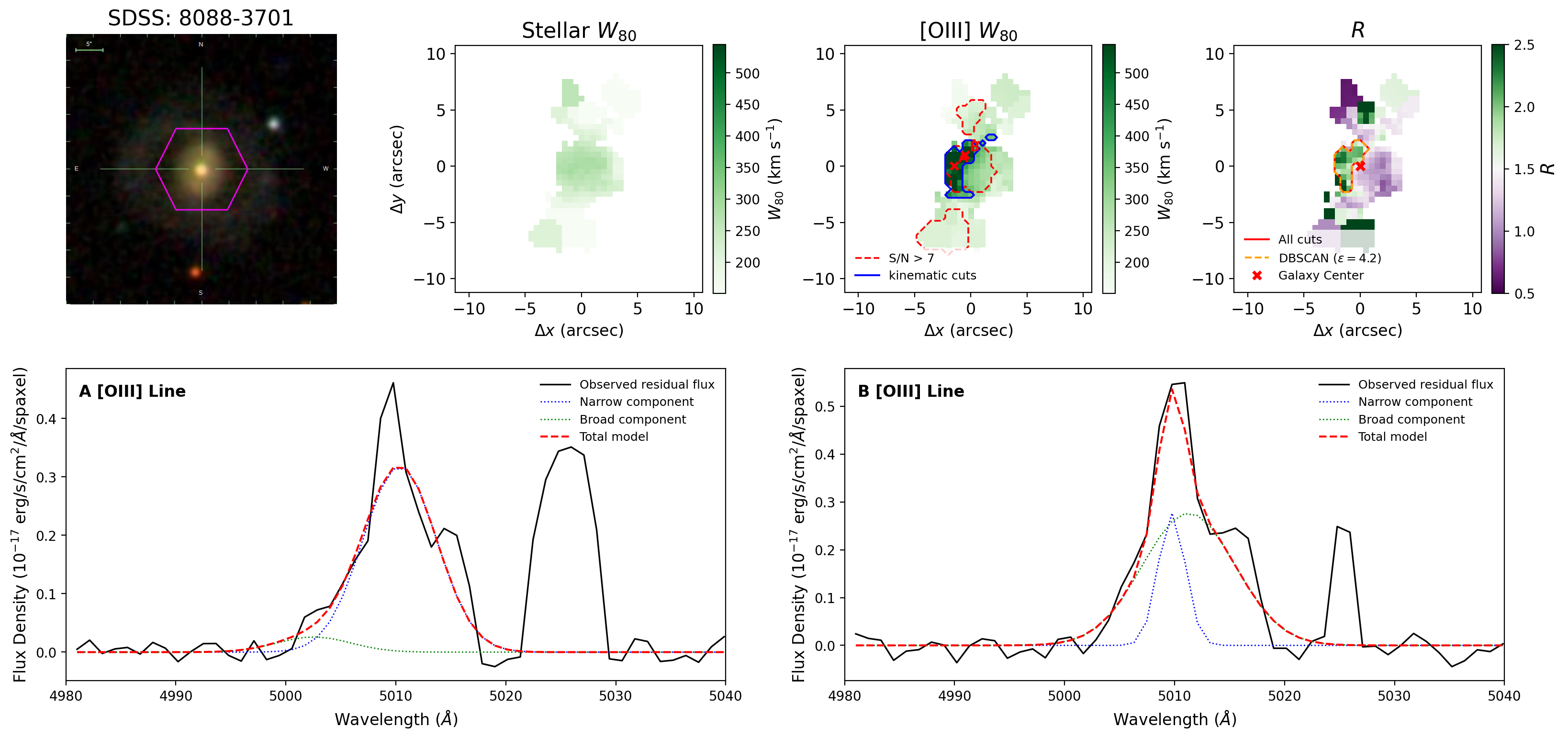}
    \includegraphics[width=0.265\textwidth]{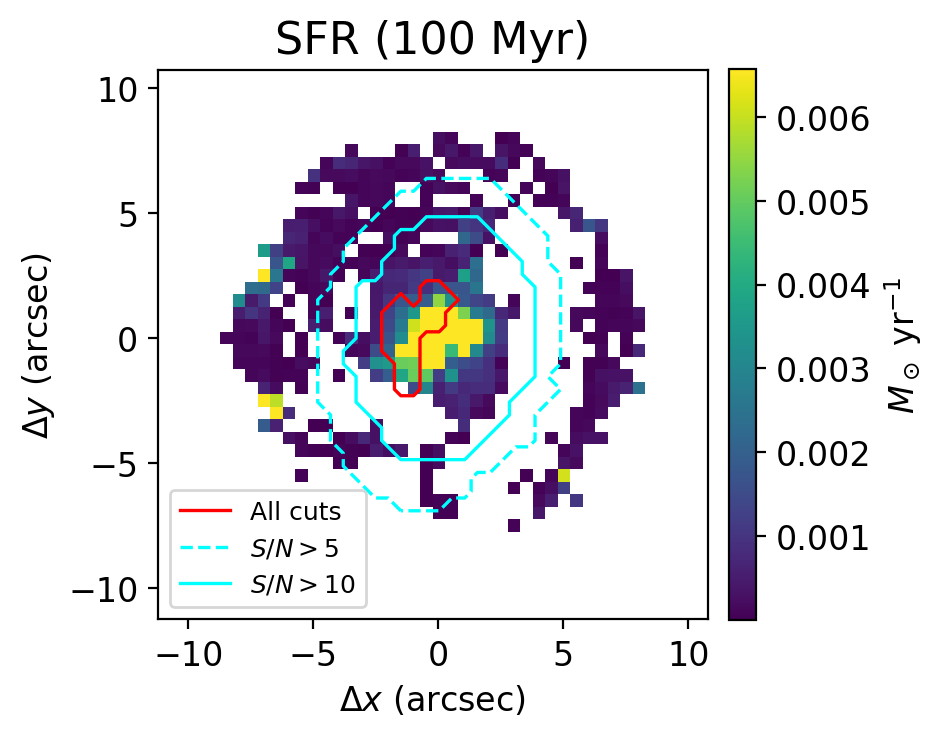}
    \includegraphics[width=0.73\textwidth]{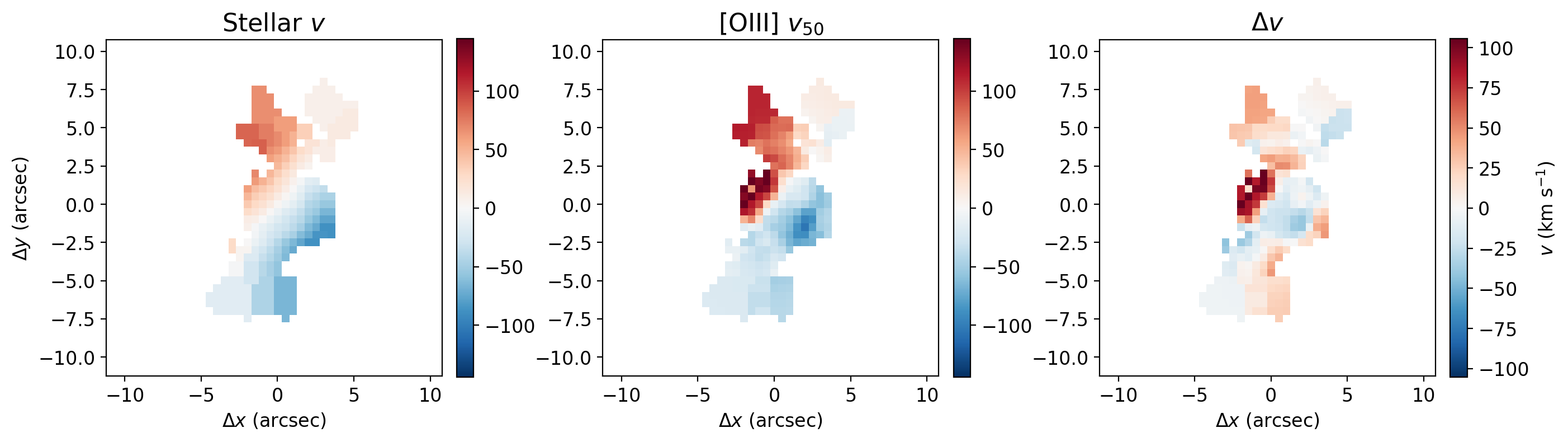}
    \includegraphics[width=0.49\textwidth]{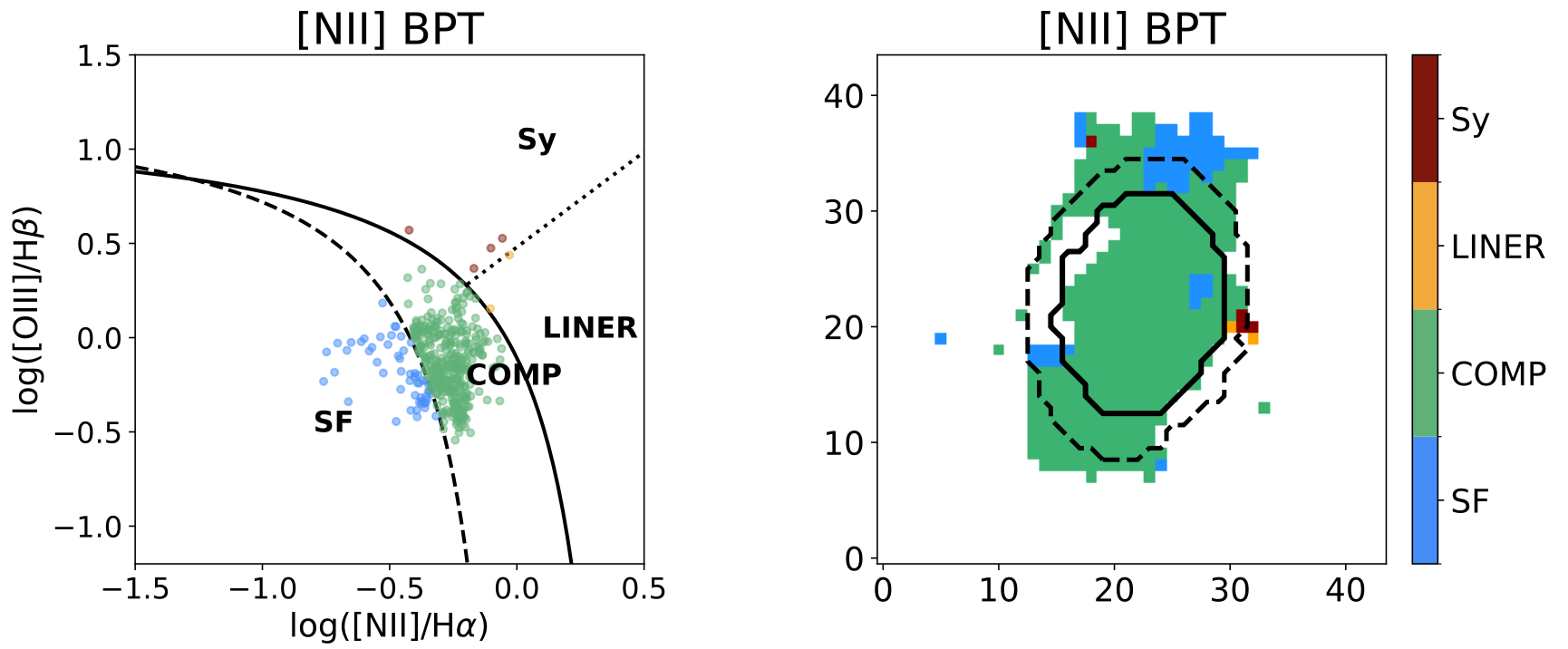}
    \includegraphics[width=0.49\textwidth]{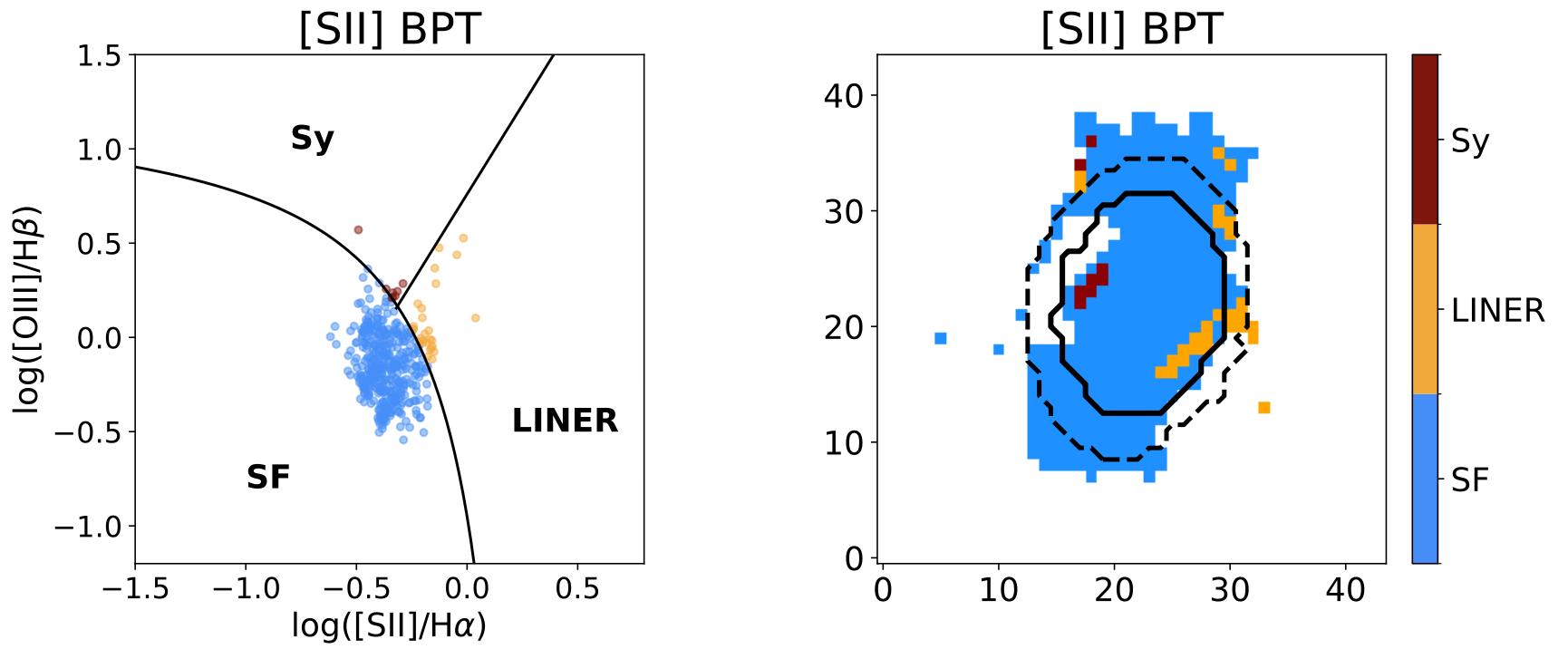}
    \includegraphics[width=0.49\textwidth]{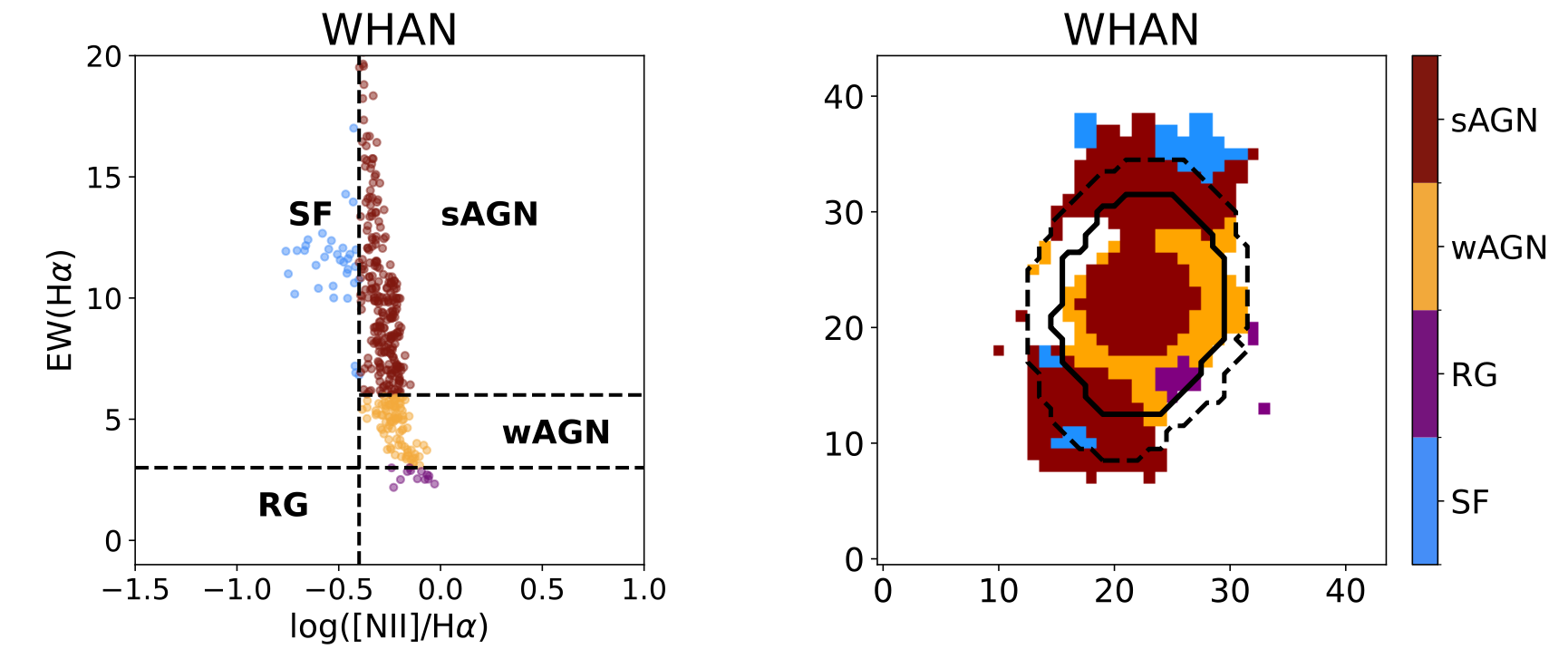} \hspace{0.19cm}
    \includegraphics[width=0.49\textwidth]{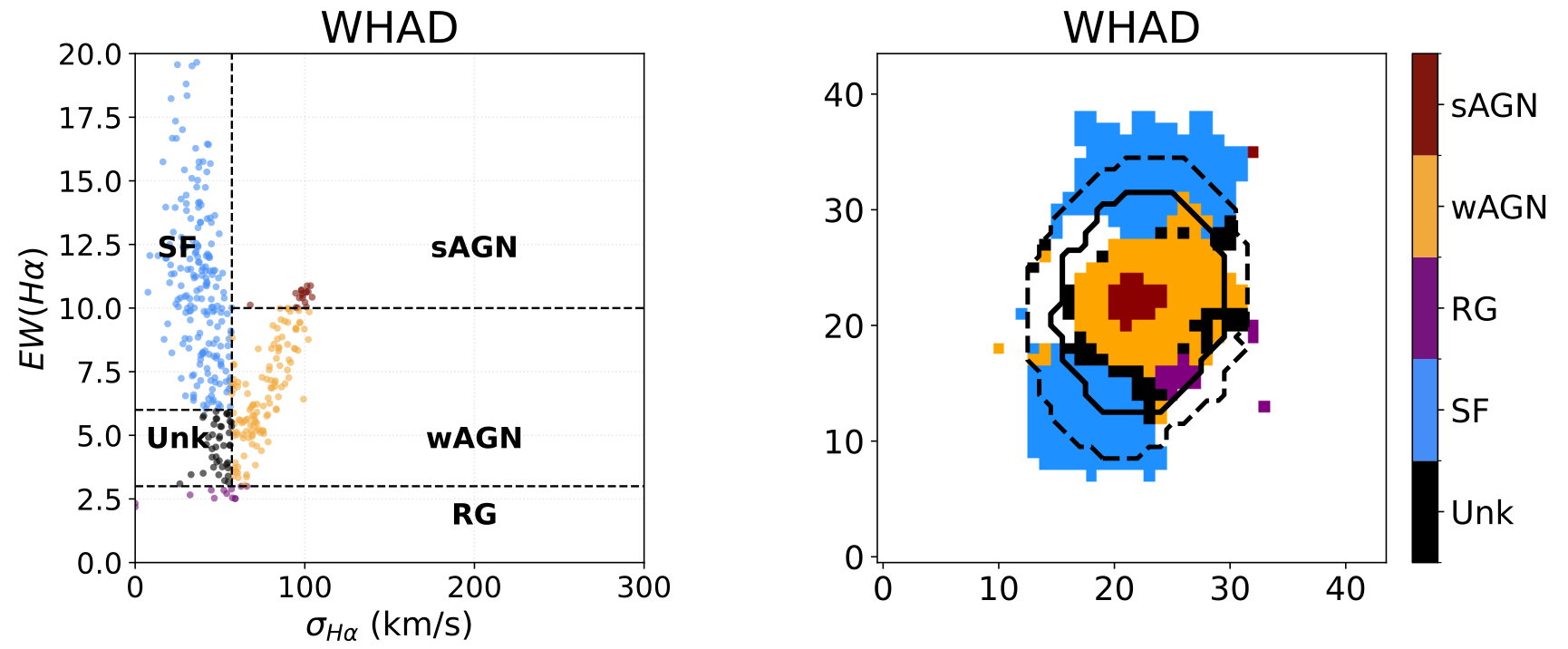}
    
    \caption{Maps and spectra of promising galaxy 8088-3701 (MaNGA ID: 1-120450) at redshift $z=0.044$. The same panels are shown as in Fig. \ref{fig:8138-6101_final_plot}. We selected this galaxy from Fig. \ref{fig:outflow_vs_SFR} showing high $\langle W_{80}\rangle_{\rm flux}$ and low global SFR. Here, a CFOR is detected slightly east of the galaxy center with high \oiii\, line widths even without including the completely detached component at slightly higher wavelength than the \oiii\, line that does not follow a Gaussian shape and might not be a real outflow component. This detached component is not visible in other prominent ionization lines. The CFOR is also visible in the resolved \sii\, BPT map while the WHAN and WHAD diagnostics classify a larger central region as showing sAGN signatures. Given the minor detachment from the galaxy nucleus and the lacking detection as an AGN by any selection technique, 8088-3701 could be a candidate for a recent drastic shutdown of the AGN. Another explanation could be that heavy obscuration hides a central CFOR or even ongoing AGN activity.
    }
    \label{fig:8088-3701_final_plot}
\end{figure*}

\begin{figure*}[ht!]
    \includegraphics[width=\textwidth]{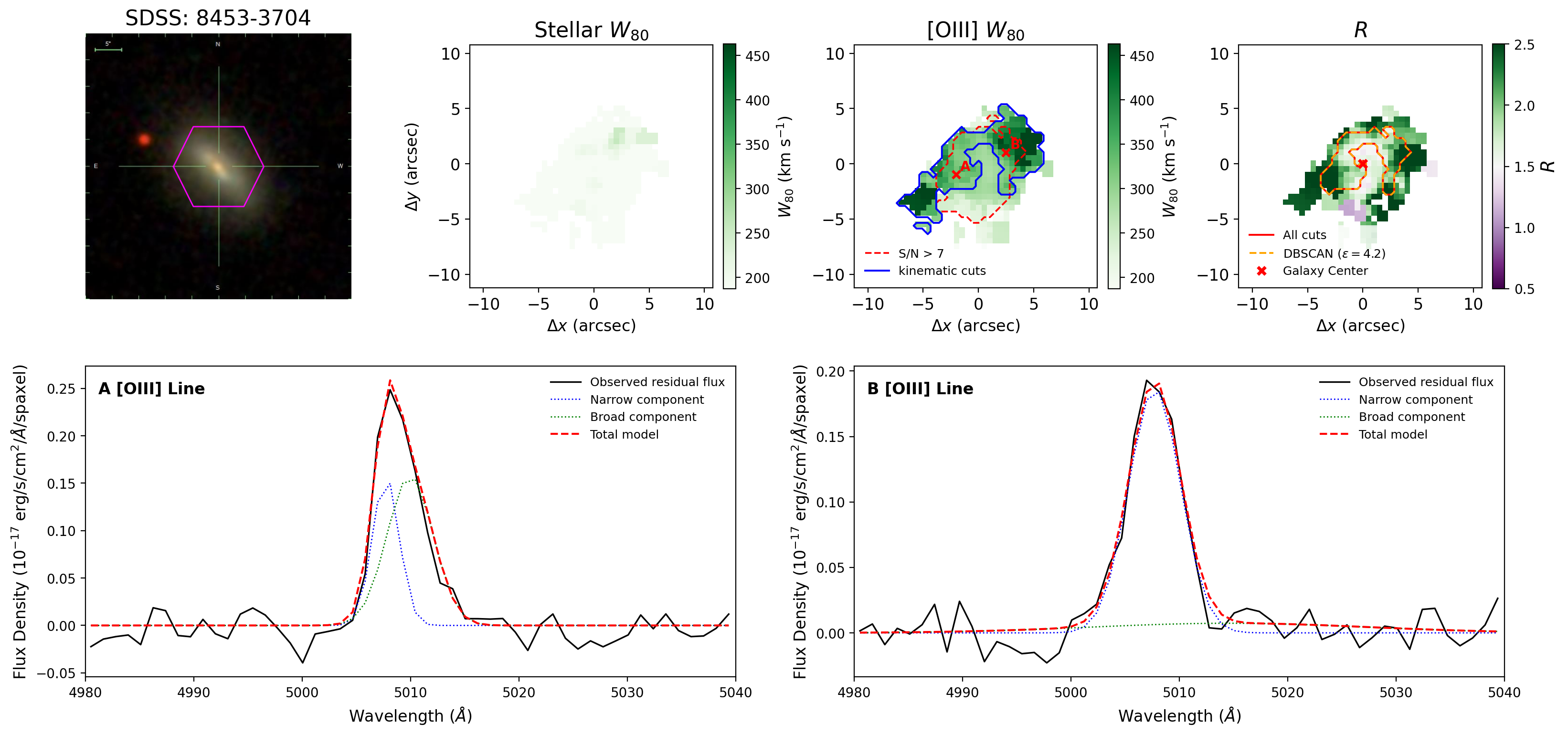}
    \includegraphics[width=0.265\textwidth]{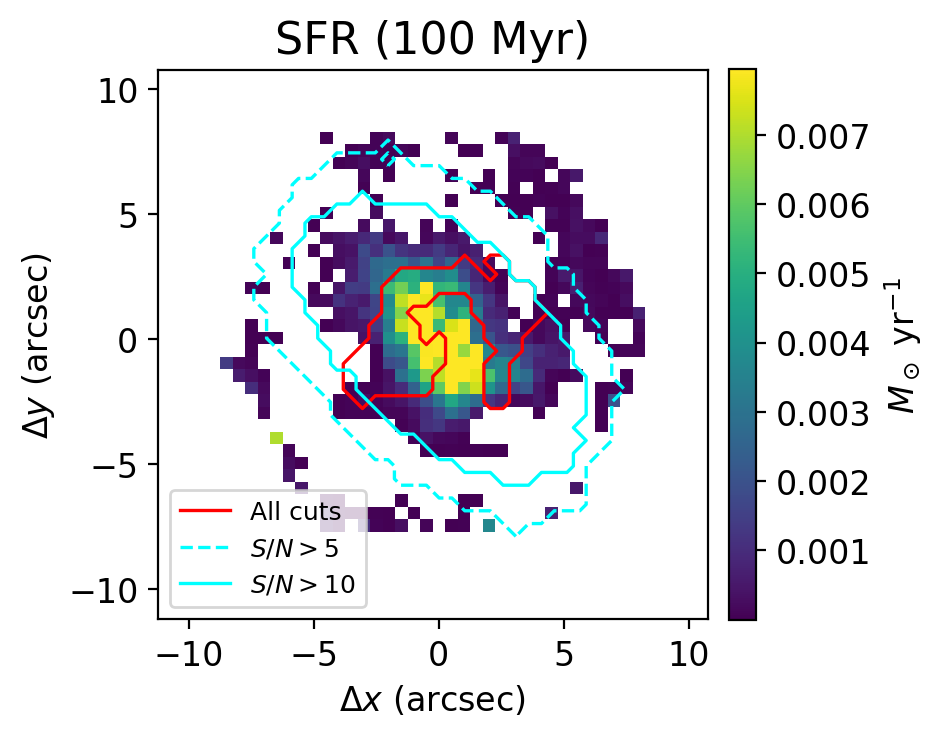}
    \includegraphics[width=0.73\textwidth]{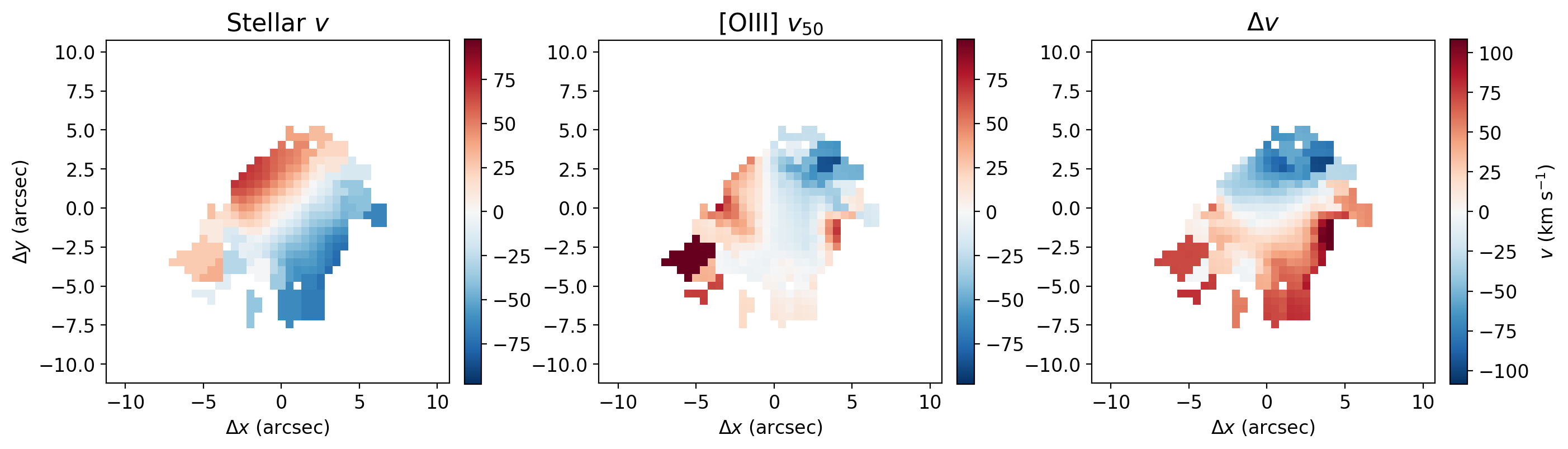}
    \includegraphics[width=0.49\textwidth]{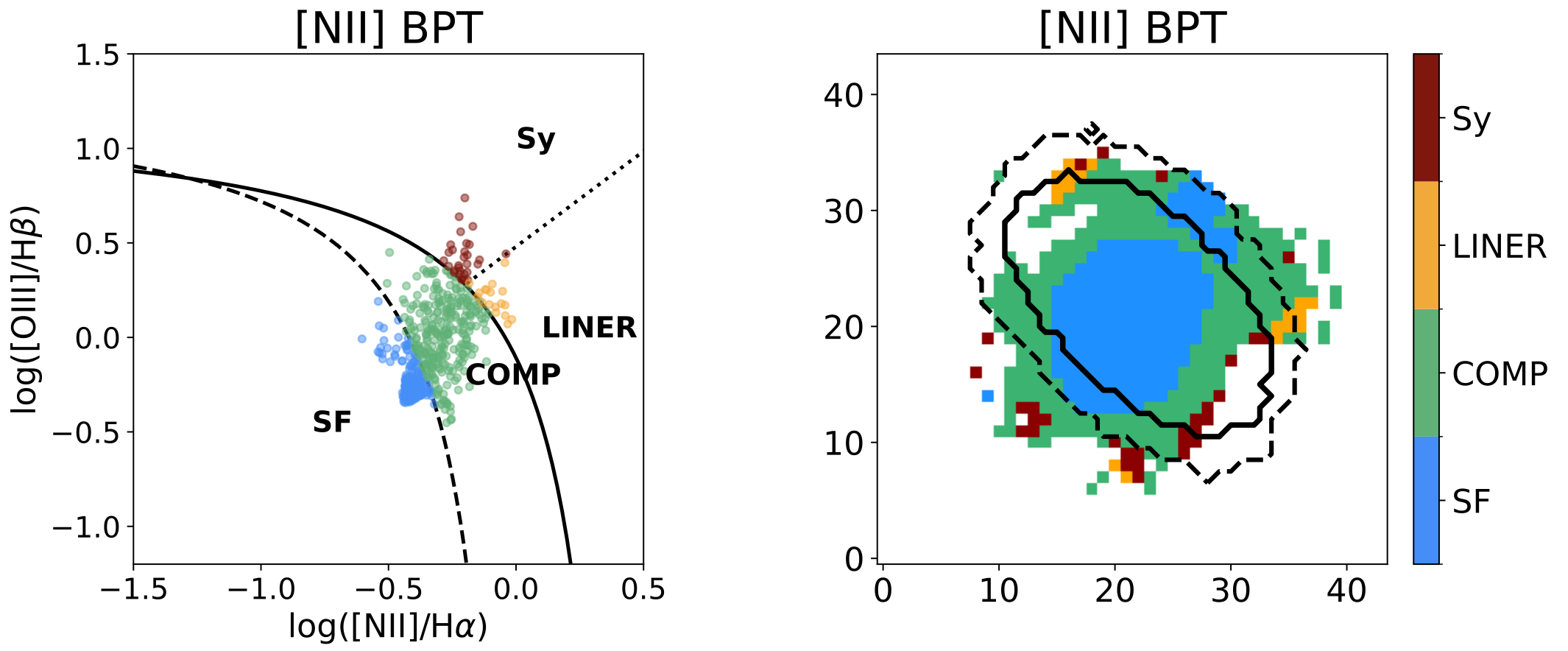}
    \includegraphics[width=0.49\textwidth]{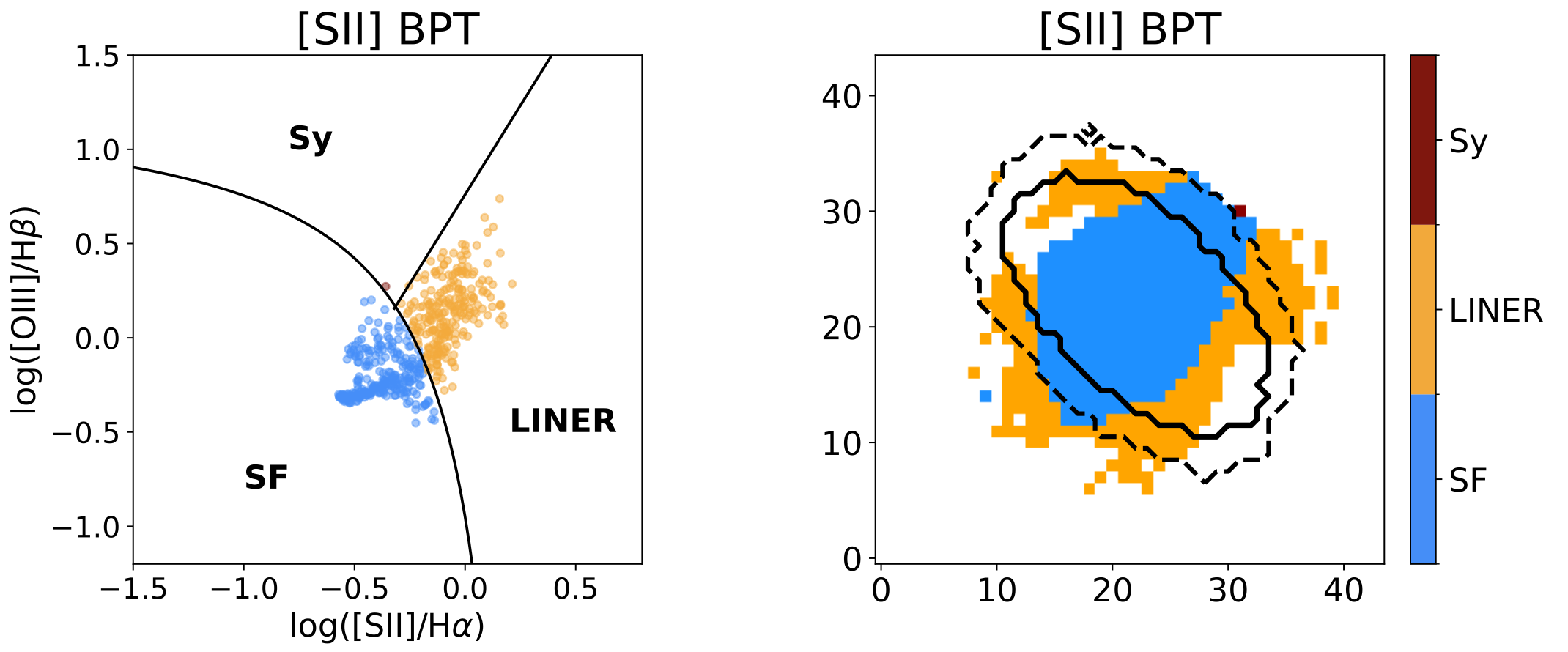}
    \includegraphics[width=0.49\textwidth]{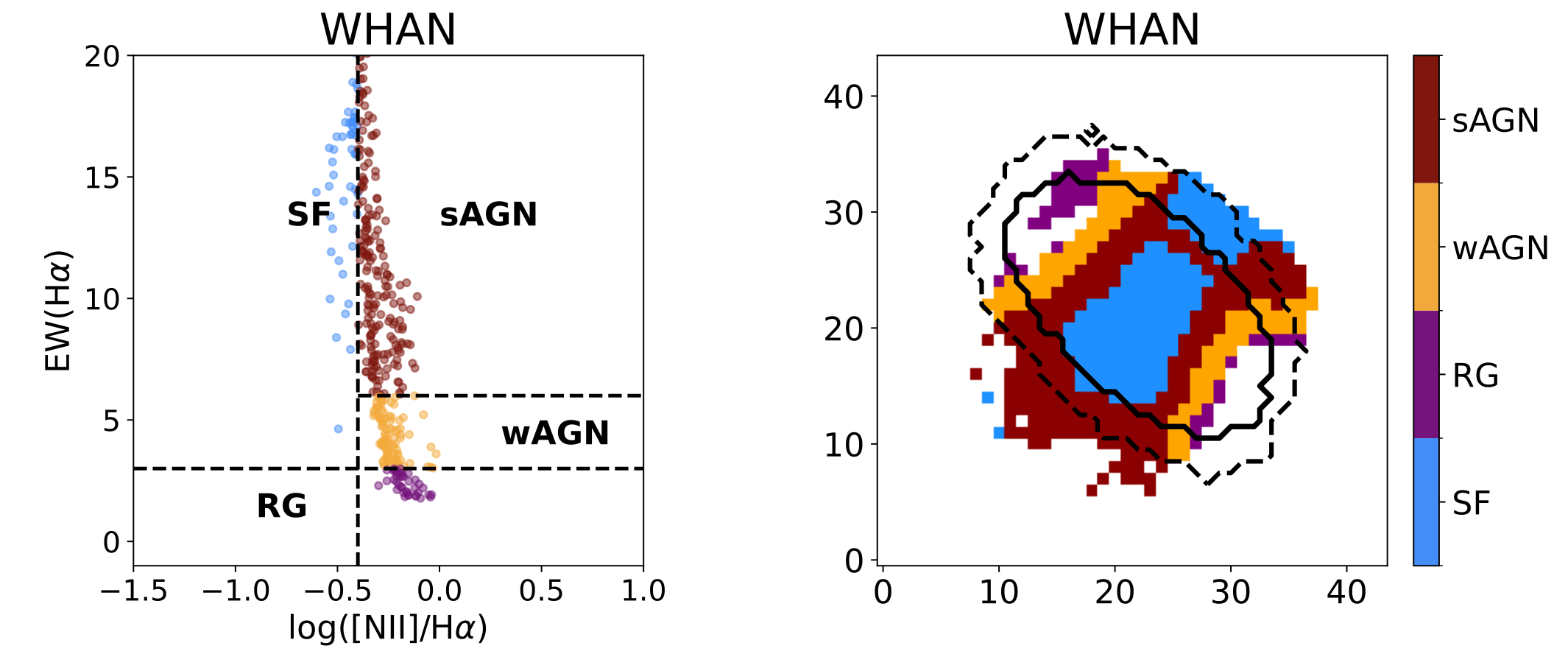} \hspace{0.19cm}
    \includegraphics[width=0.49\textwidth]{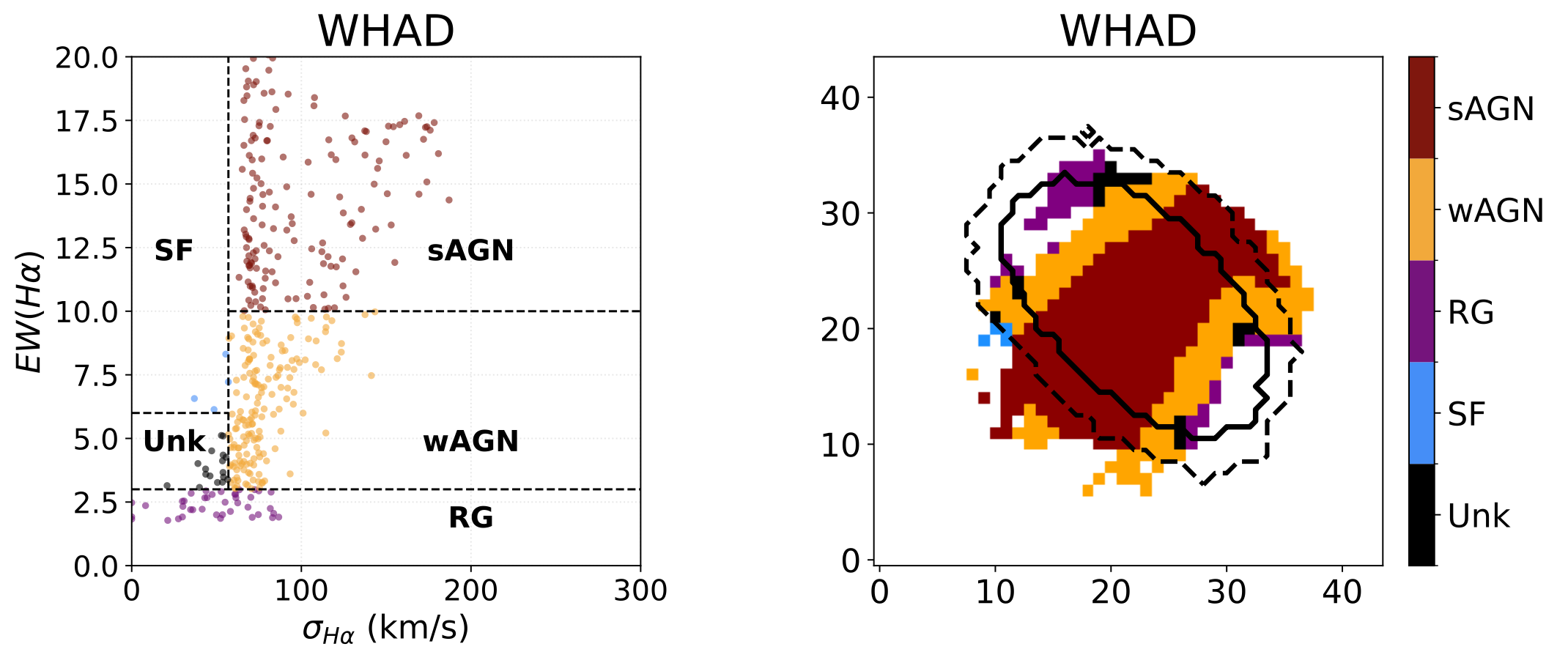}
    
    \caption{Maps and spectra of promising galaxy 8453-3704 (MaNGA ID: 1-167582) at redshift $z=0.030$. The same panels are shown as in Fig. \ref{fig:8138-6101_final_plot}. Here the CFOR is still attached to the galaxy nucleus. In the $W_{80}$ maps the higher outflow velocities are found at larger distances to the galaxy center along the galaxy minor axis indicating that the CFOR is no longer centrally powered. This is supported by the line diagnostic diagrams that mostly show star forming ionization in the center. The CFOR towards the northwest is also visible as a blueshifted region in the \oiii\, $v_{50}$ map. 
    }
\end{figure*}

\begin{figure*}[ht!]
    \includegraphics[width=\textwidth]{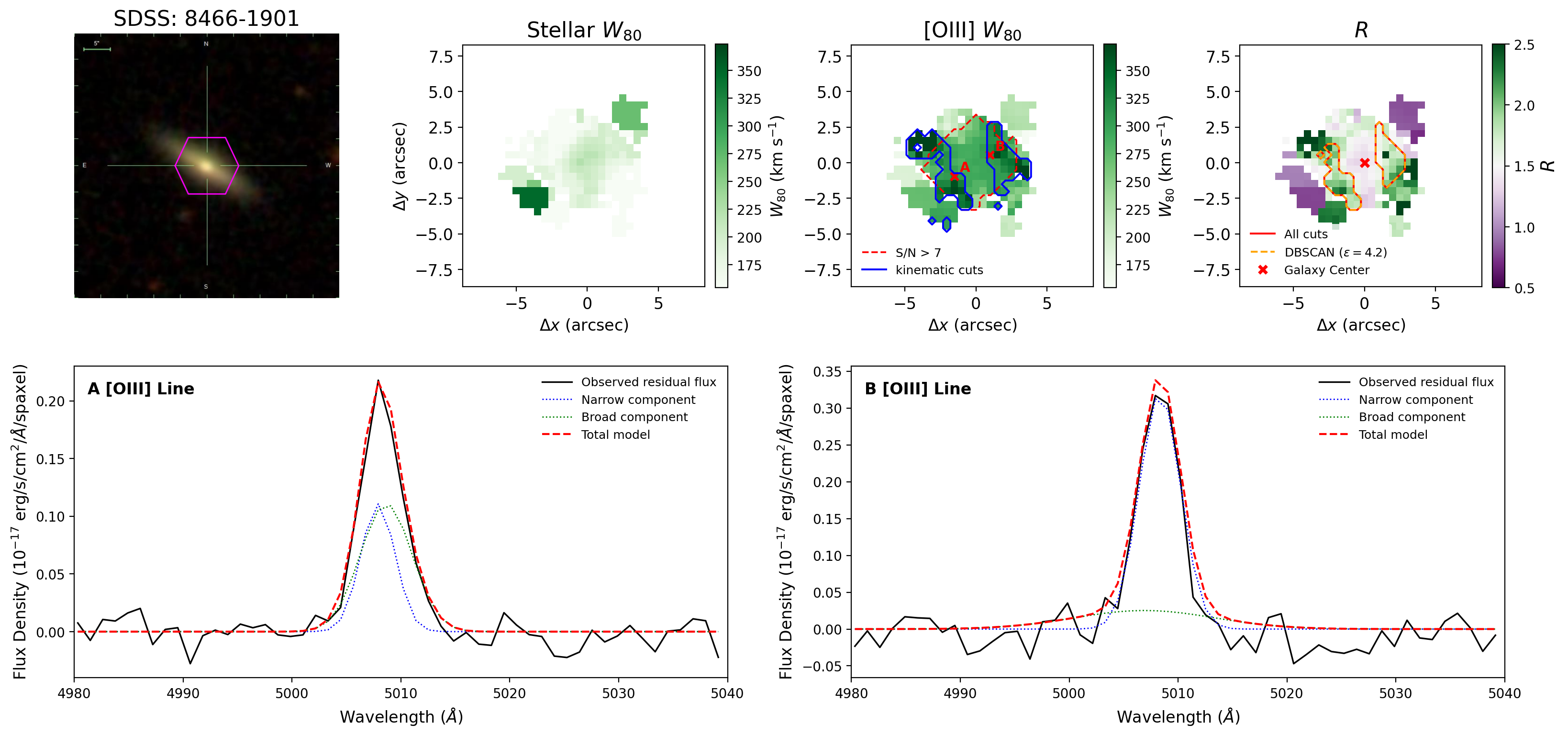}
    \includegraphics[width=0.273\textwidth]{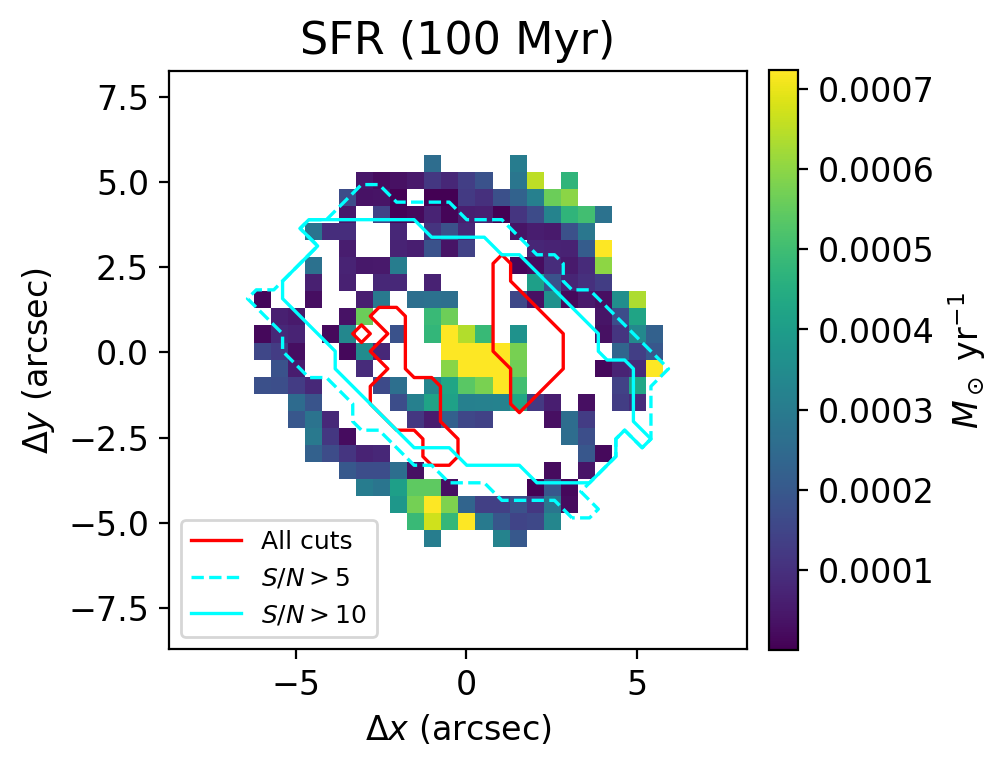}
    \includegraphics[width=0.727\textwidth]{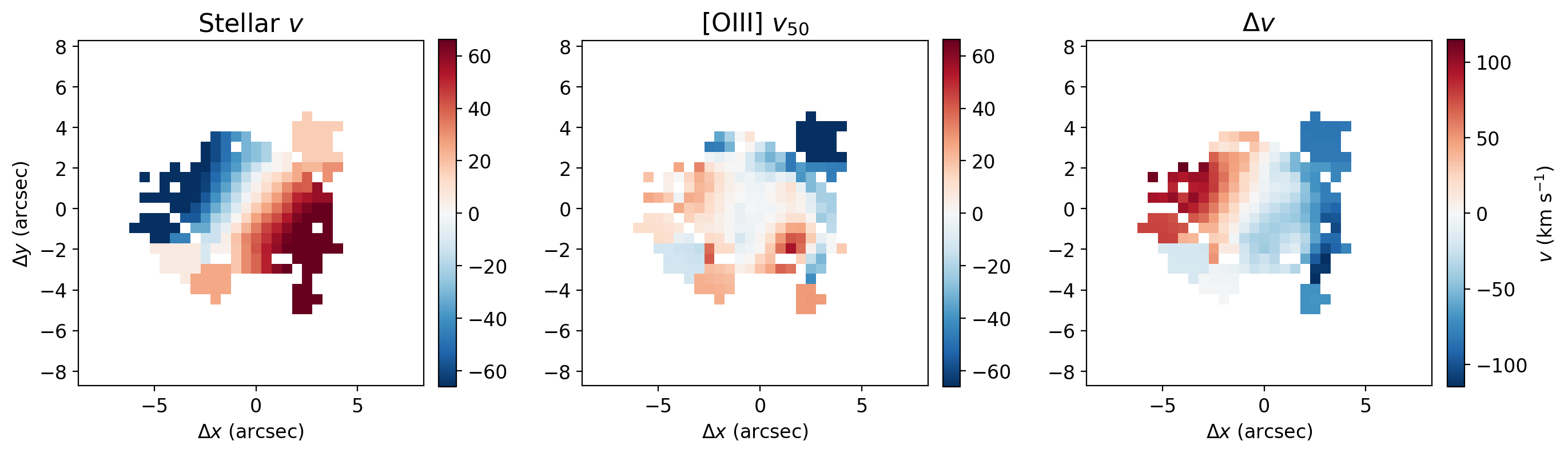}
    \includegraphics[width=0.49\textwidth]{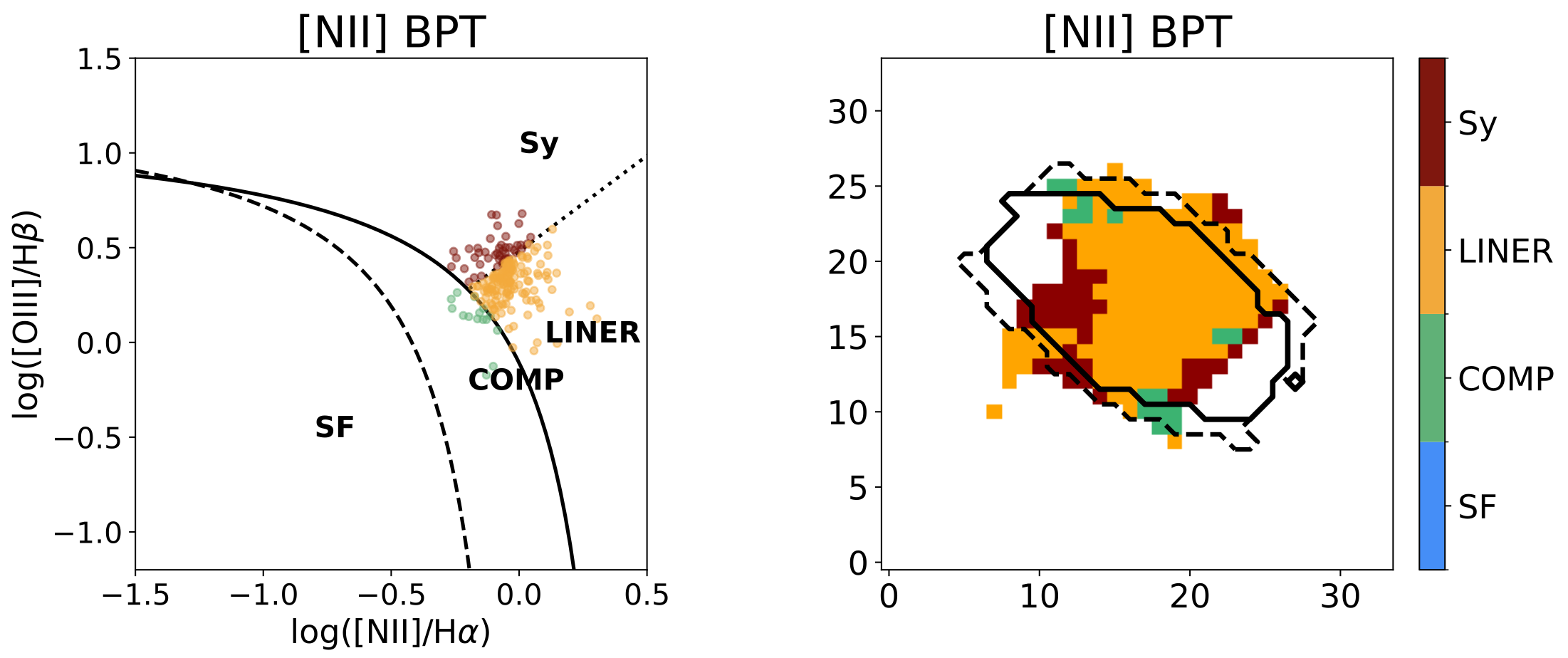}
    \includegraphics[width=0.49\textwidth]{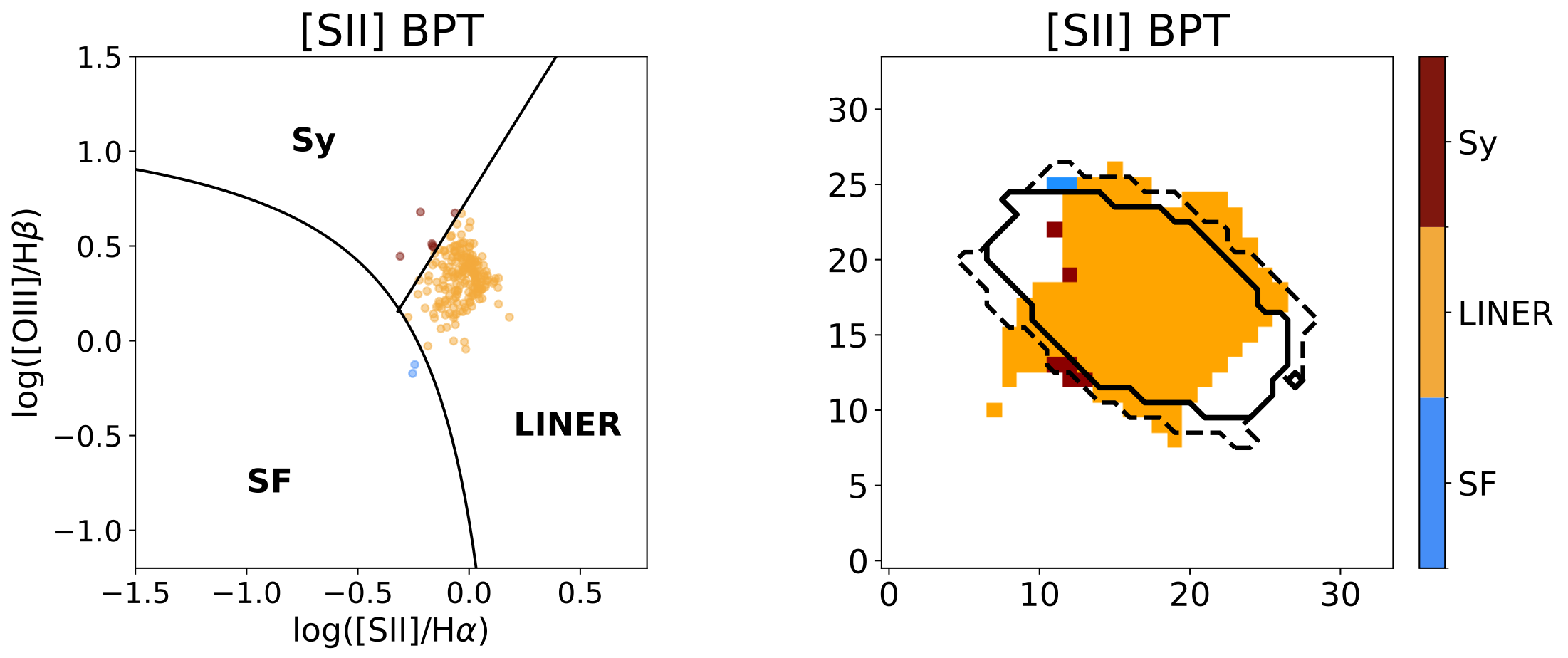}
    \includegraphics[width=0.49\textwidth]{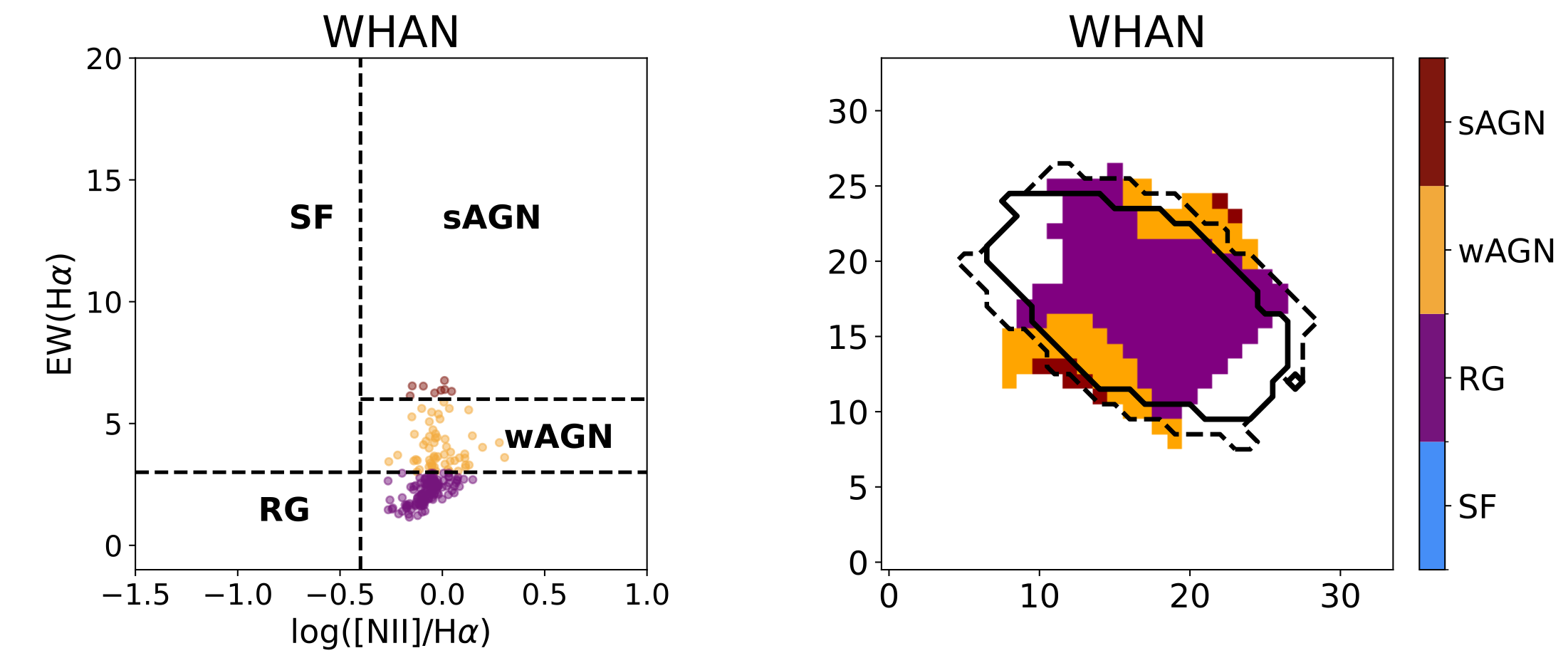} \hspace{0.19cm}
    \includegraphics[width=0.49\textwidth]{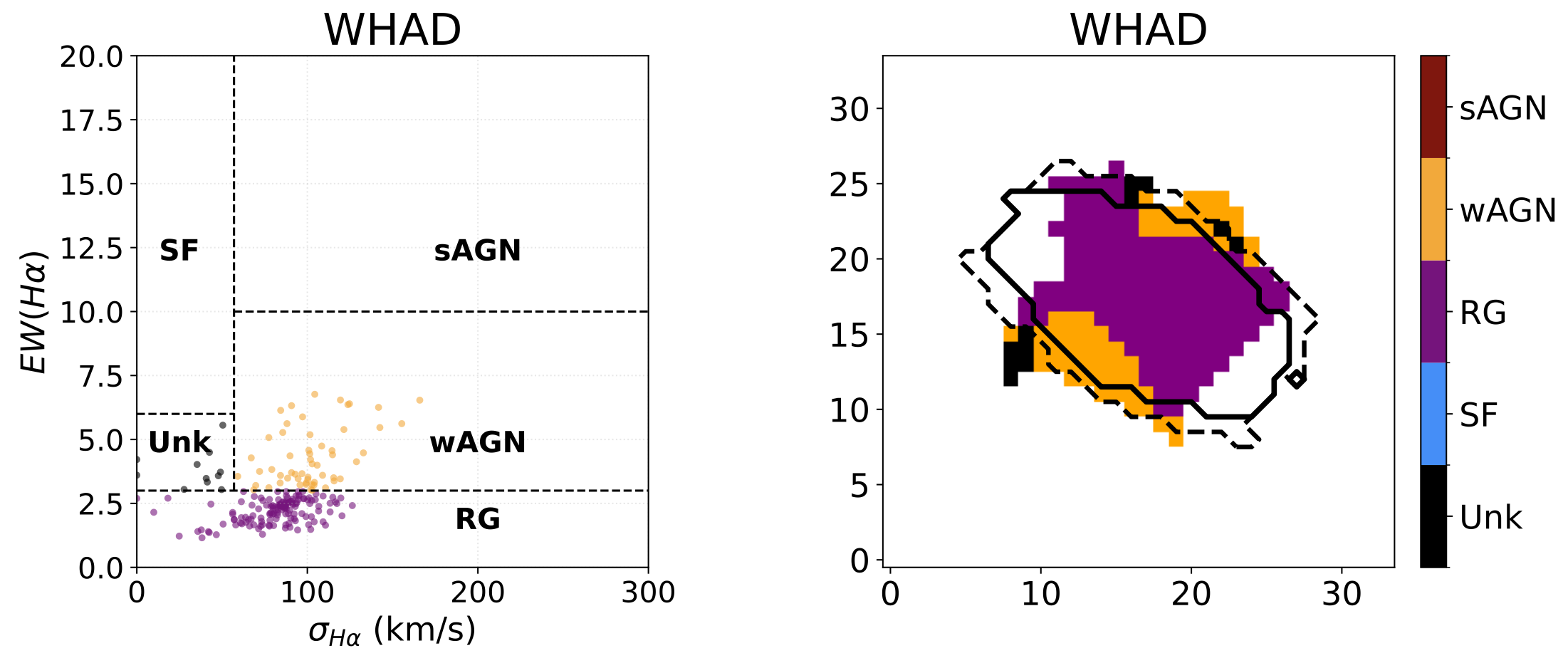}
    
    \caption{Maps and spectra of promising galaxy 8466-1901 (MaNGA ID: 1-277944) at redshift $z=0.029$. The same panels are shown as in Fig. \ref{fig:8138-6101_final_plot}. The two observed outflow cones in the $W_{80}$ maps interestingly do not line up perfectly with the galaxy minor axis but show a clear detachment from the galaxy center. Also in the velocity maps the \oiii\, $v_{50}$ shows not aligned motions with the stellar LOS velocity. The line diagnostic diagram suggest a mostly retired galaxy with signatures deep in the LINER region in the BPTs and low equivalent widths in the WHAN and WHAD diagram. 
    }
\end{figure*}

\begin{figure*}[ht!]
    \includegraphics[width=\textwidth]{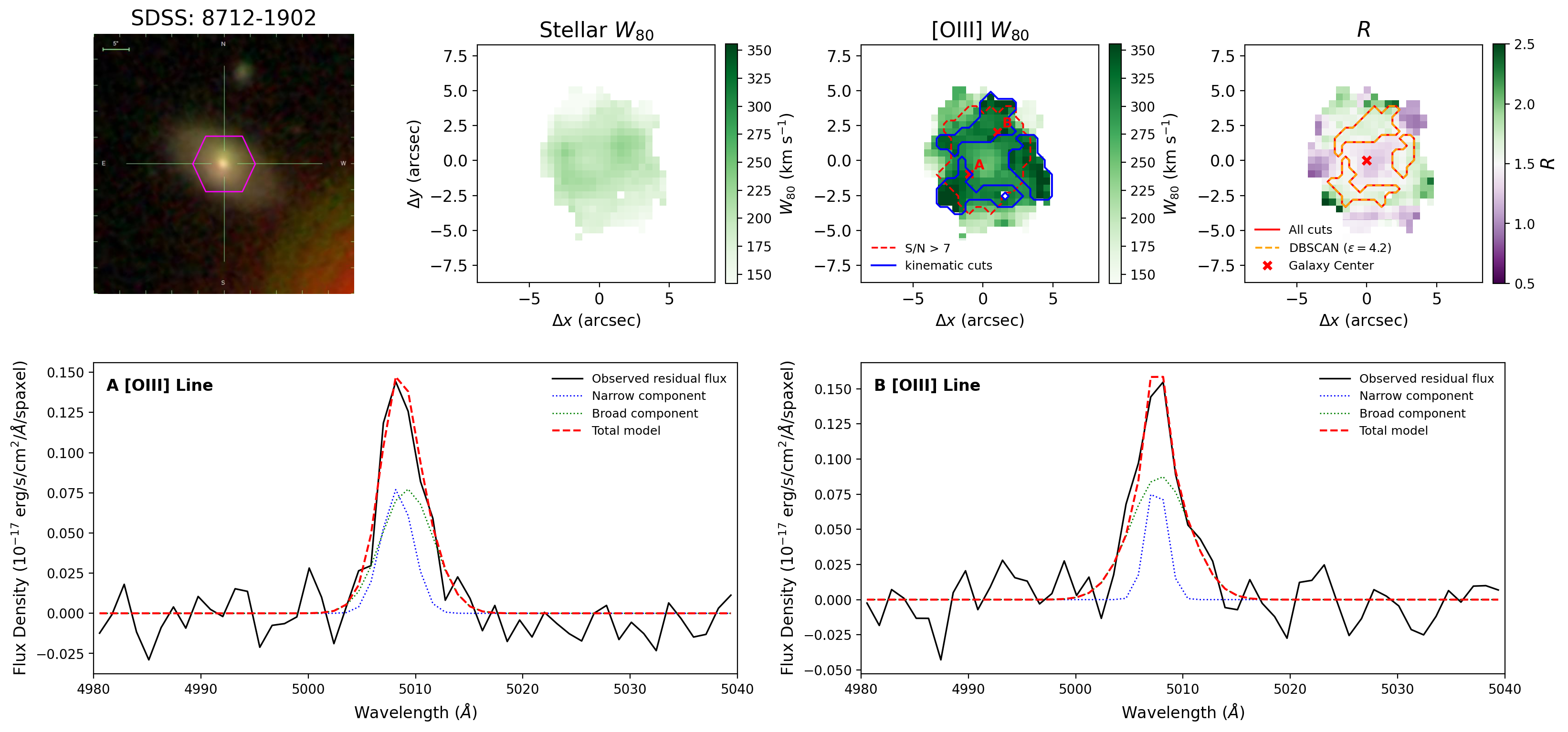}
    \includegraphics[width=0.273\textwidth]{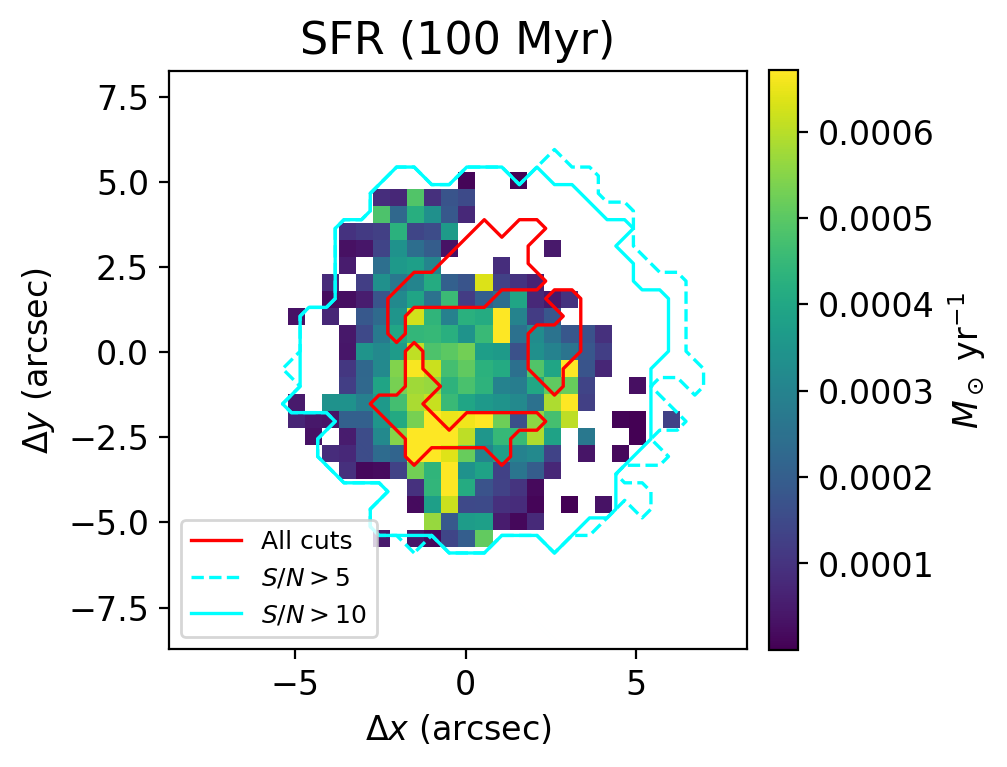}
    \includegraphics[width=0.727\textwidth]{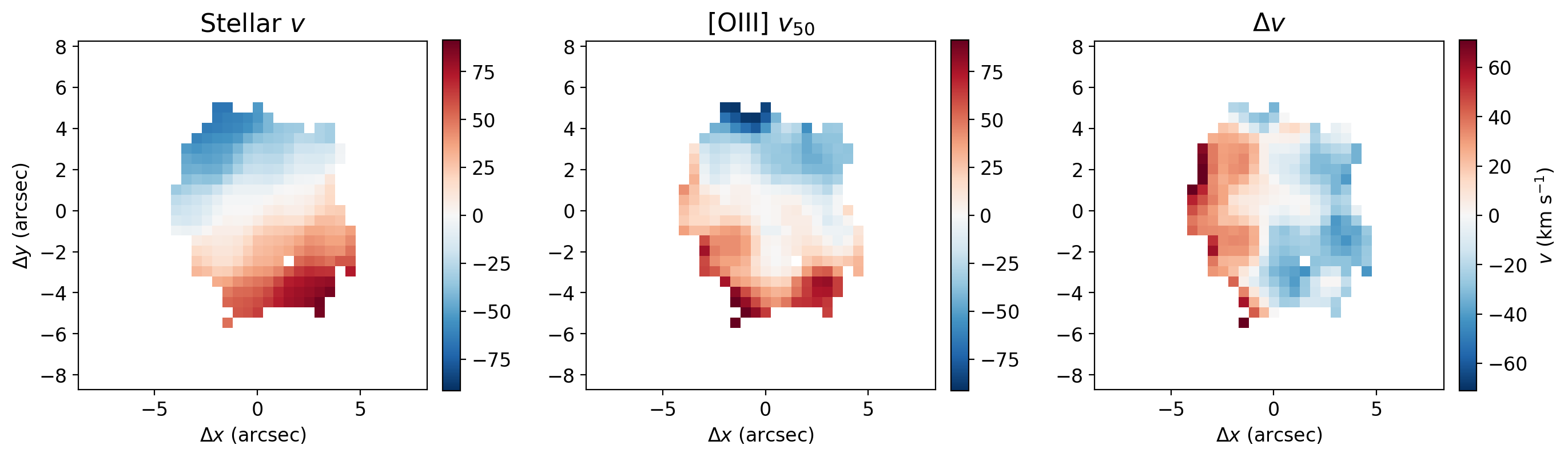}
    \includegraphics[width=0.49\textwidth]{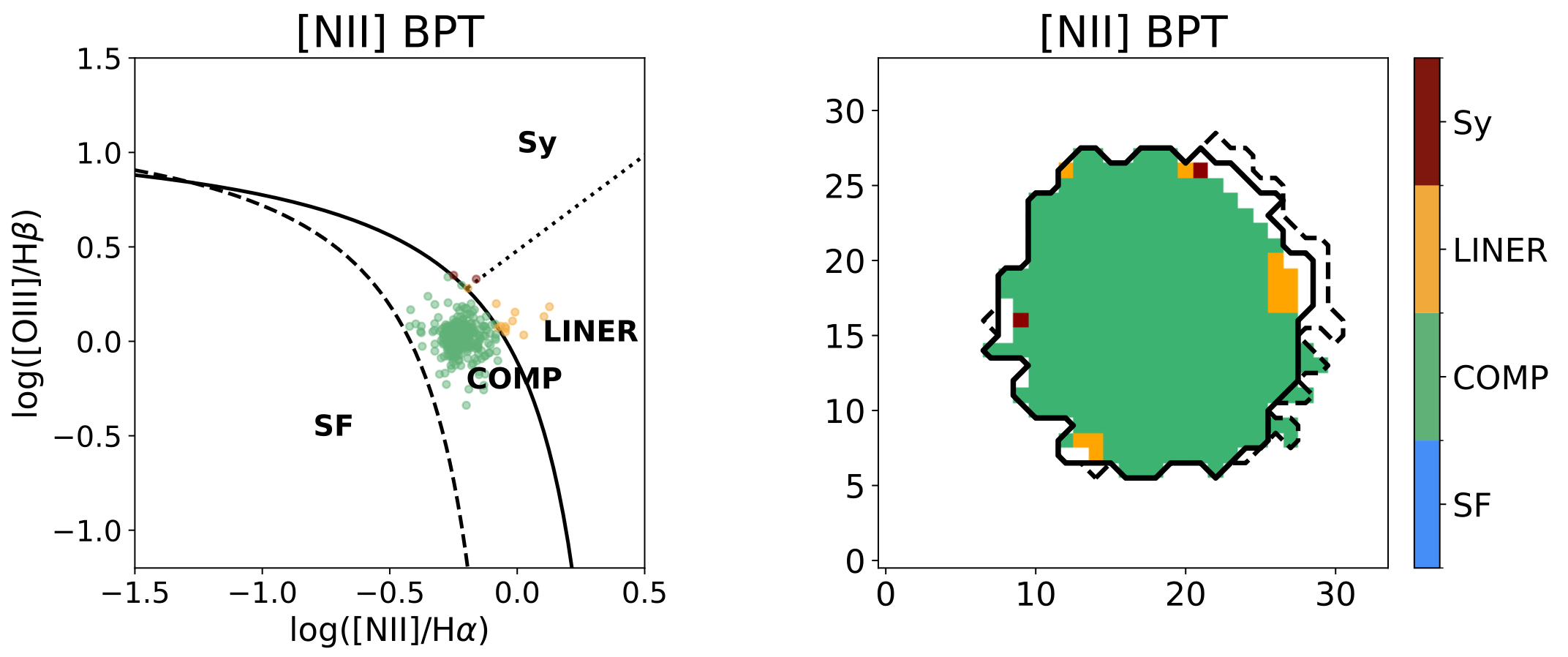}
    \includegraphics[width=0.49\textwidth]{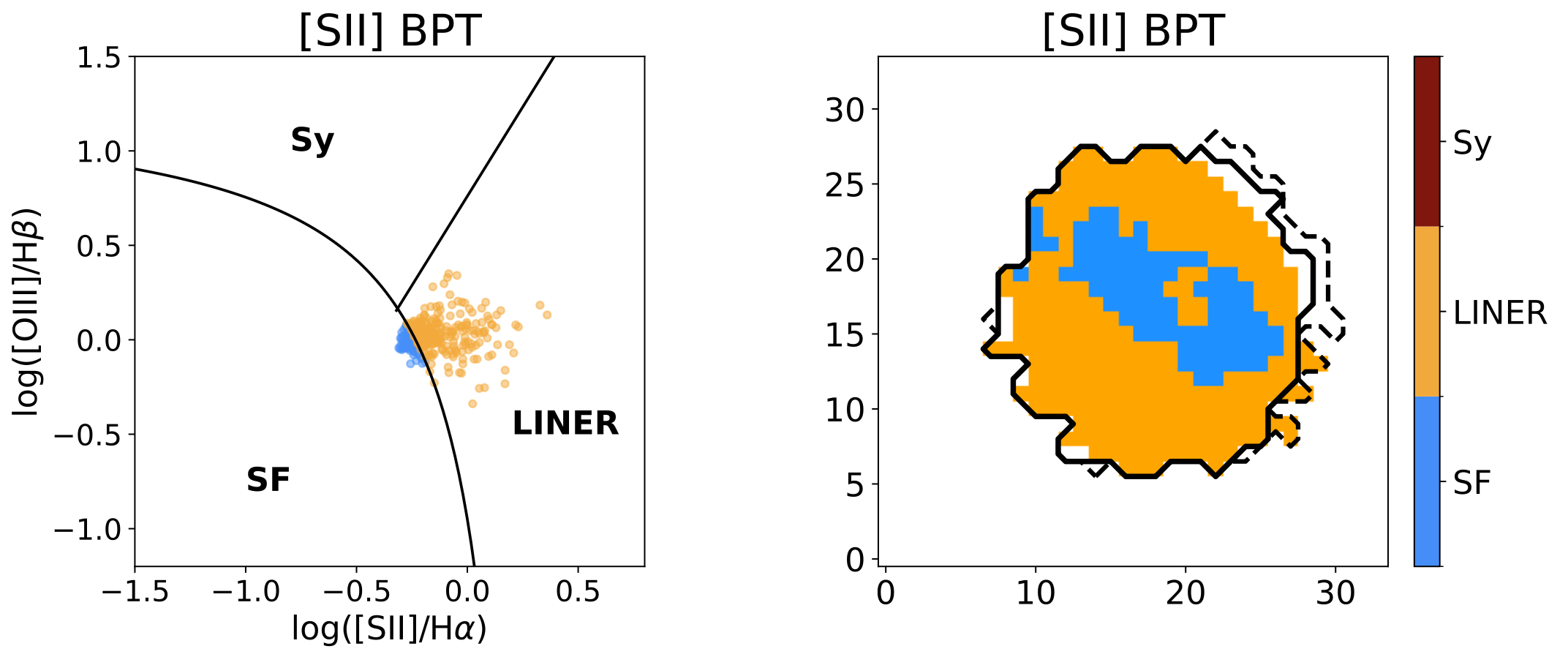}
    \includegraphics[width=0.49\textwidth]{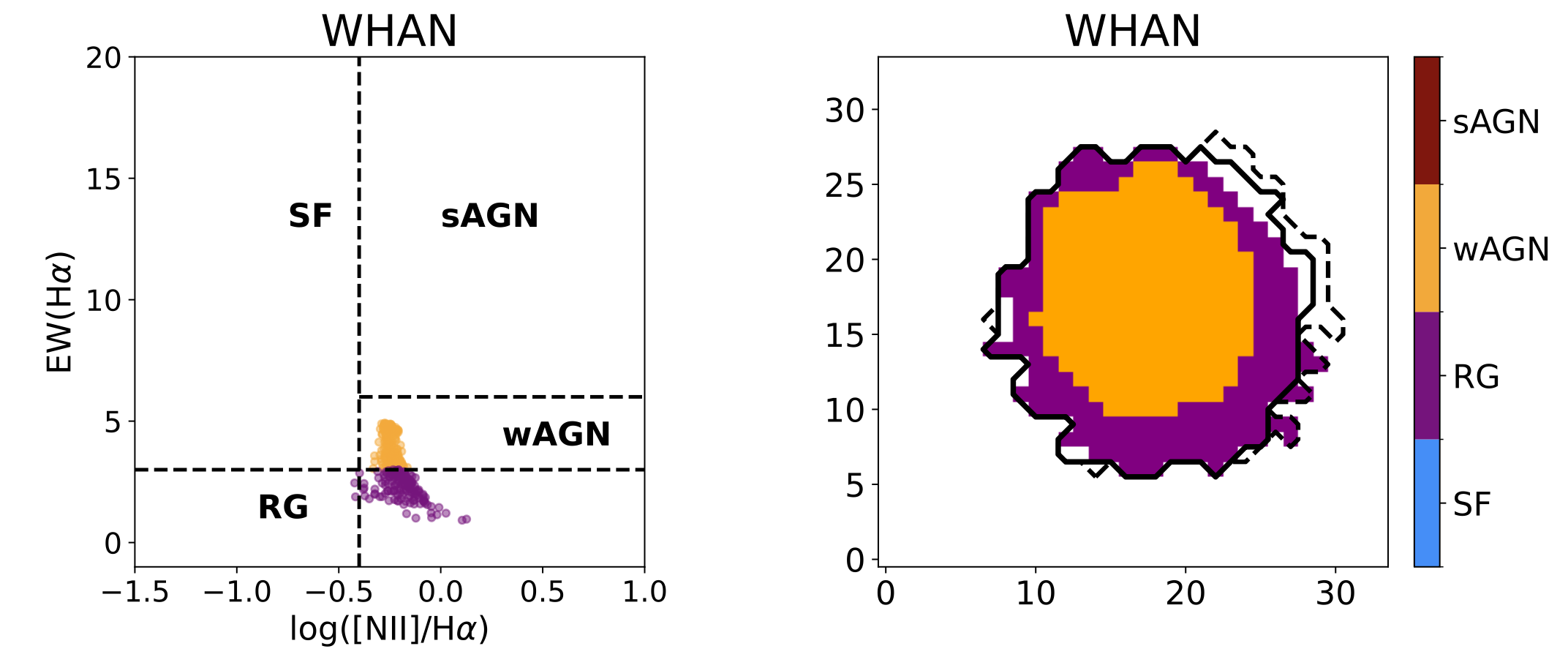} \hspace{0.19cm}
    \includegraphics[width=0.49\textwidth]{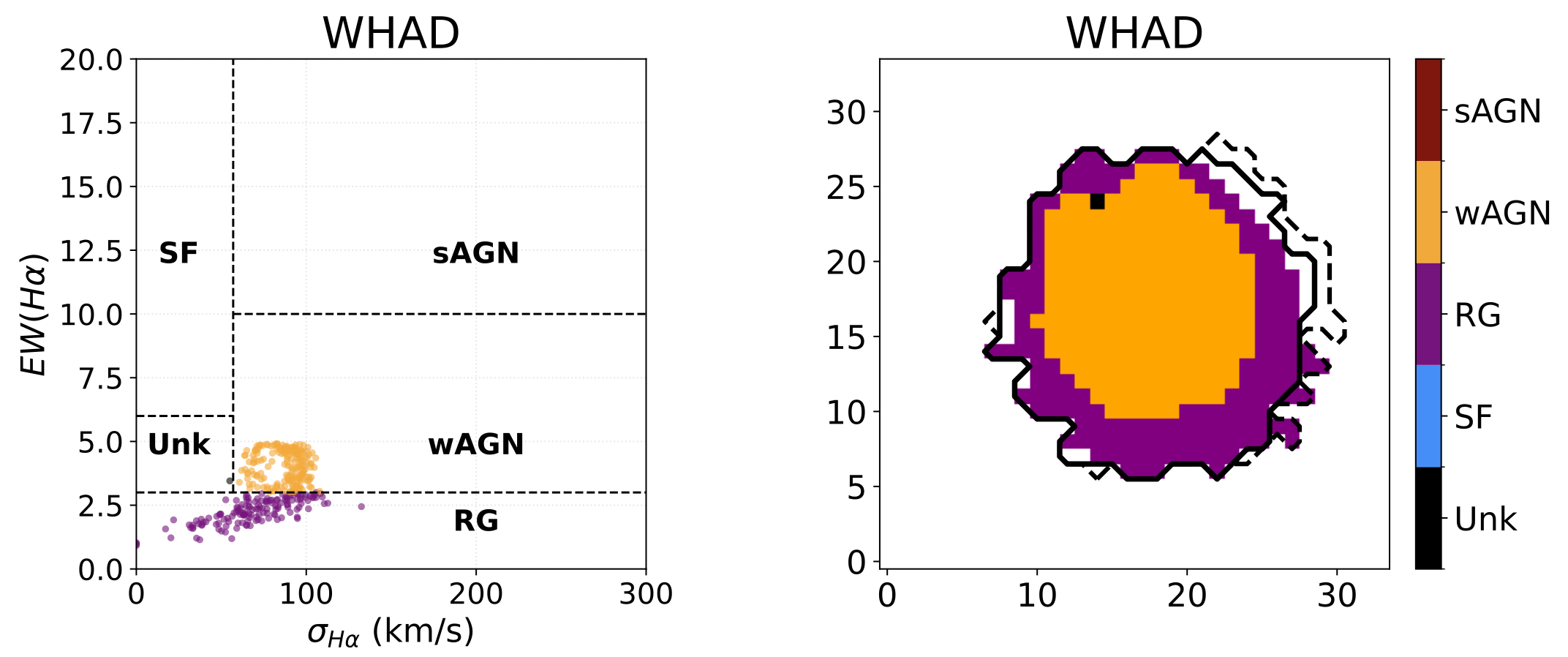}
    
    \caption{Maps and spectra of promising galaxy 8712-1902 (MaNGA ID: 1-379387) at redshift $z=0.024$. The same panels are shown as in Fig. \ref{fig:8138-6101_final_plot}. The CFORs in this galaxy appear to be more spherical symmetrically distributed rather than only along the galaxy minor axis. Still a prominent line broadening is visible towards the northwest along the minor axis. The deviation for the \oiii\, $v_{50}$ velocity axis from the stellar rotation axis further reinforces a biconical outflow picture. While the \sii\, BPT shows domination of SF in the galaxy center, the other line diagnostic diagrams suggest a domination of wAGN or  hot-evolved stars.
    }
\end{figure*}

\FloatBarrier 
\clearpage

\end{appendix}
\end{document}